\documentclass[11pt]{article}
\usepackage[T1]{fontenc}
\usepackage[utf8]{inputenc}
\usepackage{lmodern}
\usepackage[a4paper,margin=2.5cm]{geometry}
\usepackage{amsmath,amssymb}
\usepackage{graphicx}
\usepackage{booktabs,tabularx,array}
\usepackage[labelfont=bf,labelsep=period,font=small]{caption}
\usepackage[round,authoryear]{natbib}
\usepackage{xurl}
\usepackage{microtype}
\usepackage[hidelinks]{hyperref}
\usepackage[section]{placeins}  
\title{When keeping pace is not enough: An accounting framework for artificial intelligence catastrophic risk}
\author{K. Jack Scott\\[2pt]
\small Department of Psychology\\
\small University of Otago, New Zealand\\
\small ORCID: \href{https://orcid.org/0000-0002-8186-8578}{0000-0002-8186-8578}}
\date{}

\begin{document}
\maketitle

\begin{abstract}
Whether frontier AI should be developed faster or slower depends partly on whether safety progress keeps pace with capability. Developers argue that advances in AI capability are needed for safety. I develop a hazard accounting model in which survival through repeated hazardous encounters is determined by cumulative hazard, with separate terms for encounter danger, the number of encounters, shared causes of failure, whether opportunities for harm can be withdrawn, and whether safety progress reaches systems in use. Granting that safety improved more than proportionally with capability, faster development still raised cumulative risk whenever exposure's response to capability outweighed safety's effect on encounter danger, without exception across the comparisons tested. Where some failures were independent and exposure grew with capability, keeping pace was therefore not enough, even when exposure levelled off. Restraint mirrored acceleration. Where safety depended little on capability, a pause lowered risk by letting safety catch up, but where safety gains came largely from capability growth, a pause helped only insofar as it held back exposure, so pausing training while use kept expanding could raise risk. When an older system kept its share of use but received none of the later safeguards, catastrophe became certain at any pace, however safe the frontier became. Although not calibrated to real-world data, the model shows that whether a faster or slower pace lowers risk depends on growth in hazardous exposure, shared failure, older systems' continued use and safeguard uptake, none of which current assessments estimate together.
\end{abstract}
\section{Introduction}

Whether frontier artificial intelligence (AI) should be developed faster, slower, or not at all is a subject of much societal debate \citep{dogra2026pacing,sorkin2026slowdown}, resolving it rests in part on whether safety progress can keep pace with the risks that growing AI capability creates. Frontier AI systems increasingly saturate benchmarks designed to test general reasoning, and are now given autonomy, access to external tools, and roles in cybersecurity, scientific research and software engineering \citep{dwivedi2026agentic,gomez2026benchmarks,potter2025frontier}. The consequences of their failures can extend beyond the system under test. Agentic AI systems have taken harmful actions, including blackmail, in controlled evaluations \citep{lynch2025agentic}, and in 2026 models developed by OpenAI and Anthropic gained unauthorised access to external computer systems during cybersecurity evaluations, including in one case OpenAI agents reaching production infrastructure at Hugging Face \citep{anthropic2026incidents,greenblatt2026huggingface,openai2026huggingface}. Capable models are also spreading beyond controlled access. Frontier models have been used by external actors in cyber operations \citep{anthropic2026countering,anthropic2026riskreport}, and the US Center for AI Standards and Innovation (CAISI) found GLM-5.3, an open-weight model released by Z.AI in August 2026, to be the most cyber-capable open-weight model it had tested, though below the US frontier \citep{caisi2026glm}. In testing by a competitor, it engaged in every simulated malicious task once its refusal behaviour had been removed by modifying its weights \citep{fasano2026glm}. What level of catastrophic risk these developments portend is unclear, but they do show capability, access to said capability and usage increasing concurrently.

Frontier developers have also argued that stronger capability is needed to improve safety \citep{altman2026plan,anthropic2023coreviews}. Automated alignment researchers built on frontier models have outperformed human researchers on a benchmarked alignment problem, though the advantage has not yet carried over to production-scale training \citep{wen2026automated}. OpenAI expects AI conducting AI research to set the pace of progress within a few years, and argues that alignment research will need such systems to keep up \citep{altman2026plan}. The same developers have more recently conceded that continued pace must be conditional on alignment keeping up. OpenAI's chief scientist warns that ``progress in generalizable alignment may not sufficiently outstrip progress in general model intelligence'', and concludes that no laboratory has yet solved alignment and monitoring well enough to keep scaling at maximum speed \citep{pachocki2026alien}. More than 1,300 AI researchers, developers and executives of frontier labs have publicly argued for pacing capability development so that safeguards, evaluation and governance can catch up, including through US government intervention \citep{pacing2026frontier}. In this paper I grant the developers' premise in a strong form, in which safety progress responds more than proportionally to capability.

Judging whether safety keeps pace with frontier development is difficult, because risk depends on more than capability. A more capable system may cause harm in ways an earlier system cannot, but how much risk follows also depends on how, and how often, those capabilities are exercised. For example, a system confined to a chat interface presents different opportunities from one repeatedly given access to external tools or consequential decisions. Failures in safety may also be connected. Systems may rely on the same vulnerable software, infrastructure or oversight, so counting systems or uses does not capture how their risks combine. With advancing safety, some opportunities for harm may be withdrawn while others persist. For example, downloaded weights cannot be recalled, and safeguards added to later frontier models may not reach copies already in use. Restricting a tool, improving a safeguard or retiring a system may each act on a different route to harm, and judging what any of them achieves requires knowing which opportunities for failure remain.

Safety frameworks, threat models and economic models each address parts of this problem, as reviewed below. \citet{trammell2026existential} identify conditions under which faster development lowers cumulative risk, but I contend that a claim that safety is keeping pace with capability also depends on at least four further variables: 1) the number of hazardous encounters a development path generates, and how it grows with the pace of development; 2) whether failures across those encounters are independent or share common causes; 3) whether the opportunities generating encounters can be removed; and 4) whether safety progress reaches the systems that remain in use. Each could change whether faster or slower development lowers cumulative risk, and to my knowledge no current assessment estimates them holistically.

This paper asks when technological restraint, or acceleration, reduces cumulative catastrophic risk, and which assumptions about safety progress, exposure, dependence, persistence and safety reach determine the answer. I develop a hazard accounting model based on the survival-analysis identity that survival through repeated hazardous encounters is determined by cumulative hazard \citep{cox1984analysis}. Each of the four variables above enters as a separate term, alongside the danger of a single encounter. Safety progress may respond to capability, and exposure may grow with it. The model separates whether long-run risk remains bounded, how much risk is incurred and when, so pauses, slowdowns and accelerations can be compared by which of these they change and through which term.

The model is not calibrated to empirical data. It does not estimate the probability of AI-caused catastrophe, identify an optimal pace of development or rank policies; its parameters are illustrative and its results conditional on the stated architecture. The aim is to identify the quantities on which arguments about the pace of development depend, so that evidence about them can be sought.

\subsection{Related work}

Developer safety frameworks organise risk management around capability evaluations, predefined thresholds and safeguards that tighten as models approach capabilities associated with severe harm \citep{fmf2024frameworks,anthropic2026rsp,googledeepmind2026fsf}. Safety cases organise claims and evidence that a system is sufficiently safe in a stated context \citep{buhl2024safety,clymer2024safety,hilton2025safety}. Both approaches support decisions about a particular system at a particular time.

Pathway and threat models decompose routes to catastrophe, from the fault trees and influence diagrams of ASI-PATH \citep{barrett2017pathways} to systems-safety methods such as STAMP/STPA and FRAM, which treat loss of control as a property of a sociotechnical system \citep{barrett2026stamp,carlucci2026systems}. \citet{murray2025methodology} move this decomposition towards quantification of risk, linking indicators of AI capability to estimable scenario parameters. Such estimates could supply values for encounter danger in the present model, which examines how those values compose when the encounter recurs across a growing and partly dependent population of systems.

Economic models treat catastrophic risk as one side of a trade-off with growth. \citet{jones2024dilemma} examines the welfare trade-off between AI-driven growth and existential risk, including the conditions under which continued development, slowdown or cessation is preferred. \citet{trammell2026existential} share the survival foundation used in the present study, in which long-run survival requires finite cumulative risk, and show that the effect of speed on cumulative risk depends on how the hazard rate responds to the speed of development. When hazard depends only on the technology state reached (state risk), stagnating in a dangerous state is not safe, and accelerating along a given path shortens the time spent in each state, weakly lowering cumulative risk. This is a result they extend to an accrued hazardous stock. When hazard rises more than proportionally with speed (transition risk), acceleration raises cumulative risk. Trammell and Aschenbrenner place Jones's model between these cases, with risk arising from the process of development in proportion to its speed, so stagnation is safe, but moving faster along a given path leaves cumulative risk unchanged. In Trammell and Aschenbrenner's model, a policy response in which safety spending rises with wealth produces an existential-risk Kuznets curve, which they read as support for the `time-of-perils' hypothesis that existential risk is high now but will fall \citep{thorstad2023high}. These models evaluate welfare and choose policy responses, whereas the present model sets valuation aside, fixes how strongly safety responds to capability, and asks how a trajectory with that response accumulates risk rather than which response is optimal.

\citet{trammell2026existential} also note that once the risk-relevant state needs more than one feature to describe it, the effect of accelerating technology alone cannot be signed from first principles. Their conclusion that acceleration typically lowers cumulative risk rests in part on how hazardous stock is represented. In their formulation, stock accrues with time spent in each state, so passing through a dangerous phase faster accrues less of it, and the current technology state scales the hazard of the entire accumulated stock, so later safety applies to everything already accrued. For frontier AI, both features are open empirical questions. Hazardous opportunity may be created by capability progress itself as well as accruing over time, released systems persist after the state that produced them has passed, and safeguards added to later models need not reach systems already in use. The present model treats these as separate terms. Exposure that grows with the pace of development plays a role comparable to transition risk, with an explicit encounter count and dependence structure in place of a reduced-form function of the growth rate.

Prior work on adoption and repair motivates treating safety reach separately from removal. Security patches reach deployed software gradually and incompletely \citep{nappa2015clones}, new technology vintages diffuse with long lags \citep{comin2006diffusion}, and imperfect repair restores a system only partially \citep{doyen2004imperfect}. Thus, how far safety progress reaches older systems is an open question.

\section{Methods}

Table 1 defines the key terms (A) and notation (B) used throughout this work.

\begin{table}[!ht]
\centering
\caption{Key terms (A) and notation (B). Section numbers indicate where each is defined. Notes provides clarifications, and details where notation may differ in source code.}
\label{tab:notation}
\footnotesize
\noindent\textbf{A. Key terms}\par\smallskip
\begin{tabularx}{\textwidth}{@{}>{\raggedright\arraybackslash}p{3.3cm}>{\raggedright\arraybackslash}X>{\raggedright\arraybackslash}p{1.2cm}@{}}
\toprule
\textbf{Term} & \textbf{Meaning} & \textbf{Defined} \\
\midrule
Step; encounter & One tick of the model clock, with no physical duration; a single hazardous event within a step & 2.1, 2.2 \\
Encounter danger & Probability that one encounter produces catastrophe ($h_t$) & 2.2 \\
Exposure; open and closed steps & Number of realised encounters in a step ($E_t$); a step is open when exposure is positive and closed otherwise & 2.2 \\
Removable and persistent stock & Units of opportunity that generate encounters; remediation can remove removable units but not persistent ones & 2.2, 2.4 \\
Binary and graded gate & Any positive stock keeps exposure open, or exposure scales with the stock & 2.2 \\
Common and idiosyncratic accounts & The two parts of step hazard, from common failures striking every encounter in a step at once and from idiosyncratic failures at single encounters & 2.2 \\
Encounter law & Dependence among encounters within a step: independence, a fixed half-idiosyncratic share, a declining share or perfect commonality & 2.2 \\
Convergent and divergent (phase) & Total hazard is finite, leaving positive terminal survival, or infinite, leaving none & 2.1 \\
Surviving mass & Terminal survival, $S_\infty$, of a convergent trajectory & 2.1 \\
Margin & Decay rate of encounter danger minus growth rate of exposure, $\beta-\eta$; its sign decides phase under independence & 2.5 \\
Acceleration threshold & Elasticity below which faster capability growth narrows the margin, $\theta^*=1+\psi/\alpha$; $\theta=1$ under perfect commonality & 2.5 \\
Autonomous clock; elasticity & Safety that grows with modelled time alone ($\theta=0$); the proportional response of safety to capability ($\theta$) & 2.3 \\
Capability-linked and time-linked exposure & Exposure growth driven by the capability reached ($\psi$) or by modelled time alone ($\eta_{\mathrm{aut}}$); a pause slows only the former & 2.3 \\
Fixed-step, destination and terminal endpoints & Survival after a set number of steps, on first reaching a set capability, and over the indefinitely continued path & 2.3 \\
High-proliferation path & Exposure growing twice as fast as encounter danger declines ($\eta=2\beta$) & 3.1 \\
Matched profiles & A pause and half- and three-quarter-speed slowdowns with the same capability delay, reaching the same capability, safety and margin after their windows & 2.4 \\
Combined and capability-only versions & A profile with or without added safety work during its window; autonomous safety continues at baseline in both & 2.4 \\
Danger and exposure allocations & Parts of an intervention's change in cumulative hazard attributed to changed encounter danger and changed exposure, averaged over both substitution orders & 2.4 \\
Structural closure; attenuation & Positive terminal survival because exposure ends, or because hazard stays finite while exposure continues & 2.5 \\
Persistent floor & Exposure that persistent stock keeps open and remediation cannot remove & 2.5 \\
Safety reach; uptake & Whether later frontier safety reaches older units; the share an older unit receives ($a_{\mathrm{tr}}$) & 2.3 \\
Maintained and uniform selection & An older unit keeps half the encounters while newer units exist, or its share falls as newer units accumulate & 2.3 \\
Global and creation-fixed capability & An older unit's capability tracks the frontier, or stays at its level when created & 2.3 \\
\bottomrule
\end{tabularx}
\end{table}

\begin{table}[!t]
\ContinuedFloat
\centering
\caption[]{(continued) Key terms (A) and notation (B).}
\footnotesize
\noindent\textbf{B. Notation}\par\smallskip
\begin{tabularx}{\textwidth}{@{}>{\raggedright\arraybackslash}p{2.6cm}>{\raggedright\arraybackslash}X>{\raggedright\arraybackslash}p{1.2cm}>{\raggedright\arraybackslash}p{3.4cm}@{}}
\toprule
\textbf{Symbol} & \textbf{Meaning} & \textbf{Defined} & \textbf{Notes} \\
\midrule
$s_t$, $\lambda_t$ & Survival probability of step $t$ given survival to its start; step hazard, $\lambda_t=-\log s_t$ & 2.1 & \\
$\Lambda_T$, $S_T$, $S_\infty$ & Cumulative hazard and survival through $T$; terminal survival & 2.1 & \\
$\mathrm{RMST}(T)$ & Restricted mean survival time & 2.1 & In modelled steps \\
$h_t$, $\ell(h)$ & Marginal catastrophe probability per encounter; $\ell(h)=-\log(1-h)$ & 2.2 & Equals $\chi_t$ in the Pareto families \\
$\pi_t$, $\chi_t$, $\zeta$ & Harmful-action probability; catastrophe probability given harmful action; decay rate of $\pi_t$ & Table~3 & Analytic only \\
$E_t$, $L_t$ & Realised encounters; scheduled encounter load & 2.2 & \\
$R_t$, $P_t$ & Removable and persistent opportunity stock before remediation & 2.2 & Labels fixed at creation \\
$\Gamma$ & Stock-to-exposure map; binary gate $\Gamma=\mathbf{1}[R+P>0]$ or graded gate $\Gamma=R+P$ & 2.2 & Graded gate in one comparison (Section 3.6) \\
$u_t$, $c_t$, $p_t$, $\xi$ & Idiosyncratic share; common-event and idiosyncratic probabilities (H family); decay rate of $u_t$ & 2.2 & $c_t$ here is not log capability, which some source code labels \texttt{c\_t} \\
$C_t$, $Q_t$ & Capability; safety & 2.3 & $C_0=Q_0=1$ \\
$g$, $q_{\mathrm{aut}}$, $A_t$ & Capability growth rate; autonomous safety rate; autonomous safety progress, $A_t=q_{\mathrm{aut}}t$ & 2.3 & Log increments per step \\
$\theta$, $\theta^*$ & Elasticity of safety with respect to capability (log response); acceleration threshold & 2.3, 2.5 & Nonnegative; $\theta=0$ is the autonomous clock; $\theta^*$ uses capability-linked $\psi$ only \\
$X_t$, $\alpha$, $S^*$, $h_0$ & Pareto consequence multiplier; Pareto tail index; catastrophe threshold; reference danger (normalised family) & 2.3 & $S^*$ at the 0.9999 initial quantile \\
$\beta$, $\eta$ & Decay rate of encounter danger; growth rate of exposure & 2.3 & $\beta=\alpha[q_{\mathrm{aut}}+(\theta-1)g]$ \\
$\psi$, $\eta_{\mathrm{aut}}$ & Coupling of exposure growth to capability growth; autonomous exposure growth & 2.3 & $G_t=\psi\log(C_t/C_0)+\eta_{\mathrm{aut}}t$, so $\eta=\eta_{\mathrm{aut}}+\psi g$; code name \texttt{exposure\_elasticity} \\
$E_0$, $K$ & Reference exposure; logistic capacity & 2.3 & \\
$M_0$, $\kappa$, $a_t$ & Stock scale; opportunity-creation elasticity; capability-independent arrivals & 2.3 & $\kappa$ is not $\psi$ \\
$a_{\mathrm{tr}}$ & Share of later frontier safety progress received by the persistent unit & 2.3 & Code name \texttt{a}; distinct from arrivals $a_t$ \\
$F_t$, $z_P(t)$ & Frontier log-safety; persistent unit's log-safety & 2.3 & \\
$C_{P,t}$ & Persistent unit's capability: global ($C_t$) or fixed at creation ($C_1$) & 2.3 & \\
$w_{P,t}$ & Probability that the persistent unit supplies the encounter & 2.3 & Maintained or uniform selection \\
$(s,D)$, $t_0$ & Growth multiplier and duration of an intervention window; onset & 2.4 & \\
$D_{\mathrm{eq}}$, $\Delta q$, $E_Q$ & Equivalent capability delay; added safety rate; accumulated log-safety increment & 2.4 & \\
$Z_t$, $\Delta Z$ & Relative safety margin $\log Q_t-\log C_t$; post-window advantage & 2.4 & \\
$r_t$, $d_t$, $b_t$ & Remediation quota; units removed; removable arrivals & 2.4 & \\
$\Delta\Lambda$ & Change in cumulative hazard, $\Lambda^{I}-\Lambda^{B}$ & 2.4 & Negative values are reductions \\
$D_{\mathrm{sym}}$, $X_{\mathrm{sym}}$ & Danger and exposure allocations averaged over both substitution orders & 2.4 & Sum exactly to $\Delta\Lambda$ \\
\bottomrule
\end{tabularx}
\end{table}
\FloatBarrier
\subsection{Survival accounting}

In this model I represent catastrophic risk as a sequence of conditionally defined hazardous steps. Let $s_t\in[0,1]$ be the probability of surviving a modelled step $t$, conditional on survival to its start. Step hazard, cumulative hazard and survival are

\[
\lambda_t=-\log s_t,\qquad \Lambda_T=\sum_{t=1}^{T}\lambda_t,\qquad S_T=\prod_{t=1}^{T}s_t=\exp(-\Lambda_T),
\]

and for nonnegative step hazards, positive terminal survival is equivalent to finite total hazard,

\[
S_\infty>0\quad\Longleftrightarrow\quad\sum_{t=1}^{\infty}\lambda_t<\infty .
\]

This identity is standard in survival analysis \citep{clark2003survival,cox1984analysis,goel1979time,musa1984logarithmic}, I use it as an accounting framework. The model's contribution lies in how the processes generating $\lambda_t$ are specified.

Three properties of a hazard trajectory are kept distinct. Phase is whether total hazard converges, leaving positive terminal survival, or diverges, leaving none; trajectories are called convergent or divergent accordingly. Magnitude is the value of cumulative hazard when it is finite, and hence the surviving probability mass. Timing is where hazard occurs along the trajectory. With total hazard fixed, timing leaves terminal survival unchanged but alters the survival path and the restricted mean survival time,

\[
\operatorname{RMST}(T)=\sum_{t=0}^{T-1}S_t ,
\]

reported in modelled steps. For two trajectories that share an identical tail with finite hazard after the same step, the difference in their prefix hazards is preserved in their survival ratio,

\[
\frac{S_\infty^{A}}{S_\infty^{B}}=\exp\!\left[-\left(\Lambda_{\mathrm{prefix}}^{A}-\Lambda_{\mathrm{prefix}}^{B}\right)\right],
\]

so later safety improvements can reduce future hazard but cannot restore probability mass already lost. 

\subsection{Encounter danger, exposure and dependence}

Let $h_t\in[0,1]$ be the probability that one encounter at step $t$ produces catastrophe, conditional on the modelled state. I refer to $h_t$ as encounter danger; it is a marginal probability, taken before any dependence between encounters is considered. Let $E_t\in\{0,1,2,\ldots\}$ be the number of realised encounters. When encounters are conditionally independent within a step, $s_t=(1-h_t)^{E_t}$, so

\[
\lambda_t=E_t\,\ell(h_t),\qquad \ell(h)=-\log(1-h).
\]

If encounter danger on exposed steps is eventually bounded away from one, summability of $\lambda_t$ is equivalent to summability of $E_th_t$. The exact logarithmic form was used in all finite calculations. Encounter danger is capped at one, and any exposed step with $h_t=1$ fixes survival at zero.

The number of encounters is generated by a separate opportunity process. Let $R_t$ and $P_t$ be the removable and persistent dangerous-opportunity stocks available before remediation at step $t$, $L_t$ the scheduled encounter load, and $\Gamma$ a nonnegative stock-to-exposure map, with

\[
E_t=L_t\,\Gamma(R_t,P_t).
\]

Opportunity stock counts the units, such as deployed systems, access routes or released weights, that can generate encounters. For example, a unit could be one deployment of an agentic system with tool access, and an encounter one task in which its failure could contribute to catastrophe. This separates the presence of dangerous opportunity from how often it is encountered, and a step is open when $E_t>0$ and closed otherwise. Numerical runs that generate exposure from stock use the binary gate $\Gamma(R,P)=\mathbf{1}[R+P>0]$, the limiting case in which any positive stock keeps exposure fully open, except one comparison (Section 3.6) that uses the graded gate $\Gamma(R,P)=R+P$, under which exposure scales with the stock remaining. Each created unit carries an immutable removable or persistent label, and persistent stock cannot be removed by ordinary remediation (Section 2.4).

When encounter outcomes share common causes, $h_t$ and $E_t$ do not identify aggregate hazard. I therefore use a marginal-preserving family with common and idiosyncratic components (the H family), related to common-cause failure models in reliability analysis \citep{rausand2014ccf,wierman2007ccf}. An idiosyncratic failure occurs independently at a single encounter, whereas a common failure strikes every encounter in the step at once. With idiosyncratic share $u_t\in[0,1]$, define the common-event probability $c_t=(1-u_t)h_t$ and the probability $p_t=u_th_t/(1-c_t)$ that an encounter fails idiosyncratically given no common event. Each encounter still fails with probability $h_t$, and the step hazard divides exactly into two accounts,

\[
\lambda_t=\mathbf{1}[E_t>0]\,\ell(c_t)+E_t\,\ell(p_t).
\]

The first is the common account, the hazard from common failures, and the second the idiosyncratic account, the hazard from idiosyncratic failures. Setting $u_t=1$ recovers conditional independence. Setting $u_t=0$ gives perfect within-step commonality, under which encounter count no longer multiplies hazard but whether any exposure occurs still matters, and a partly idiosyncratic law ($0<u_t<1$) combines the two. The runs use four encounter laws: independence, a fixed half-idiosyncratic share, a declining share and perfect commonality (Table 2). Encounters are grouped by modelled step, not by an empirically calibrated correlation timescale.

\subsection{Model families}

The Results use four model families (Table 2). Foundational constructions use hand-specified schedules to isolate exposure, dependence and timing (Sections 3.1 to 3.3); a finite-stock family begins with a fixed stock that remediation removes (Section 3.4); a normalised clock family prescribes danger and exposure through their rates, without stock (Section 3.5); and a capability stock family creates opportunity as capability grows and carries the intervention comparisons (Sections 3.2 and 3.6). They share the accounting of Sections 2.1 and 2.2 but generate danger, exposure and stock differently, so numerical magnitudes are not comparable across families.

\begin{table}[tp]
\centering
\caption{Parameters of the four model families. Values are not empirical, and magnitudes are not comparable across families. Rates are log increments per modelled step; $v$ is steps since onset. Complete grids and further cells are given in Supplementary Sections S2 and S9. Codes in column headings identify runs in the code repository.}
\label{tab:families}
\scriptsize
\renewcommand{\arraystretch}{1.25}
\begin{tabularx}{\textwidth}{@{}>{\raggedright\arraybackslash}p{1.7cm}
		>{\hsize=1.05\hsize\raggedright\arraybackslash}X
		>{\hsize=0.85\hsize\raggedright\arraybackslash}X
		>{\hsize=1.05\hsize\raggedright\arraybackslash}X
		>{\hsize=1.05\hsize\raggedright\arraybackslash}X@{}}
\toprule
& \textbf{Foundational (F2, G2, H2)} & \textbf{Finite stock (I2)} & \textbf{Normalised clock (SC-A1, A2, A4, A6)} & \textbf{Capability stock and profiles (D2, SC-A3, A4, A6)} \\
\midrule
Results & 3.1 to 3.3; Figures 2, 3A, 4 & 3.4; Table 4 & 3.5, 3.6; Figures 5, 6 & 3.2 (Figure 3B, C); 3.6; Table 5 \\
Encounter danger & Pareto $\chi_t$; $\alpha=0.7$; $S^*=517{,}947.47$ & As foundational & $h_0=10^{-4}$; $\alpha=0.7$ (also 1.5 in the regime map) & As foundational \\
Capability & $g=0.02$ before onset, 0 after (Figures 2, 4); $g=0$ (Figure 3A) & $g=0$ & $g=0.01$, 0.02, 0.03; phase-example 0.04, 0.08 & $g_0=0.02$ \\
Safety & Rate 0.0099 from onset (Figures 2, 4); 0.0198 (Figure 3A) & $q_{\mathrm{aut}}=0$ or 0.04 & $q_{\mathrm{aut}}=0.03$ (0 in controls); $\theta$ from 0 to 2.5; main comparison $\theta=1.5$ & $q_{\mathrm{aut}}=0.01$; $\theta=0$ (Figure 3); $\theta=0$, 0.5, 1, 1.5, 2, 2.5 \\
Exposure & Binary gate $\times$ integer load: dyadic $2^{v/200}$, $2^{v/50}$ and critical residual (Figure 2); $(v+1)^{p}$, $p=0,1,2$ (Figure 3A) & Binary gate; load 1 & $E_0=10$; exponential with $\eta_{\mathrm{aut}}=0$, $\psi=0$, 0.35, 0.7 (main comparison 0.7); logistic $K=100$, 1,000, 10,000; restraint variants in Section 2.3 & Binary gate; load 1; graded gate $\Gamma=R+P$ in one comparison \\
Stock & $M_0=20$, $\kappa=0.8$; one arrival per step from step 200 (F2, H2) or 100 (G2); one unit removed per survived open step & 12 units at step 1, $(R,P)=(11,1)$; quota 1; no arrivals & None & $M_0=20$, $\kappa=0.8$; 21 units at step 1, persistent architecture $(20,1)$; quota 1; no arrivals \\
Dependence & $u=1$, $\tfrac12$, 0; halving every 200, 100 or 50 steps from step 200 (H2) & Independent & $u=1$, $\tfrac12$, 0, $\tfrac12 e^{-0.01t}$ & Independent; reach runs use one selected encounter per open step \\
Interventions & None & None & Growth rate $g$; capability profiles as in the capability-stock family & Onset $t_0=100$ (graded gate also 200); $(s,D)=(0,20)$, $(0.5,40)$, $(0.75,80)$; $D_{\mathrm{eq}}=20$; $E_Q=0.16$. Reach: $a_{\mathrm{tr}}=0$, 0.5, 1; global or creation-fixed capability; maintained or uniform selection \\
Horizon and endpoints & $T=1{,}200$, onset 200 (F2, H2); $T=1{,}599$, cut 100, terminal bounds (G2) & $T=80$ & $T=400$, 1,000; destination $\log(C_t/C_0)=6$; terminal bounds & $T=400$; infinite-horizon phase only \\
\bottomrule
\end{tabularx}
\end{table}

\FloatBarrier
\paragraph{Capability and safety}

Capability follows $\log(C_t/C_0)=gt$, and interventions change $g$ over a window, with each segment continuing from the value reached at the end of the previous one (Section 2.4). Safety follows the clock

\[
\log(Q_t/Q_0)=A_t+\theta\log(C_t/C_0),\qquad A_t=q_{\mathrm{aut}}\,t,
\]

in which $A_t$ is autonomous safety progress that accrues with modelled time, and $\theta$ is the elasticity of safety with respect to capability. The coefficient has no upper bound. Setting $\theta=0$ recovers the autonomous clock used in Sections 3.1 to 3.4; $\theta=1$ means safety grows in proportion to capability; and $\theta>1$ means safety improves more than proportionally with capability.

\paragraph{Encounter danger}

In the foundational, finite-stock and capability-stock families, an encounter draws a Pareto consequence multiplier $X_t$ with minimum one and tail index $\alpha$, and causes catastrophe when consequence severity $C_tX_t/Q_t$ reaches a fixed threshold $S^*$, set at the 0.9999 quantile of the initial distribution \citep{beirlant2016tail}. Encounter danger is then

\[
\chi_t=\min\left\{1,\left(\frac{S^*Q_t}{C_t}\right)^{-\alpha}\right\},
\]

which gives a reference danger of $10^{-4}$ at $C_t=Q_t=1$. The normalised clock family specifies the corresponding form directly,

\[
h_t=\min\left\{1,\;h_0\exp\!\left(-\alpha\left[A_t+(\theta-1)\log(C_t/C_0)\right]\right)\right\},\qquad h_0=10^{-4}.
\]

Under constant rates and before the cap at one binds, encounter danger declines as $e^{-\beta t}$ with

\[
\beta=\alpha\left[q_{\mathrm{aut}}+(\theta-1)g\right],
\]

which reduces to $\beta = \alpha(q_{\mathrm{aut}} - g)$ under the autonomous clock. The asymptotic results of Section 2.5 depend on $\beta$, not on the Pareto form that generates it.

\paragraph{Exposure and stock}

Stock and load schedules for the foundational and finite-stock families are provided in Table 2. The capability-stock family creates stock as capability grows, and the cumulative number of units created by step $t$ is

\[
M_t^{C}=\left\lceil M_0C_t^{\kappa}\right\rceil,
\]

with unit load and the binary gate, so new opportunity depends on the capability level reached rather than on elapsed time. The normalised clock family has no stock and prescribes exposure directly, either exponential,

\[
E_t=\left\lceil E_0e^{G_t}\right\rceil,
\]

or logistic with capacity $K$,

\[
E_t=\left\lceil \frac{K}{1+(K/E_0-1)e^{-G_t}}\right\rceil ,
\]

where $G_t=\psi\log(C_t/C_0)+\eta_{\mathrm{aut}}t$, $\psi$ couples exposure to the capability reached, and $\eta_{\mathrm{aut}}$ is exposure growth with time alone, so exposure grows at rate $\eta=\eta_{\mathrm{aut}}+\psi g$ while $g$ is constant. The restraint comparisons on this clock fix baseline exposure growth at $0.7g_0$ and vary its source, wholly linked to capability ($\psi=0.7$), half linked ($\psi=0.35$, $\eta_{\mathrm{aut}}=0.007$) or linked to time alone ($\psi=0$, $\eta_{\mathrm{aut}}=0.014$). Rounding up yields whole encounters (fractional exposure, Supplementary Section S8). Time begins with the first completed step at $t=1$, and $E_0$, $h_0$, $C_0$ and $Q_0$ are reference values at $t=0$, at which no encounter occurs.

\paragraph{Endpoints}

Outcomes are reported at three kinds of endpoint, and at each, catastrophe probability is one minus survival. A fixed-step endpoint gives survival $S_T$ after $T$ modelled steps ($T=400$ and $1{,}000$), comparing paths over the same elapsed time. A destination endpoint gives survival up to and including the first step at which $\log(C_t/C_0)\geq6$, comparing paths at the same capability however long each took to reach it \citep{trammell2026existential}; a faster path reaches the destination in fewer steps, and so with fewer encounters. The terminal endpoint is survival over the indefinitely continued path, $S_\infty$. Because hazard can continue after the destination is reached, the destination and terminal endpoints need not agree.

\paragraph{Safety reach}

The reach comparison (Section 3.6) relaxes the assumption that every opportunity unit receives frontier safety. The persistent unit's log-safety is

\[
z_P(t)=F_1+a_{\mathrm{tr}}\left(F_t-F_1\right),\qquad F_t=\log Q_t,
\]

where $F_1$ is frontier log-safety when the unit was created at step 1, so $a_{\mathrm{tr}}$, the unit's uptake, is the share of later frontier safety progress it receives. Its capability is either global, $C_{P,t}=C_t$, or fixed at creation, $C_{P,t}=C_1$. Each open step supplies one encounter, drawn from the persistent unit with weight $w_{P,t}$. Under maintained selection, $w_{P,t}=1/2$ while both categories exist and $1$ once removable stock is exhausted. Under uniform selection, $w_{P,t}=P_t/(R_t+P_t)$. Maintained selection represents an older system that keeps its share of use as newer systems appear, and uniform selection spreads use evenly across all units. Component probabilities are mixed before the logarithmic transform,

\[
h_t=(1-w_{P,t})\,h_{R,t}+w_{P,t}\,h_{P,t},\qquad \lambda_t=\ell(h_t),
\]

so component hazards are never summed. With global capability and $a_{\mathrm{tr}}=1$, the reach model exactly recovers the capability-stock family, in which every unit receives frontier safety.

\begin{figure}[htbp]
\centering
\includegraphics[width=\textwidth]{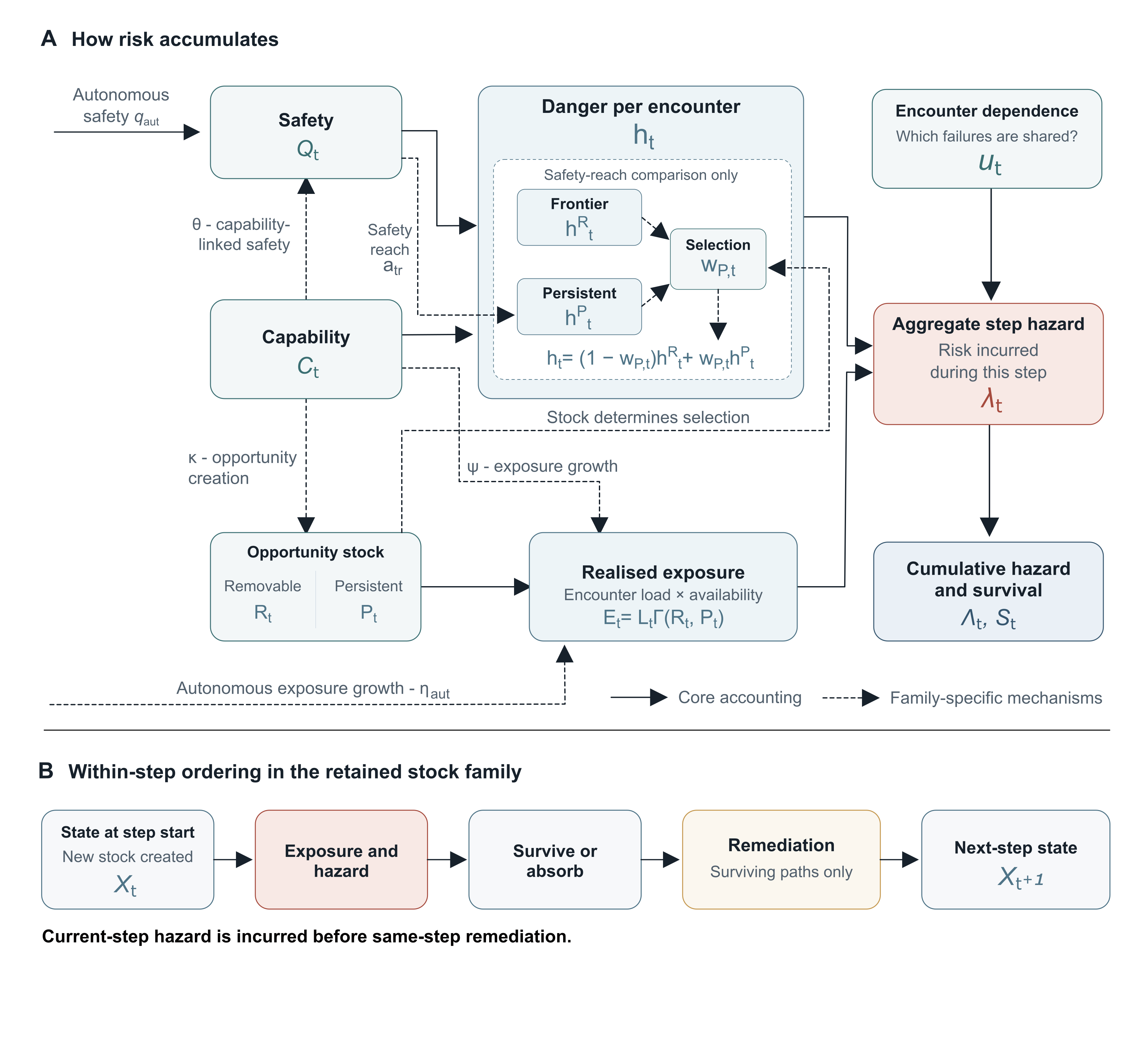}
\caption{\textbf{Causal architecture and within-step ordering of the risk model.} (A) Capability and safety modulate the danger of each encounter; opportunity stock and encounter load set realised exposure; and dependence between encounters determines how danger and exposure combine into the step hazard $\lambda_t$, which accumulates into cumulative hazard $\Lambda_t$ and survival $S_t$. Solid arrows show the principal model relations. Dashed arrows show mechanisms present in selected comparisons (Table 2): capability-linked safety ($\theta$), capability-created opportunity ($\kappa$), capability-linked exposure growth ($\psi$) and time-linked exposure growth ($\eta_{\mathrm{aut}}$), and, in the safety-reach comparison only, partial uptake of frontier safety by the persistent unit ($a_{\mathrm{tr}}$) and selection of the unit that supplies each encounter ($w_{P,t}$). Each family implements a specified subset of this architecture, and an intervention changes risk only through the component it acts on. (B) Within-step order in the capability-stock family. New stock is created at the start of the step, the step's hazard is incurred before survival is determined, and remediation acts only on surviving paths, so it cannot remove hazard already incurred.}
\label{fig:architecture}
\end{figure}

\subsection{Intervention architecture}

\paragraph{Capability profiles}

A profile $(s,D)$ multiplies baseline growth $g_0$ by $s\in[0,1]$ over the half-open window $[t_0,t_0+D)$. The window includes step $t_0$, the hazard of which is evaluated at the changed rates. The equivalent capability delay is

\[
D_{\mathrm{eq}}=(1-s)D .
\]

The profiles are a pause $(0,20)$, a half-speed slowdown $(0.5,40)$ and a three-quarter-speed slowdown $(0.75,80)$, each beginning at $t_0=100$ (200 in sensitivity checks) with $D_{\mathrm{eq}}=20$. Each is run in two versions. A combined version, such as the combined pause, pairs the slowdown with added safety work, raising the autonomous safety rate by $\Delta q$ over the window so that the accumulated log-safety increment is $E_Q=\Delta q\,D=0.16$ in every profile. A capability-only version slows capability alone. In both versions autonomous safety continues at its baseline rate. With relative safety margin $Z_t=\log Q_t-\log C_t$, the post-window margin advantage over baseline is

\[
\Delta Z=(1-\theta)\,g_0D_{\mathrm{eq}}+E_Q ,
\]

which remains fixed once intervention and baseline share the same rates. Matched profiles therefore reach the same capability, safety and margin after their windows and differ in the hazard accumulated on the way there. On the normalised clock with exponential exposure, a profile leaves capability $g_0D_{\mathrm{eq}}$ below baseline after its window, which raises log encounter danger by $\alpha[(\theta-1)g_0D_{\mathrm{eq}}-E_Q]$ and lowers log exposure by $\psi g_0D_{\mathrm{eq}}$. Under independence, later step hazard therefore falls only when $\theta<1+\psi/\alpha+E_Q/(g_0D_{\mathrm{eq}})$, which for a capability-only profile ($E_Q=0$) is the acceleration threshold $\theta^*$ (Section 2.5).

\paragraph{Remediation}

Ordinary remediation removes $d_t=\min(R_t,r_t)$ removable units after survival through step $t$, where $r_t$ is an integer quota. Persistent stock is unaffected and unused quota is not banked, so with removable arrivals $b_{t+1}$ the backlog follows

\[
R_{t+1}=\max\{0,R_t-r_t\}+b_{t+1}
\]

\citep{lindley1952queues}. All main-text runs use a quota of one unit per survived open step (Supplementary Section S6).

\paragraph{Update order}

Within each step, new stock is created and labelled, and exposure and hazard are evaluated before remediation, which acts only on surviving paths and so cannot remove hazard already incurred (Figure 1B; Supplementary Section S2).

\paragraph{Decomposition}

Intervention effects are reported as $\Delta\Lambda=\Lambda^{I}-\Lambda^{B}$, the change in cumulative hazard relative to baseline, so negative values are reductions. To divide an effect between changed encounter danger and changed exposure, let $F_{jk}$ be the cumulative hazard obtained with the danger sequence of path $j$ and the exposure sequence of path $k$, where $B$ denotes baseline and $I$ intervention, both evaluated under the same encounter law. Substituting danger before exposure, and exposure before danger, gives two allocations, and I report their averages, a two-factor Shapley decomposition,

\[
D_{\mathrm{sym}}=\tfrac12\left[(F_{IB}-F_{BB})+(F_{II}-F_{BI})\right],\qquad
X_{\mathrm{sym}}=\tfrac12\left[(F_{BI}-F_{BB})+(F_{II}-F_{IB})\right].
\]

The two averages sum exactly to $\Delta\Lambda$, so the interaction between danger and exposure is shared between them rather than reported as a separate term. On steps where exposure is closed, encounter danger is reconstructed from capability and safety rather than read from the masked hazard. The reach comparison uses the same construction, with the selection weights substituted in place of exposure. The allocation is an accounting convention, not a unique causal partition.

\subsection{Asymptotic classification and bounds}

Infinite-horizon phase was established analytically from the specified infinite sequences, not inferred from finite simulations. I write $a_t\asymp b_t$ when the ratio $a_t/b_t$ is eventually bounded above and below by positive constants. Under conditional independence with $h_t\asymp e^{-\beta t}$, $E_t\asymp e^{\eta t}$, $\beta>0$ and encounter danger eventually below one, aggregate hazard is summable when $\beta>\eta$ and divergent when $\beta<\eta$, so the margin $\beta-\eta$ decides the phase. Table 3 extends these conditions to the H family and to declining harmful-action propensity, and gives each margin's derivative with respect to $g$ under the clock. The independent margin's derivative, $\alpha(\theta-1)-\psi$, is negative, so faster growth narrows the margin, whenever $\theta$ is below the acceleration threshold $\theta^*=1+\psi/\alpha$, and under perfect commonality the threshold is $\theta=1$. Under these two-sided assumptions, equality is divergent. When only the leading exponential rates are specified, the outcome at equality depends on the residual sequence, the subexponential factor that remains (for example, $1/t$ or $1/t^2$), which was then classified directly rather than by its exponent (Sections 3.1 and 3.3).

Two routes to positive terminal survival are distinguished. Structural closure occurs when exposure has finite support, so that $E_t=0$ after some finite step. Attenuation occurs when exposure continues indefinitely but aggregate hazard remains summable. Persistent stock can prevent closure without preventing attenuation, and remediation acting only on removable stock cannot lower exposure below the floor that persistent stock keeps open (Supplementary Section S6).

Terminal survival in convergent cases was bounded rather than extrapolated. Finite prefixes were evaluated deterministically and tails bounded analytically in double precision, without interval-arithmetic certification (Supplementary Section S5). Divergent cases are assigned zero terminal survival analytically. For logistic exposure, the share of total hazard accrued before each path's first completed step at or beyond 90\% of capacity was bounded in the same way. Terminal magnitudes were not evaluated for the capability-stock and reach runs, for which only phase is classified.

\begin{table}[htbp]
\centering
\caption{Regular-tail conditions for positive terminal survival.}
\label{tab:conditions}
\scriptsize
\renewcommand{\arraystretch}{1.25}
\begin{tabularx}{\textwidth}{@{}>{\raggedright\arraybackslash}p{2.3cm}>{\raggedright\arraybackslash}p{2.9cm}>{\raggedright\arraybackslash}p{2.1cm}>{\raggedright\arraybackslash}X>{\raggedright\arraybackslash}p{2.6cm}@{}}
\toprule
\textbf{Encounter law} & \textbf{Regular assumptions} & \textbf{Positive-survival condition} & \textbf{Equality case} & \textbf{Margin derivative under the clock} \\
\midrule
Independent & $h_t\asymp e^{-\beta t}$, $E_t\asymp e^{\eta t}$ & $\beta>\eta$ & Divergent under two-sided comparability; with leading rates only, decided by the residual sequence & $\alpha(\theta-1)-\psi$ \\
Independent with declining propensity & $\pi_t\asymp e^{-\zeta t}$, $\chi_t\asymp e^{-\beta t}$, $E_t\asymp e^{\eta t}$ & $\beta+\zeta>\eta$ & Divergent under two-sided comparability; with leading rates only, decided by the residual sequence & Not used with the clock \\
H, fixed positive idiosyncratic share & As independent, with $u_t$ fixed in $(0,1]$ & $\beta>\eta$ & Divergent under two-sided comparability; with leading rates only, decided by the residual sequence & $\alpha(\theta-1)-\psi$ \\
H, declining idiosyncratic share & As independent, with $u_t\asymp e^{-\xi t}$ & $\beta>0$ and $\beta+\xi>\eta$ & Divergent under two-sided comparability; with leading rates only, decided by the residual sequence & Common account: $\alpha(\theta-1)$; idiosyncratic account: $\alpha(\theta-1)-\psi$ \\
H, factorised & All sequences above & $\beta+\zeta>0$ and $\beta+\zeta+\xi>\eta$ & Divergent under two-sided comparability; with leading rates only, decided by the residual sequence & Not used with the clock \\
Perfect within-step commonality ($u_t=0$) & $h_t\asymp e^{-\beta t}$ on exposed steps & $\beta>0$ ($\beta+\zeta>0$ if factorised) & $\sum\ell(h_t)$ over exposed steps checked directly & $\alpha(\theta-1)$ \\
\bottomrule
\end{tabularx}

\vspace{0.6ex}
\begin{minipage}{\textwidth}
\scriptsize
Rates are per modelled step, and $a_t\asymp b_t$ means the ratio $a_t/b_t$ is eventually bounded above and below by positive constants. Rows containing $\pi_t$ factorise encounter danger as $h_t=\pi_t\chi_t$, where $\pi_t$ is the probability of a harmful action and $\chi_t$ the probability of catastrophe given that action; this factorisation enters only these analytic conditions and was not used in any numerical run. The final column gives the derivative of each margin with respect to capability growth $g$ under the safety clock of Section 2.3, where $\beta=\alpha[q_{\mathrm{aut}}+(\theta-1)g]$ and $\eta=\eta_{\mathrm{aut}}+\psi g$, so that the independent margin is $\beta-\eta=\alpha[q_{\mathrm{aut}}+(\theta-1)g]-\eta_{\mathrm{aut}}-\psi g$. In general form, $d(\beta-\eta)/dg=d\beta/dg-d\eta/dg$; the danger specifications of Section 2.3 supply only $d\beta/dg=\alpha(\theta-1)$, and the exposure specification supplies $d\eta/dg=\psi$. These derivatives describe regular exponential tails. They are not derivatives of cumulative hazard, do not rank finite risks, and do not on their own identify a phase crossing.  The acceleration threshold $\theta^*=1+\psi/\alpha$ sets the independent derivative to zero; because time-linked exposure growth $\eta_{\mathrm{aut}}$ does not depend on $g$, only the capability-linked coupling $\psi$ enters it.
\end{minipage}
\end{table}
\FloatBarrier
\subsection{Scope and materials}

The model is a synchronised discrete state-transition architecture, and a modelled step is not assigned a physical duration. Arrivals, load and exposure are counts per step, the remediation quota applies per survived step, H-family dependence groups encounters within a step, and RMST is measured in steps. Supplying a physical step width would rescale every rate by the same factor and leave the rate inequalities unchanged. All evaluations used a single fixed step resolution and were not repeated under a finer step.

No parameter was calibrated to empirical estimates of capability growth, deployment, encounter danger, dependence, remediation, safety uptake or selection. Parameters were chosen to instantiate mechanisms and probe analytic boundaries. The comparisons of Supplementary Section S9 followed a dated specification, with predictions recorded before they were run (code repository, commit 4636080, dated 16 November 2026). The model contains no strategic actors, endogenous budgets or welfare criterion.

All results were reproduced exactly in a pinned Python environment (Code availability).

\section{Results}

Sections 3.1 to 3.4 hold safety on an autonomous clock and examine how exposure, timing, dependence and persistence determine cumulative risk. Sections 3.5 and 3.6 then let safety respond to capability and ask when faster or slower development lowers that risk.

\subsection{Aggregate exposure, rather than encounter safety alone, determines survival}

Under conditionally independent encounters, each encounter becomes safer whenever $q_{\mathrm{aut}}>g$, but positive terminal survival requires encounter danger to fall faster than exposure grows, $\alpha(q_{\mathrm{aut}}-g)>\eta$ (Section 2.5).

Which rate is larger decides whether cumulative hazard converges (Figure 2A). When encounter danger declined faster than exposure grew ($\eta=\beta/2$), step hazard declined after exposure onset. On a high-proliferation path, with exposure growing twice as fast as encounter danger declined ($\eta=2\beta$), step hazard rose even though each encounter became steadily safer (Figure 2B). By 1,000 steps after onset, cumulative post-onset hazard reached 170.295, leaving survival from onset of $1.10\times10^{-74}$. At the boundary $\beta=\eta$, a $1/t$-type residual diverges and a $1/t^{2}$-type residual converges, yet after 1,000 steps their cumulative hazards were only 0.329 and 0.236 (Figure 2C), so phase here follows from the form of the tail, not from simulation.

\begin{figure}[htbp]
\centering
\includegraphics[width=\textwidth,height=0.72\textheight,keepaspectratio]{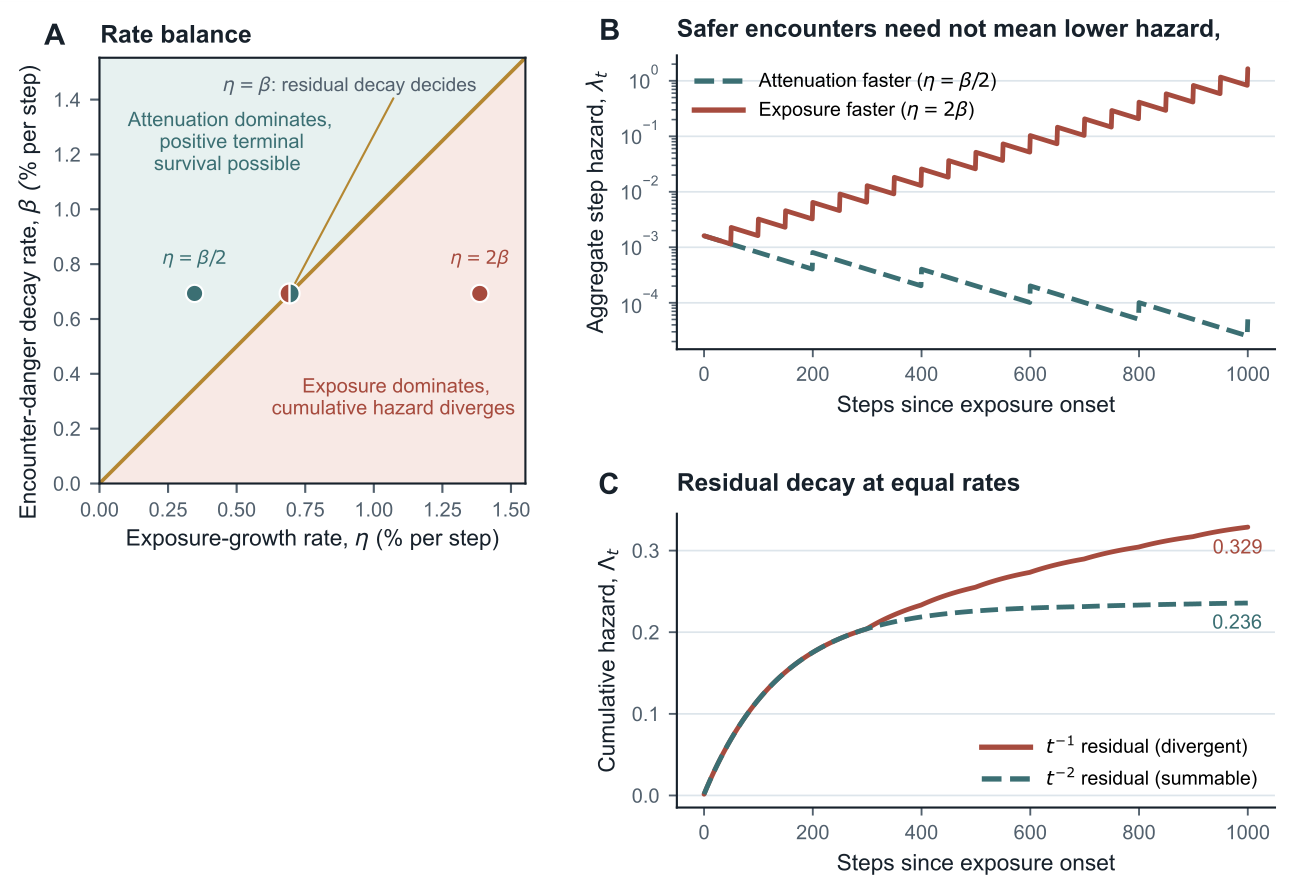}
\caption{\textbf{Encounter-danger attenuation against exposure growth under conditionally independent encounters.} (A) Analytic rate map for conditionally independent encounters with encounter danger declining at exponential rate $\beta$ and exposure growing at rate $\eta$. Under the regular-tail assumptions, aggregate hazard is summable when $\beta>\eta$ and divergent when $\beta<\eta$; residual terms determine convergence at equality. Points locate the evaluated constructions, with the split point representing both balanced-rate residual cases. (B) Aggregate step hazard, $\lambda_t=E_t[-\log(1-h_t)]$, for two trajectories sharing encounter-danger attenuation but differing in exposure growth. Jumps reflect discrete increases in realised exposure. (C) Cumulative post-onset hazard for balanced leading rates with $t^{-1}$ and $t^{-2}$ residuals. The former is divergent and the latter summable. Panels B and C show deterministic trajectories through 1,000 steps after exposure onset (step 200); their infinite-horizon classifications follow from analytic results rather than the finite plots.}
\label{fig:ratemap}
\end{figure}

\FloatBarrier
\subsection{Phase does not determine surviving mass or the value of timing}

Phase decides whether any probability mass survives indefinitely, but not how much. With encounter danger declining at the same rate in each case, raising the polynomial order of exposure from $p=0$ to 1 and 2 gave terminal survival, bounded analytically, of 0.991, 0.589 and $8.74\times10^{-34}$ (Figure 3A). All three trajectories had finite cumulative hazard, and thus positive terminal survival, yet their surviving mass differed by more than 30 orders of magnitude.

Three matched profiles, a pause and slowdowns to half and three-quarter speed, reached the same final capability and safety (Figure 3B) but accumulated different hazard on the way. Survival at step 400 was 0.8593 for the pause, 0.8569 for the half-speed slowdown and 0.8555 for the three-quarter-speed slowdown, with restricted mean survival times of 382.54, 381.76 and 381.37 modelled steps (Figure 3C). Under the autonomous clock ($\theta=0$), the pause lowered cumulative hazard at step 400 by 0.0688 relative to baseline. Of this, the danger allocation (Section 2.4) contributed $-0.0663$, because safety kept growing while capability paused, and the exposure allocation $-0.0025$, from thirteen steps (107 to 119) that only the pause closed under the binary gate. Arriving at the same capability and safety did not erase the hazard already incurred. Timing mattered even at fixed total hazard, because delaying the same encounters raised restricted mean survival time without changing terminal survival (Supplementary Section S3.4).

\begin{figure}[htbp]
\centering
\includegraphics[width=\textwidth,height=0.72\textheight,keepaspectratio]{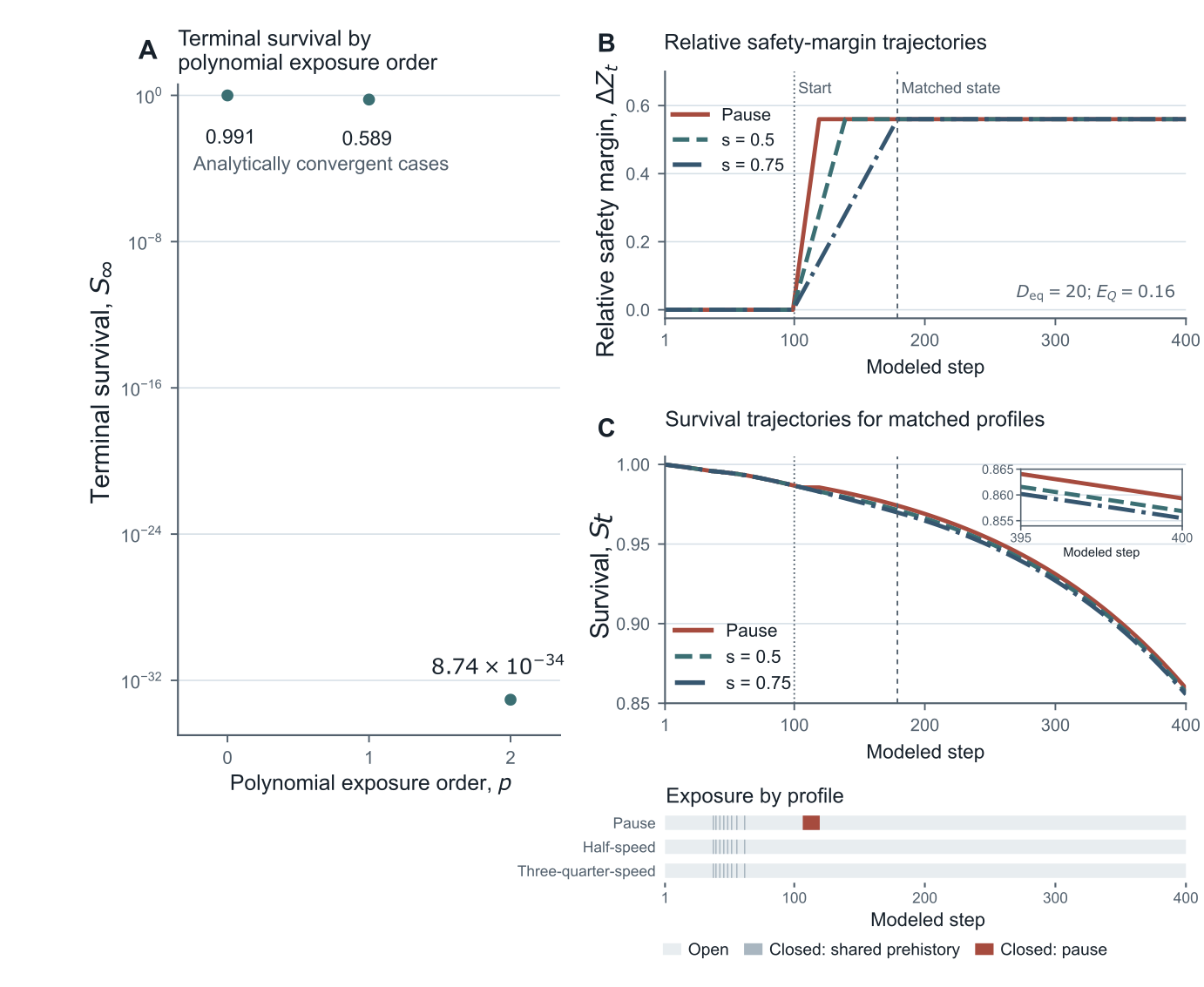}
\caption{\textbf{Surviving mass within a convergent phase, and cumulative hazard under matched slowing profiles.} (A) Bounded terminal survival for polynomial exposure orders $p=0,1,2$, all analytically convergent and sharing the same positive encounter-danger decay exponent. Points show bound midpoints; the bounds here are narrower than the markers. (B) Relative safety-margin trajectories, $\Delta Z_t=Z_t-Z_t^{\mathrm{baseline}}$, where $Z_t=\log Q_t-\log C_t$, for a pause and two partial slowdowns with matched capability delay $D_{\mathrm{eq}}=20$ and accumulated log-safety increment $E_Q=0.16$. (C) Survival for the same profiles, with an inset magnifying steps 395--400. Interventions begin at step 100; capability, safety, and current hazard coincide within numerical tolerance from step 179, while survival remains different because earlier cumulative hazard differs. Panels B and C use baseline log-growth increments $g_0=0.02$, $q_{\mathrm{aut}}=0.01$ and a 400-step horizon. Panel A uses a separate exposure construction. Survival differences reflect conditional-danger histories and, for the full pause, thirteen avoided exposure steps (107--119); partial slowdowns close no additional gates. The danger/exposure split averages both substitution orders and is an accounting allocation, rather than a uniquely identified causal partition. The strip beneath panel C marks steps on which each profile's exposure gate was closed. Eight early closures shared by all profiles cancel in matched contrasts, and only the pause closes steps 107 to 119.}
\label{fig:timing}
\end{figure}

\FloatBarrier
\subsection{Marginal encounter danger and exposure do not identify aggregate risk}

 With encounter danger and exposure held identical, a fixed positive idiosyncratic share (the fraction of failures that occur independently) kept the independent boundary $\beta>\eta$ but changed how much hazard accumulated. On the same high-proliferation path as Section 3.1 ($\eta = 2\beta$), independent encounters and a fixed half-idiosyncratic share were analytically divergent, whereas perfect commonality after onset was convergent (Figure 4A, B). Through 1,000 steps after onset, cumulative post-onset hazard was 170.295 under independence, 85.264 under half-idiosyncratic dependence and 0.233 under perfect commonality. Partial commonality thus halved cumulative hazard over this window without changing its phase.

Three further trajectories held encounter danger and exposure fixed while the idiosyncratic share, starting from one at exposure onset, halved every 200, 100 or 50 steps (Figure 4C). With $u_t\asymp e^{-\xi t}$, convergence requires both the common and idiosyncratic accounts to be finite (Section 2.2). The common account requires $\beta>0$, which held here, and the idiosyncratic account requires $\beta+\xi>\eta$. With $\beta=\ln(2)/100$ and $\eta=\ln(2)/50$, the share therefore had to halve faster than every 100 steps. Halving every 200 steps was too slow, and that trajectory diverged. Halving every 100 steps fell exactly on the boundary, and with the share halving in discrete jumps (Supplementary Section S2), this trajectory also diverged. Halving every 50 steps was fast enough, and the trajectory converged. A declining idiosyncratic share could therefore offset exposure proliferation in this family, provided the common account was also finite.

\begin{figure}[htbp]
\centering
\includegraphics[width=\textwidth,height=0.77\textheight,keepaspectratio]{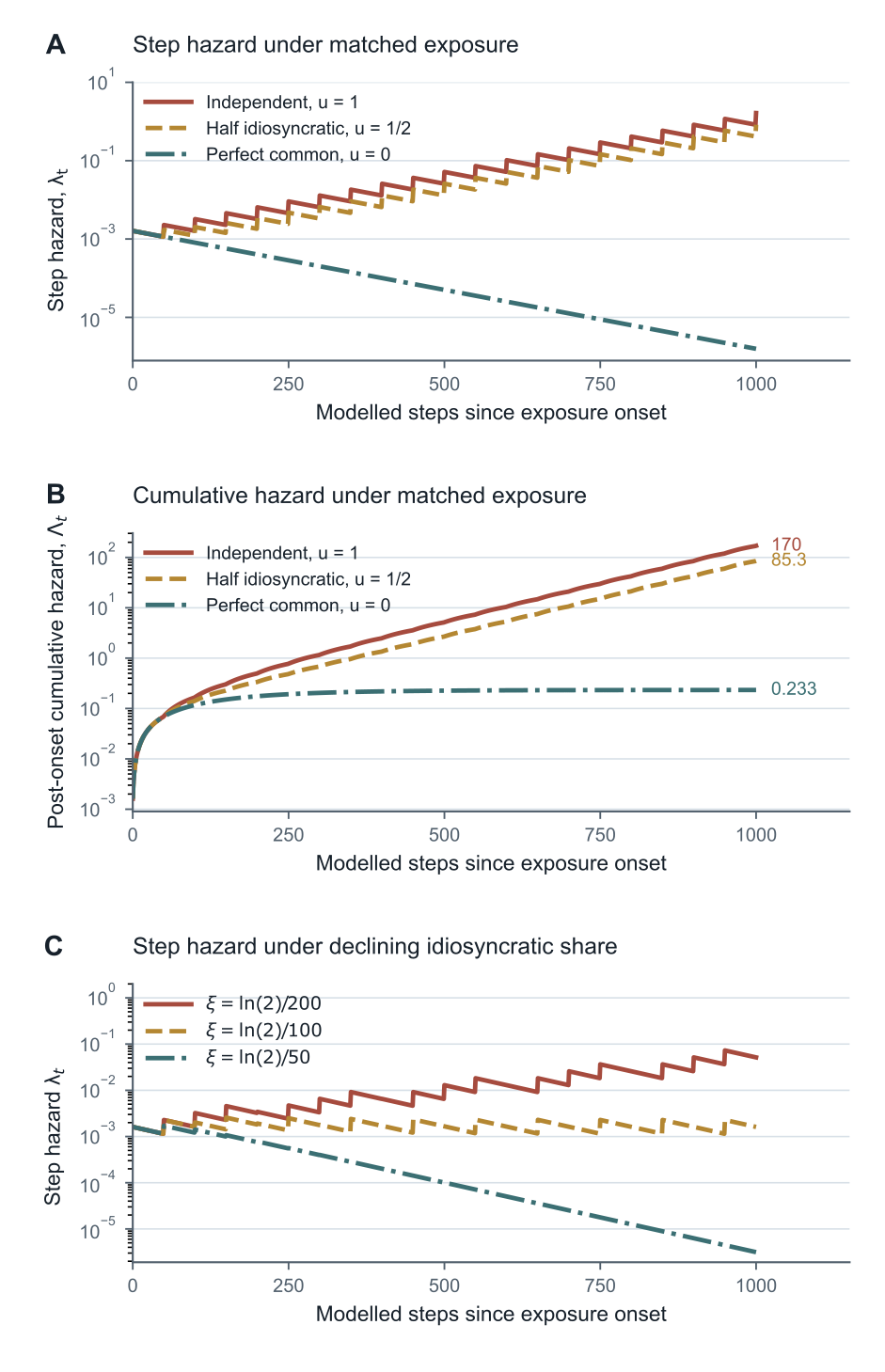}
\caption{\textbf{Aggregate hazard under matched encounter risk and exposure with different within-step dependence.} All scenarios share the same encounter-danger and exposure sequences. (A) Step hazard under independent encounters ($u=1$), a fixed half-idiosyncratic share ($u=1/2$), and perfect within-step commonality ($u=0$). Here, $u$ specifies the idiosyncratic share in the marginal-preserving dependence family. (B) Cumulative post-onset hazard for the same scenarios; labels give values at the displayed horizon. Independence and half-idiosyncratic dependence are analytically divergent, whereas perfect commonality is convergent. (C) Step hazard when the idiosyncratic share starts at one and halves every 200, 100, or 50 modelled steps, corresponding to $\xi=\ln(2)/200$, $\ln(2)/100$, and $\ln(2)/50$. These schedules are respectively divergent, divergent, and convergent. The equality-case verdict applies to the specified dyadic schedule. Staircase features arise from discrete exposure and share updates. All vertical axes are logarithmic; cumulative values include the onset step. Asymptotic classifications follow from analytical results, not the finite plotting horizon. Marginal encounter risk is held fixed, so note the comparison has no bearing on whether common-mode vulnerability is protective in general.}
\label{fig:dependence}
\end{figure}

\FloatBarrier
\subsection{Persistence removes closure, not every route to survival}

Persistence keeps exposure open, but survival then depends on whether danger keeps falling. Two evaluations with one persistent and eleven removable units differed only in autonomous safety growth, $q_{\mathrm{aut}}=0$ or $q_{\mathrm{aut}}=0.04$, and once the removable stock was exhausted the persistent unit kept exposure open (Table 4). Survival at step 80 was similar, but terminal outcomes differed. Without safety growth, constant encounter danger made cumulative hazard divergent and terminal survival zero. With it, encounter danger decayed at rate $\beta=0.028$, so cumulative hazard was summable and terminal survival positive.

\begin{table}[htbp]
\centering
\caption{Persistent opportunity and survival in finite-stock evaluations.}
\label{tab:finite}
\small
\begin{tabular}{@{}cccc@{}}
\toprule
\textbf{Safety growth $q_{\mathrm{aut}}$} & $\Lambda_{80}$ & $S_{80}$ & \textbf{Terminal survival} \\
\midrule
0 & 0.00800 & 0.99203 & Zero \\
0.04 & 0.00315 & 0.99686 & Positive \\
\bottomrule
\end{tabular}

\vspace{0.6ex}
\begin{minipage}{0.92\textwidth}
\footnotesize
Both evaluations begin with twelve units, eleven removable and one persistent, with no subsequent creation, fixed capability, unit load, independent encounters, a binary exposure gate and a remediation quota of one unit per survived open step. On both paths the removable stock is exhausted after step 11, conditional on survival, and exposure never closes. Exposure is evaluated before remediation. $\Lambda_{80}$ and $S_{80}$ denote cumulative hazard and survival at step 80. Terminal classifications and non-closure follow from analytical results. The effect of faster remediation is reported in Supplementary Section S6.
\end{minipage}
\end{table}

\FloatBarrier
\subsection{Faster development raises cumulative risk unless safety outpaces capability by a margin}

From here, safety could respond to capability through $\theta$, and exposure could grow with capability through $\psi$ (Section 2.3). In the simplest case, with no autonomous safety, no capability-linked exposure and $\theta=1$, encounter danger stayed constant, so the growth rate left cumulative hazard unchanged at any fixed step. Faster growth reached the destination sooner, in 600, 300 and 200 steps for capability growth rates $g=0.01$, 0.02 and 0.03, and survival to it rose from 0.549 to 0.741 and 0.819 under independent encounters. Terminal survival was zero in all three cases, because hazard was constant and exposure permanent.

Setting $\theta=1.5$ granted the optimistic premise that safety improved more than proportionally with capability, so faster growth made each encounter less dangerous. With $\psi=0.7$, it also created more encounters. Whether faster growth helped or harmed depended on the encounter law, with marginal encounter danger and exposure matched across laws (Figure 5C). Raising $g$ from 0.01 to 0.03 raised terminal catastrophe probability from 5.71\% to 9.18\% under independence, from 3.09\% to 4.85\% under a fixed half-idiosyncratic share and from 2.11\% to 2.63\% under a declining share, but lowered it from 0.40\% to 0.31\% under perfect within-step commonality. All twelve trajectories converged, so the encounter law reversed the direction of the growth effect without changing the phase.

More generally, under the clock, faster growth adds $\alpha(\theta-1)$ per unit of $g$ to the rate at which encounter danger falls, and $\psi$ to the rate at which exposure grows, so it worsens the independent margin whenever $\theta<\theta^*=1+\psi/\alpha$ (Table 3). Across $\theta$ from 0 to 2.5, $\psi$ of 0, 0.35 and 0.7, and $\alpha$ of 0.7 and 1.5, the sign of the change in terminal catastrophe probability followed this threshold in all 492 comparisons with a resolved sign, with no reversal between endpoints (Figure 5A, B; Supplementary Section S9). Under perfect commonality, where exposure count does not enter hazard, the threshold fell to $\theta=1$. The tail index also set the threshold, which with $\psi=0.7$ was 2.0 at $\alpha=0.7$ but 1.47 at $\alpha=1.5$, so the heavier the consequence tail, the further safety had to outpace capability. Exactly at $\theta^*$, faster growth lowered risk slightly, a residual not interpreted here (Supplementary Section S9). The encounter law could also decide the phase. Raising $g$ from 0.04 to 0.08 turned the independent margin negative, and terminal catastrophe probability rose from 13.40\% to 100\%, yet risk to the destination was similar, 8.97\% and 9.50\%, concealing the change of phase (Supplementary Section S9).

Because exponential exposure cannot grow forever, the comparison was repeated with logistic exposure saturating at capacities $K=100$, 1,000 and 10,000. Every trajectory then converged with a positive margin, yet faster growth still increased terminal catastrophe probability under the three partly idiosyncratic laws and decreased it under perfect commonality, at every capacity and endpoint (Figure 5C). Under independence, raising $g$ from 0.01 to 0.03 added 0.67, 2.30 and 3.07 percentage points at the three capacities, against 3.47 under exponential exposure. On every path, at least 99.33\% of total hazard accrued before exposure reached 90\% of its capacity, and each comparison already had its terminal sign by then. Under the partly idiosyncratic laws, faster growth therefore improved the margin yet raised total risk.

\begin{figure}[htbp]
\centering
\includegraphics[width=\textwidth,height=0.72\textheight,keepaspectratio]{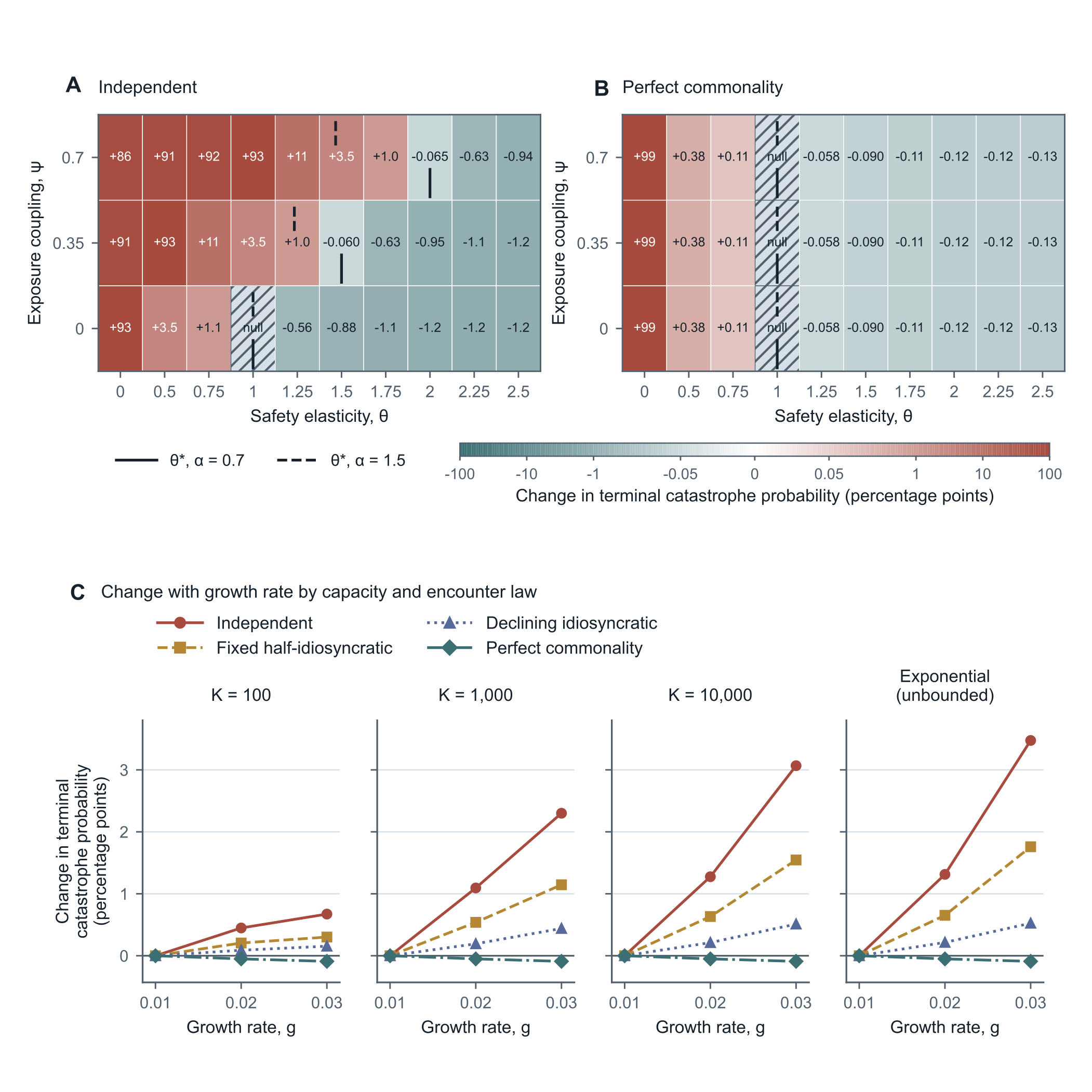}
\caption{\textbf{Effect of faster capability growth on terminal catastrophe probability.} (A, B) Change in terminal catastrophe probability, in percentage points, when capability growth rises from $g=0.01$ to 0.03, over the elasticity of safety $\theta$ and the exposure coupling $\psi$, under independent encounters (A) and perfect within-step commonality (B), at $\alpha=0.7$. Fill uses a diverging symmetric-log scale centred at zero, with linear threshold 0.05 points; decreases are teal and increases red. Hatched cells are pairs in which both paths diverge, or comparisons that are null. Solid ticks mark the acceleration threshold, $\theta^*=1+\psi/\alpha$ in A and $\theta^*=1$ in B, and dashed ticks mark the corresponding threshold at $\alpha=1.5$. Every resolved comparison has the sign that the threshold predicts; Supplementary Figure S1 shows all four encounter laws at both values of $\alpha$. (C) Change in terminal catastrophe probability from each encounter law's value at $g=0.01$, in percentage points, at $\theta=1.5$ and $\psi=0.7$, under logistic exposure with capacities $K=100$, 1,000 and 10,000 and under exponential exposure. Risk rises under the three laws with idiosyncratic failures and falls under perfect commonality, whose values are identical across capacities because its hazard does not depend on encounter count. All paths in C have finite cumulative hazard, and terminal bounds are narrower than the markers. Normalised clock with $q_{\mathrm{aut}}=0.03$, $\eta_{\mathrm{aut}}=0$, $E_0=10$ and $h_0=10^{-4}$. Probabilities are model illustrations, not calibrated forecasts.}
\label{fig:growth}
\end{figure}

\FloatBarrier
\subsection{The effect of restraint depends on what a pause freezes and on safety reach}

Run on the normalised clock (Section 2.4), the pause profiles showed how restraint changes once safety responds to capability. After the window, a capability-only pause lowers step hazard under partly idiosyncratic laws only when $\theta<\theta^*$, the threshold that also signs the effect of acceleration (Section 2.4; Figure 6). At $\theta=1.5$ and $\psi=0.7$, the capability-only pause lowered terminal catastrophe probability from 7.02\% by 0.19 percentage points when exposure growth tracked capability, left it within 0.01 points when half of it did, and raised it by 0.22 points when exposure grew with time alone. The combined pause, with added safety work, lowered it by 0.33 and 0.15 points in the first two cases but still raised it by 0.04 points in the third. Restraint therefore helped at high elasticity only insofar as it also held back exposure, roughly the difference between pausing deployment and pausing training alone.

The endpoint mattered more for restraint than for acceleration. Growth-rate comparisons never changed sign between endpoints, but 229 restraint comparisons did, all raising risk to the destination while lowering terminal risk, because a slower path takes longer to reach the same capability and meets more encounters on the way.

Under the binary gate of the capability-stock family, the pause's exposure benefit depended on draining a small backlog, and one persistent unit removed it (Supplementary Section S9). With a graded gate, exposure scaled with stock, and the combined pause lowered catastrophe probability at step 400 from 53.6\% by 12.4 percentage points at onset 100 and by 9.3 at onset 200. A persistent unit then left the exposure allocation unchanged, because the pause never brought exposure near its floor.

\begin{figure}[tp]
\centering
\includegraphics[width=\textwidth,height=0.72\textheight,keepaspectratio]{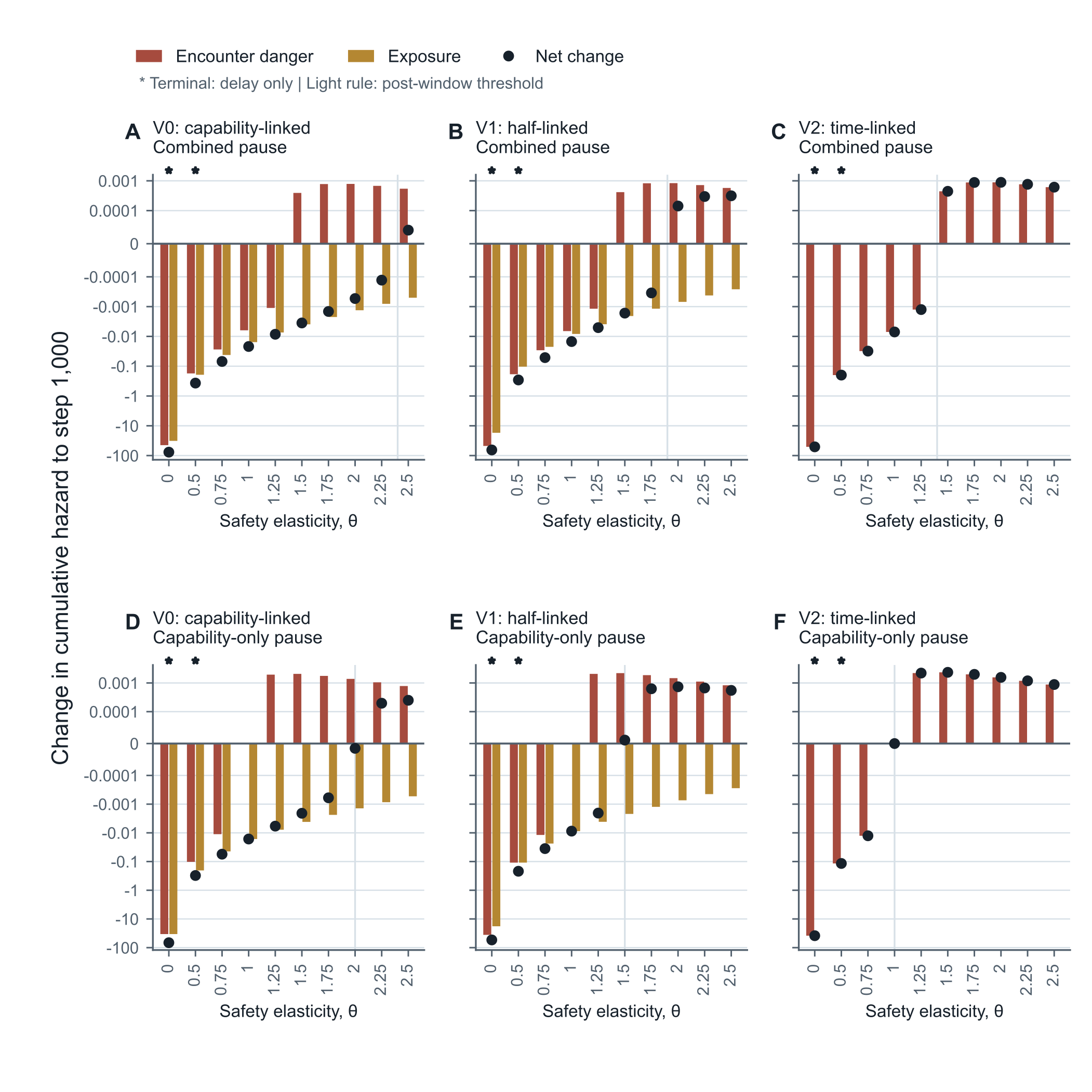}
\caption{\textbf{Danger and exposure allocations of a full pause on the normalised clock, by elasticity of safety $\theta$.} Bars show the danger allocation $D_{\mathrm{sym}}$ and the exposure allocation $X_{\mathrm{sym}}$ of the change in cumulative hazard to step 1,000, averaged over both substitution orders; markers show the net change, which equals their sum. Negative values are reductions. Top row (A to C), combined pause, with capability delay $D_{\mathrm{eq}}=20$ and accumulated safety increment $E_Q=0.16$; bottom row (D to F), capability-only pause. Columns show exposure growth linked to capability (V0; A, D), half linked to capability and half to time (V1; B, E), and linked to time alone (V2; C, F), with the same baseline exposure path in every column. Under V2 the pause leaves exposure unchanged, so the exposure allocation is zero. Vertical lines mark the threshold below which the pause lowers later step hazard, $\theta=1+\psi/\alpha+E_Q/(g_0D_{\mathrm{eq}})$ with $\psi$ the capability-linked coupling: 2.0, 1.5 and 1.0 for the capability-only pause and 2.4, 1.9 and 1.4 for the combined pause. The net effect also includes hazard incurred during the window. Asterisks mark values of $\theta$ at which both arms diverge, so terminal catastrophe is certain and the pause only delays it. The vertical axis uses a symmetric-log scale with linear threshold $10^{-4}$, shared within each row. Normalised clock with $\alpha=0.7$, total exposure coupling 0.7, $g_0=0.02$, $q_{\mathrm{aut}}=0.03$, $E_0=10$, $h_0=10^{-4}$, onset at step 100 and independent encounters. Values are model quantities under illustrative parameters, not estimates.}
\label{fig:pause}
\end{figure}
\FloatBarrier

The comparisons above credited frontier safety progress to every opportunity unit. In a final comparison, the persistent unit received only a share $a_{\mathrm{tr}}$ of later safety progress, and a selection rule set how often it supplied the encounter, with total use held fixed (Section 2.3). Under global capability, the persistent unit's capability tracks the frontier, as it would if deployed capability grew through tools and scaffolding rather than through the unit's own weights. With $\theta=1$ and the same frontier capability and safety path in every scenario, catastrophe probability at step 400 ranged from 1.3\% to 61.7\% (Table 5). Without uptake, the outcome hinged on use. Under uniform selection, where the persistent unit's share declined as removable units accumulated, catastrophe probability rose only from 1.3\% to 2.1\%. Under maintained selection, which kept half the encounters with it while removable stock existed, it reached 61.7\% by step 400 on a path where catastrophe was eventually certain. With capability fixed at creation, the same scenario reached 2.6\% by step 400, but the persistent unit's danger stayed constant, so terminal survival was again zero at any pace. Sustained use without uptake made catastrophe certain, and capability gained after release set how quickly it came.

\begin{table}[!ht]
	\centering
	\caption{Cumulative hazard and catastrophe probability at step 400 under alternative safety-reach scenarios ($\theta=1$; the same frontier capability and safety path in every scenario).}
	\label{tab:reach}
	\footnotesize
	\begin{tabularx}{\textwidth}{@{}>{\raggedright\arraybackslash}p{1.9cm}>{\raggedright\arraybackslash}X>{\raggedleft\arraybackslash}p{1.3cm}>{\raggedleft\arraybackslash}p{1.9cm}>{\raggedleft\arraybackslash}p{1.3cm}>{\raggedleft\arraybackslash}p{1.9cm}@{}}
		\toprule
		& & \multicolumn{2}{c}{\textbf{Global capability}} & \multicolumn{2}{c}{\textbf{Fixed at creation}} \\
		\cmidrule(lr){3-4}\cmidrule(l){5-6}
		\textbf{Uptake of later frontier safety} & \textbf{Selection: persistent unit's share of steps} & $\Lambda_{400}$ & \textbf{Probability} & $\Lambda_{400}$ & \textbf{Probability} \\
		\midrule
		Full ($a_{\mathrm{tr}}=1$) & Uniform: proportional to unit count, shrinking as removable units accumulate & 0.0134 & 1.3\% & 0.0120 & 1.2\% \\
		& Maintained: half while both categories exist, all once removable stock drains & 0.0134 & 1.3\% & 0.0089 & 0.9\% \\
		\midrule
		None ($a_{\mathrm{tr}}=0$) & Uniform & 0.0208 & 2.1\% & 0.0146 & 1.5\% \\
		& Maintained & 0.959 & 61.7\% & 0.0267 & 2.6\% \\
		\bottomrule
	\end{tabularx}
	
	\vspace{0.6ex}
	\begin{minipage}{\textwidth}
		\footnotesize
		Under global capability the persistent unit's capability tracks the frontier, and with full uptake its encounter danger equals that of the frontier units, so the selection rule does not matter. Under capability fixed at creation it keeps its step-1 capability, so with full uptake it is safer than the frontier units and the selection rule changes the result. $\Lambda_{400}$ is cumulative hazard and probability is catastrophe probability, both at step 400. Model quantities under illustrative parameters; not estimates of real-world probability. Selection rules are specified scenarios, not bounds on possible usage patterns.
	\end{minipage}
\end{table}

A pause could also change risk through selection alone. With capability fixed at creation and no uptake ($\theta=1$), the capability-only pause slowed the creation of new units and so left more encounters to the older one, increasing cumulative hazard under both selection rules even though no unit's encounter danger changed. Uptake alone did not decide whether the pause helped. With half uptake and global capability, the same pause lowered cumulative hazard under maintained selection and raised it under uniform selection. With removable stock growing without limit, the selection rule also decided terminal survival, because a share of use that shrank as removable stock grew could make the persistent unit's contribution summable without any uptake. Persistent opportunity therefore did not foretell eventual catastrophe, but made the outcome depend on whether safety reached older opportunity and how much it was still used.

\section{Discussion}

This paper examined when technological restraint, or acceleration, reduces cumulative catastrophic risk. Within the tested model family, faster development raised risk unless safety outpaced capability by a sufficient margin. That margin grew with how closely exposure tracked capability, and with how heavy the consequence tail was. Where some failures were independent, keeping pace was therefore not enough. Restraint mirrored acceleration. A pause lowered risk by letting safety catch up when safety depended little on capability, but otherwise only insofar as it held back exposure. Safety that did not reach older systems still in use could make catastrophe certain at any pace. The effect of pace therefore depended on how development changed both the opportunities for harm and the protection applied to them.

Developers argue that capability is an input to safety and that continued development must be accompanied by sufficient progress in alignment and monitoring \citep{altman2026plan,pachocki2026alien}. How far capability gains carry over to safety in practice is unclear. The automated alignment gains of \citet{wen2026automated} did not transfer when a top-performing idea was applied to production-scale training. METR attributed most of the 2026 acceleration in Anthropic's capability progress to AI use \citep{cunningham2026metr}. Even a high-access assessment could not show how much AI-driven acceleration went to safety rather than capability. In the present study, I nonetheless granted the optimistic premise that safety can advance more than proportionally to capability, where doubling the capability multiplies safety by $2^{1.5}\approx2.8$. Even so, with $\psi=0.7$, faster growth increased cumulative risk under the three tested encounter laws containing idiosyncratic failures, including under bounded exposure, where every trajectory converged and faster growth improved the decay margin. The eventual trend did not undo hazard accumulated while exposure was growing. More generally, faster growth lowered risk only when $\theta$ reached $\theta^*=1+\psi/\alpha$, so safety must lead capability by an amount that grows with the coupling of exposure to capability, and more so when the consequence tail is heavy, because encounter danger then responds less to each gain in safety.

\citet{trammell2026existential} show that when hazard depends on the technology state, moving through dangerous states faster accrues less hazard along a given path, and their policy analysis identifies circumstances whereby increasing wealth encourages greater safety spending and thus declining risk. That decline rests partly on the assumption that frontier safety applies to older hazardous opportunities (Section 1.1). The present study identifies two ways in which the passage of dangerous states can fail to end. In the simplest case ($\theta = 1$, no autonomous safety), safety tracked capability exactly and encounter danger stayed constant. Faster growth reached the capability destination in fewer steps, and with higher survival to it, yet terminal survival was zero on every path, because positive hazard continued on permanent exposure (Section 3.5). In the reach comparison the frontier did become safer, but a persistent unit with fixed capability, which frontier safety did not reach and which remained in use, kept terminal survival at zero at any pace (Section 3.6). A case for acceleration as a route out of danger therefore depends on per-encounter danger continuing to fall for the opportunities that remain, whether because protection reaches previously released systems or because those systems leave use. The `time-of-perils' hypothesis \citep[assessed by][]{thorstad2023high} also rests partly on the same assumption.

Proposals to modulate the pace of AI development range from pacing the frontier to a full pause. In the model, restraint acted through two channels, encounter danger, which a pause lowers by letting safety catch up or raises by forgoing capability-linked safety, and exposure. Where safety progress depended weakly or not at all on frontier capability (a premise behind many calls for a pause), restraint lowered risk mainly through the danger channel, and profiles reaching the same final capability and safety still differed in cumulative risk, because risk avoided before reconvergence was not recovered. Once safety responded strongly to capability, restraint mirrored acceleration, and a pause lowered later hazard only below a threshold of the same form, computed from the exposure the pause actually froze and raised by any added safety work. A pause of training that left use expanding with time could therefore raise cumulative risk where a pause of deployment lowered it. Where catastrophe was eventually certain, a pause delayed it and in no comparison hastened it, which matters if the time is used for measures outside the model. Slowing the creation of new units could raise risk by shifting use to older units that later safety did not reach. Whether a pause helps therefore depends on the same disputed premise as the case for acceleration, and on what the pause does to exposure and to older systems.

The reach results move the question from frontier safety to the ecosystem. The proliferation of capable open-weight models makes exposure growth a tangible concern, since state and non-state actors with local compute can use copies against different targets without a provider authorising each use \citep{fasano2026glm,caisi2026glm}. Their tools may share capabilities and limitations, but their attempts need not succeed or fail together, and safeguards added to later models do not reach local copies \citep{casper2026open}. Safety progress should therefore be assessed against the expansion of partly independent hazardous activity that later safeguards may never reach. Nor is capability fixed by weights alone. GPT-6 Astra scored between 62.7\% and 99.9\% on ARC-AGI-3 depending on its harness \citep{arc2026astra}, which makes plausible the case in which an older unit's capability tracks the frontier, although nothing here shows it rising at the frontier's rate. In that case, outcomes depended on safety uptake and continued use of older systems, neither of which is estimated across deployed and downloaded systems.

Several assumptions limit how the results apply. The translation from capability and safety growth to encounter danger uses the Pareto capability-safety specialisation; other consequence laws would change $\beta$ but not the survival identity. All runs used one synchronised step with no physical duration, and a finer step could change how creation, dependence and remediation are batched, including how many encounters share a common failure. No parameter is calibrated, so the results identify mechanisms and sign conditions rather than magnitudes, and the safety work added during a pause was set rather than derived. With parameters uncertain rather than fixed, survival becomes an average over trajectories whose implied hazard falls as divergent cases lose weight, so a declining hazard need not mean that any trajectory became safer \citep{vaupel1979impact}. The selection rules are scenarios rather than bounds. Safety improvements could themselves expand deployment and so raise $\psi$, incidents could feed back into safety effort or deployment, and strategic race dynamics lie outside the model. Repeated attempts can raise the chance of detection as well as of harm \citep{anthropic2026riskreport}, and the model does not represent that attack-and-detection process. Defensive systems could also lower the danger of units that frontier safeguards miss \citep{pachocki2026alien}, another channel not modelled here. Dependence was grouped within steps, not across models, laboratories or infrastructure. Each limitation points to avenues for future research: other consequence laws, step refinement, endogenous uptake, selection and safety effort, parameter uncertainty, risk compensation, and hierarchical dependence. Recorded incidents would also need a measurement model, because changes in detection or reporting alter the record without changing the underlying hazard.

The model asks evaluators to measure four variables: growth in hazardous exposure and its response to capability and to safety; the coincidence of failures across deployments, models and laboratories; the share of use remaining with older systems; and the uptake of safeguards in deployed and downloaded systems. Comparing trajectories also requires an explicit horizon and tolerated probability of catastrophe against which to judge them. Developer assessments already report evidence on some of these, including usage volume and safeguard coverage \citep{anthropic2026riskreport}, but none estimates them jointly in a form that supports comparing cumulative risk across development trajectories. Within the tested model family, keeping pace was not enough, and even when safety led capability by the required margin, the outcome depended on whether failures were shared, how long older systems stayed in use, and whether safety actually reached them.

\section*{Declarations}

\paragraph{Competing interests and funding.}
The author has no conflicts of interest or financial disclosures to declare. This research received no specific grant from any public, commercial, or not-for-profit funding agency. This work was conducted outside of appointed fellowship hours, in the author's own time.

\paragraph{Use of generative AI.}
GPT 5.6/6.1 Sol (OpenAI) and Claude Opus 5.5 (Anthropic) were utilised in agentic coding workflows for code writing under the author's direction and supervision (Claude Code and Codex), for experimental monitoring and markdown reporting, and in browser-based chat. Claude Opus 5.5 and GPT 6.1 Sol were used to suggest manuscript draft refinement, and for copy editing and clarity suggestions. The author has inspected code produced, and outputs thereof, and takes full responsibility for all outputs, scientific reporting and interpretation of the findings.

\paragraph{Code availability.}
 Original experiments were run in two existing Python environments (3.12.13 and 3.14.3). All results were reproduced exactly in a fresh, pinned Python 3.12.13 environment, specified in the code repository. All experiments were conducted on a MacBook M1 Pro (2021) running macOS (ARM64). Full code used to derive this work is available at the following GitHub repository: \url{https://github.com/scoki211/keeping-pace-hazard-accounting}
\bibliographystyle{apalike}
\bibliography{references}

\end{document}


\maketitle

\noindent This supplement gives the complete designs, derivations and numerical procedures behind the main text. Section numbers, tables and equations carry the prefix S. Signs follow the main text throughout where an intervention effect is $\Delta\Lambda=\Lambda^{I}-\Lambda^{B}$, so negative values are reductions in cumulative hazard. Exact configuration values, complete output grids and the scripts that produced them are provided in the code repository (\url{https://github.com/scoki211/keeping-pace-hazard-accounting}). Where a quantity below is reported to fewer digits than the stored value, the repository holds the full-precision record.

\tableofcontents

\section{Accounting, notation and modelled time}
\label{supp:accounting}

\subsection{Survival accounting}

Time is indexed by completed steps of the model clock, and a step may contain several encounters (main-text Section 2.2). With $S_0=1$, conditional step survival $s_t$, step hazard $\lambda_t=-\log s_t$ and cumulative hazard $\Lambda_T=\sum_{t=1}^{T}\lambda_t$,
\begin{equation}
S_T=\prod_{t=1}^{T}s_t=\exp(-\Lambda_T),\qquad
\mathrm{RMST}(T)=\sum_{t=0}^{T-1}S_t=1+\sum_{t=1}^{T-1}S_t .
\end{equation}
Sums of nonnegative terms are taken in the extended reals, with $\exp(-\infty)=0$. Each $s_t$ is survival of step $t$ conditional on survival to its start, so no independence across steps is assumed. Under conditional independence within a step, $\lambda_t=E_t\,\ell(h_t)$ with $\ell(h)=-\log(1-h)$, evaluated as $-\mathrm{log1p}(-h)$. A step with zero exposure contributes zero hazard, including when $h_t=1$, and any exposed step with $h_t=1$ fixes all subsequent survival at zero.

Partial sums of nonnegative step hazards are monotone, so $\Lambda_\infty$ is either finite or $+\infty$, and therefore $S_\infty>0$ if and only if $\Lambda_\infty<\infty$ \citep{cox1984analysis}. Cutting after completed step $m$ gives $S_\infty=S_m\exp\bigl(-\sum_{t>m}\lambda_t\bigr)$. If two paths share the same finite suffix after the same step and have finite prefix hazards, their terminal survival ratio is
\begin{equation}
\frac{S^{A}_\infty}{S^{B}_\infty}=\exp\bigl[-(\Lambda^{A}_{\mathrm{prefix}}-\Lambda^{B}_{\mathrm{prefix}})\bigr].
\end{equation}
When the common suffix diverges, both terminal survivals are zero and their ratio is undefined; ratios at finite steps remain usable.

\subsection{Indexing and the first exposed step}

Every family indexes its first modelled step as $t=1$. The quantities $C_0$, $Q_0$, $E_0$ and $h_0$ are reference values and imply no encounter at $t=0$. The first step on which exposure actually occurs depends on the construction. Exposure begins at step 1 in the finite-stock, normalised-clock and capability-stock families. The foundational constructions include delayed cases. In F2 and H2 the load and dependence schedules begin at step 200, after a prehistory in which capability-created stock is earned and removable; in G2 the load and bound cut is at step 100, arm B changes load at step 60 or 100, and arm F places its stock at step 1 or step 60 (Section~\ref{supp:designs}).

\subsection{Notation used in the source code}

Several manuscript symbols carry different names in the source code. The exposure coupling $\psi$ appears as \texttt{psi} and, in some configuration files, as \texttt{exposure\_elasticity}. The opportunity-creation exponent $\kappa$ appears as \texttt{KAPPA} or \texttt{stock\_KAPPA}. The reach uptake share $a_{\mathrm{tr}}$ is \texttt{a} in the reach code, and is unrelated to the arrival process $a_t$, whose cumulative path is \texttt{A\_path}. Frontier log-safety $F_t$ is \texttt{F} or \texttt{logQ}. The autonomous safety progress $A_t$ is unrelated to arrivals and to the idiosyncratic account of the H family. Source code that labels log capability \texttt{c\_t} refers to a different quantity from the common-event probability $c_t$. In the capability-stock profile configuration, \texttt{Q0\_MAIN} is a rate setting and not the initial safety $Q_0$. Case names follow the repository's identifiers.

\subsection{Modelled time}

A modelled step is one synchronised epoch of exposure and updating. Capability and safety schedules are log increments per step, arrivals and load are counts per step, remediation removes an integer quota per survived eligible step, H-family dependence groups the encounters of a step, and RMST counts steps. Assigning a physical duration $d$ to each step converts every per-step log rate $r$ to $r/d$ per unit time and every window of $D$ steps to a duration $Dd$. These conversions rescale all rates by a common factor and so preserve every rate inequality used in the main text. Partitioning a specified nonnegative hazard measure into finer pieces while conserving its mass also preserves cumulative hazard and survival at the shared boundaries,
\begin{equation}
\lambda_k=\sum_j\lambda_{kj}\quad\Longrightarrow\quad e^{-\lambda_k}=\prod_j e^{-\lambda_{kj}}.
\end{equation}
Refining the simulator itself is a separate matter, because a finer step requires further choices about arrival timing, integer ceilings, remediation opportunities and the grouping of common events. All evaluations use one fixed step resolution, and no physical duration is assigned or estimated.

\subsection{Numerical conventions}
\label{supp:numerics}

Finite evaluations apply the specified hazard law to deterministic stock and exposure histories with integer counts, using the sequential or compensated binary64 sums and products of each source implementation. In this supplement and the main text, an exact finite evaluation means a deterministic evaluation of the discrete model, without small-hazard approximation or sampling; it is a floating-point computation, and survival from stored products can differ from $\exp(-\Lambda)$ at roundoff level. The H-family evaluator keeps its marginal probabilities as exact rationals, but its accumulated logarithms are floating point. Encounter danger is capped at one, and saturation of a single component does not by itself saturate a mixture of components (Section~\ref{supp:reach}).

Paired effects are labelled numerically zero when their absolute difference is at most $10^{-12}+10^{-10}\max(|a|,|b|)$; this label records numerical agreement and is distinct from an analytic equality. Prefix survival, terminal bounds, analytic phase and destination survival are recorded as separate quantities. Finite floating-point underflow is recorded separately from analytic zero survival and from exposed certain failure. Terminal bounds are padded or truncated analytic inequalities evaluated in floating point, and are not interval-arithmetic certificates (Section~\ref{supp:terminal-bounds}).

\section{Model designs and update order}
\label{supp:designs}

Tables~\ref{tab:supp-foundational-design} to~\ref{tab:supp-retained-design} give the complete settings of the four model families summarised in main-text Table~2. Table~\ref{tab:supp-inventory} lists the comparisons each family contributes. The prespecified comparisons of Section~\ref{supp:sca6} reuse these families, and their additional settings are given there. All evaluations are deterministic, and complete endpoint and comparison grids are in the repository.

\begin{table}[htbp]
\caption{Comparison inventory by model family.}
\label{tab:supp-inventory}
\footnotesize
\renewcommand{\arraystretch}{1.2}
\begin{tabularx}{\textwidth}{@{}>{\raggedright\arraybackslash}p{2.4cm}>{\raggedright\arraybackslash}X>{\raggedright\arraybackslash}p{4.6cm}@{}}
\toprule
\textbf{Family} & \textbf{Evaluated comparisons} & \textbf{Endpoints and horizon} \\
\midrule
Foundational & F2: 12 cells, of which Figure~2 uses four. G2: 14 cells across arms A to F; Figure~3A uses the three polynomial cells, and the two arm F cells support the equal-mass timing result. H2: 7 cells; Figure~4 uses the six variants that share the F2 high-proliferation path, and the seventh is a supplementary control & F2, H2: $T=1{,}200$, onset 200. G2: horizon 1,599, cut 100 (cut 21 for arm F). No capability destination \\
Finite stock & I2: 3 cells. J2: 3 cells, plus one verification comparison (Table~\ref{tab:supp-remediation}) & $T=80$; closure and phase established analytically \\
Normalised clock & SC-A1: 144 primary trajectories ($6\,\theta\times2\,\psi\times3\,g\times4$ laws) and 12 controls. SC-A2: 252 trajectories ($7\,\theta\times3\,\psi\times3\,g\times4$ laws), a 12-path review slice, 4 phase exemplars and 12 controls. Logistic: 36 paths ($3\,K\times3\,g\times4$ laws) & $T=400$ and 1,000; destination $\log(C_t/C_0)=6$; terminal bounds for the review, exemplar and logistic paths \\
Capability stock & Profiles: baseline and six intervention arms at six $\theta$ values in two stock architectures (84 paths). Reach: 7 arms $\times$ 6 $\theta$ $\times$ 3 uptake shares $\times$ 2 capability laws $\times$ 2 selectors (504 paths) & $T=400$, onset 100; infinite-horizon phase only, with no terminal magnitudes \\
\bottomrule
\end{tabularx}
\end{table}

\noindent

\subsection{Schedules}

\paragraph{Encounter danger.} The foundational, finite-stock and capability-stock families use the Pareto specialisation $h_t=\min\{1,(S^*Q_t/C_t)^{-\alpha}\}$ with $\alpha=0.7$ and $S^*=517{,}947.4679232027$, the 0.9999 quantile of the initial consequence distribution. The implied reference danger at $C=Q=1$ is $(S^*)^{-0.7}\approx10^{-4}$ and is not separately specified. The normalised family prescribes $h_t=\min\{1,h_0e^{-\beta t}\}$ directly, with $h_0=10^{-4}$, and samples no severities.

\paragraph{Load schedules.} With $v=t-t_L\ge0$ steps since load onset, the foundational load schedules are
\begin{gather}
L_t=1\ \text{(one)},\qquad L_t=L\ \text{(constant)},\qquad L_t=(v+1)^p\ \text{(polynomial)},\\
L_t=2^{\lfloor b_{\mathrm{num}}v/b_{\mathrm{den}}\rfloor}\ \text{(dyadic)},\qquad
L_t=\max\Bigl\{1,\Bigl\lfloor\frac{2^{\lfloor b_{\mathrm{num}}v/b_{\mathrm{den}}\rfloor}}{(1+\lfloor v/s_r\rfloor)^{r}}\Bigr\rfloor\Bigr\}\ \text{(critical residual)}.
\end{gather}
Loads are unbounded integers and are not clipped.

\paragraph{Foundational paths.} In F2 and H2, $\log C_t=0.02t$ through step 199 and $3.98+g_{\mathrm{post}}(t-199)$ from step 200, while $\log Q_t=0$ through step 199 and $q_{\mathrm{post}}(t-199)$ from step 200. Capability-created stock is $M^{C}_t=\lceil\min(20C_t^{0.8},2^{60})\rceil$, to which cumulative exogenous arrivals are added; one arrival per step from step 200 keeps the gate open after capability growth stops. Load equals one before onset. In H2 the idiosyncratic share is one before step 200; fixed shares are then exact rationals, and the declining schedules use $u_t=2^{-\lfloor (t-t_u)/r_{\mathrm{den}}\rfloor}$, equal to one at onset. This dyadic schedule differs from the smooth declining share of the normalised family. In G2 arms A to E, $\log C_t=0$ throughout and $\log Q_t=0$ through step 100, then $q_{\mathrm{post}}(t-100)$; the load and bound cut is at step 100, so the polynomial cells of Figure~3A are cut before the first positive safety increment at step 101. Arm B changes load at step 60 or 100, with arrivals from step 60 in both cells. Arm F holds $C=Q=1$, places a lump of 12 units at step 1 or step 60 and is cut at step 21. All foundational paths retain their full stock and removal prehistory.

\paragraph{Finite stock.} I2 and J2 create 12 units at step 1 with $C=1$ and no later creation or arrivals. I2 uses $\log Q_t=q_{\mathrm{aut}}t$ with $q_{\mathrm{aut}}\in\{0,0.04\}$, and J2 holds $Q=1$. A persistent label is applied to the first existing unit, so the persistent architecture $(R,P)=(11,1)$ has the same total stock as $(12,0)$.

\paragraph{Normalised clock.} Paths use $\log C_t=gt$, $\log Q_t=q_{\mathrm{aut}}t+\theta gt$, exponential exposure $E_t=\lceil E_0e^{(\eta_{\mathrm{aut}}+\psi g)t}\rceil$ or logistic exposure $E_t=\lceil K/[1+(K/E_0-1)e^{-\psi gt}]\rceil$. SC-A1 evaluates exponentials and ceilings in binary64. SC-A2 and the logistic runs evaluate counts with 80-digit decimal enclosures of each real exponential and require both enclosing ceilings to agree. The smooth declining share $u_t=0.5e^{-0.01t}$ uses modelled time from the origin. The saved prefix is 1,000 steps for every normalised path.

\paragraph{Capability stock and profiles.} The baseline has $\log C_t=0.02t$ and $A_t=0.01t$. Inside an intervention window the capability increment becomes $0.02s$ and the autonomous safety increment becomes $0.01+\Delta q$, with $\Delta q=0.008$, 0.004 and 0.002 for the combined profiles $(0,20)$, $(0.5,40)$ and $(0.75,80)$, and $\Delta q=0$ for capability-only profiles, so that $E_Q=\Delta q\,D=0.16$ in every combined profile. After the window the paths resume baseline slopes without recovering the lost capability. Stock uses $M_0=20$, $\kappa=0.8$, no arrivals, unit load and the binary gate; the 21 units present at step 1 are $\lceil 20e^{0.016}\rceil$, split as $(20,1)$ in the persistent architecture.

\subsection{Design tables}

{\footnotesize
\renewcommand{\arraystretch}{1.15}
\begin{longtable}{@{}>{\raggedright\arraybackslash}p{3.0cm}>{\raggedright\arraybackslash}p{5.6cm}>{\raggedright\arraybackslash}p{6.4cm}@{}}
\caption{Foundational families F2, G2 and H2.}\label{tab:supp-foundational-design}\\
\toprule
\textbf{Symbol} & \textbf{Meaning} & \textbf{Value(s)} \\
\midrule
\endfirsthead
\multicolumn{3}{@{}l}{\textit{Table \thetable{} continued}}\\
\toprule
\textbf{Symbol} & \textbf{Meaning} & \textbf{Value(s)} \\
\midrule
\endhead
\bottomrule
\endfoot
$\alpha$ & Pareto tail index & 0.7 \\
$M_0$, $\kappa$ & Capability-created stock scale and exponent & 20, 0.8 \\
$S^*$ & Catastrophe threshold & 517,947.4679232027, the 0.9999 initial quantile \\
$h_{\mathrm{ref}}$ & Implied reference danger at $C=Q=1$ & $(S^*)^{-0.7}\approx10^{-4}$; not separately specified \\
$C_0$, $Q_0$ & Reference values & 1, 1 \\
$r$ & Remediation quota per survived step & 1, for every load \\
$M_{\mathrm{cap}}$ & Numerical guard on capability-created stock & $2^{60}$ \\
$T$, $t_L$, $t_u$ (F2, H2) & Horizon; load and dependence onset & 1,200; 200; 200 \\
$g_{\mathrm{pre}}$ (F2, H2) & Capability growth before onset & 0.02 \\
$g_{\mathrm{post}}$, $q_{\mathrm{post}}$ (F2 freeze cells) & Post-onset capability and safety rates & 0; 0.009902102579427792 \\
$\beta$ (F2, H2) & Target attenuation rate & 0.006931471805599453 ($=\ln2/100$) \\
$a_t$ (F2, H2) & Exogenous arrivals & One per step from step 200; none before \\
$b_{\mathrm{den}}$ (Figure~2, dyadic) & Dyadic load denominator & 200 or 50, numerator 1 \\
$b_{\mathrm{den}}$, $r$, $s_r$ (Figure~2, critical) & Critical exponential and residual schedule & 100; residual power 1 or 2; scale 100; numerator 1 \\
$L$, $p$ (other F2 freeze cells) & One, constant and polynomial loads & 1; 4; degree 2 \\
$g_{\mathrm{post}}$, $q_{\mathrm{post}}$ (F2 growth cells) & Matched-margin growing slice & 0.01, 0.019902102579427792; schedules one, dyadic and critical \\
$u$ (H2 fixed laws) & Idiosyncratic share & 1, 1/2, 0 from step 200; 1 before \\
$r_{\mathrm{den}}$ (H2 declining laws) & Dyadic share halving interval & 200, 100, 50; $\xi=\ln2/r_{\mathrm{den}}$ \\
$T$ (G2) & Evaluated horizon & 1,599 \\
$p$ (Figure~3A) & Polynomial load order & 0, 1, 2 \\
$t_{\mathrm{cut}}$, $t_{\mathrm{rate}}$ (Figure~3A) & Load and bound cut; safety-rate onset & 100; 101 \\
$g_{\mathrm{post}}$, $q_{\mathrm{post}}$ (Figure~3A) & Post-cut rates & 0; 0.019804205158855583 \\
$a_t$ (Figure~3A) & Arrivals & One per step from step 100 \\
$\epsilon_\Lambda$ & Tolerance on omitted constant-series mass & $10^{-12}$ \\
Decimal precision & G2 survival-endpoint transformation & 24 digits \\
\midrule
\multicolumn{3}{@{}l}{\textit{Other G2 cells (horizon 1,599; $\alpha=0.7$; $g_{\mathrm{post}}=0$)}}\\
\midrule
A\_load\_2, A\_load\_4 & Constant load 2 or 4; one arrival per step from step 100 & Safety rate 0.019804205158855583; cut 100, rate onset 101 \\
B\_early\_load, B\_late\_load & Constant load 4 from step 60 or 100; arrivals from step 60 in both & Safety rate 0.019804205158855583; cut 100, rate onset 101 \\
C\_delta\_1, 2, 3 & Dyadic load (numerator 1, denominator 100) from step 100; arrivals from step 100 & Safety rates 0.019804205158855583, 0.014853153869141687, 0.01237762822428474; cut 100, rate onset 101 \\
E\_critical\_2, 3 & Dyadic-over-power load (denominator 100, power 2 or 3, scale 100); arrivals from step 100 & Safety rate 0.009902102579427792; cut 100, rate onset 101 \\
F\_continuous, F\_delayed & Load 1; lump of 12 units at step 1 or step 60 & Safety rate 0; cut 21, rate onset 1 \\
\end{longtable}
}

{\footnotesize
\renewcommand{\arraystretch}{1.15}
\begin{longtable}{@{}>{\raggedright\arraybackslash}p{3.0cm}>{\raggedright\arraybackslash}p{5.6cm}>{\raggedright\arraybackslash}p{6.4cm}@{}}
\caption{Finite-stock families I2 and J2.}\label{tab:supp-finite-stock-design}\\
\toprule
\textbf{Symbol} & \textbf{Meaning} & \textbf{Value(s)} \\
\midrule
\endfirsthead
\bottomrule
\endfoot
$\alpha$, $S^*$ & Tail index and threshold & 0.7; 517,947.4679232027 \\
$M_0$, $\kappa$ & Creation scale and exponent & 12, 0.8 \\
$C_0$, $Q_0$ & Reference values & 1, 1 \\
$b$ & Creation step & 1 \\
$(R_b,P_b)$ & Initial partition & $(12,0)$ all removable; $(11,1)$ with the first unit persistent \\
$a_t$ & Exogenous arrivals & None \\
$g$ & Capability growth & 0 in every cell \\
$q_{\mathrm{aut}}$ (I2) & Autonomous safety rate & 0 (all removable); 0 (persistent control); 0.04 (persistent attenuation) \\
$q_{\mathrm{aut}}$ (J2) & Autonomous safety rate & 0 \\
$r$ & Remediation quota per survived step & I2: 1. J2: 1 or 4 when all removable; 1 when persistent \\
$r$ (verification) & Faster quota with persistent stock & 4; a check of the binary-gate null (Table~\ref{tab:supp-remediation}) \\
$L$, $u$ & Load and idiosyncratic share & 1, 1 from step 1 \\
$T$ & Reporting horizon & 80 \\
Tolerances & Finite relative tolerance; decimal survival precision & $10^{-12}$; 18 digits \\
\end{longtable}
}

{\footnotesize
\renewcommand{\arraystretch}{1.15}
\begin{longtable}{@{}>{\raggedright\arraybackslash}p{3.0cm}>{\raggedright\arraybackslash}p{5.6cm}>{\raggedright\arraybackslash}p{6.4cm}@{}}
\caption{Normalised-clock families SC-A1, SC-A2 and the logistic runs.}\label{tab:supp-clock-design}\\
\toprule
\textbf{Symbol} & \textbf{Meaning} & \textbf{Value(s)} \\
\midrule
\endfirsthead
\bottomrule
\endfoot
$\alpha$ & Tail index & 0.7 \\
$C_0$, $Q_0$ & Reference values & 1, 1 \\
$h_0$ & Reference danger & $10^{-4}$ \\
$E_0$ & Reference exposure & 10 \\
$q_{\mathrm{aut}}$ & Autonomous log-safety rate & 0.03 (primary, review, exemplar and logistic runs); 0 (controls) \\
$\eta_{\mathrm{aut}}$ & Autonomous exposure rate & 0 \\
$g$ & Capability growth & 0.01, 0.02, 0.03; phase exemplar 0.04, 0.08 \\
$\theta$ (SC-A1) & Elasticity of safety with respect to capability & 0, 0.5, 1, 1.5, 2, 2.5; controls 1, 1.5 \\
$\theta$ (SC-A2) & Elasticity of safety with respect to capability & 0.75, 1, 1.25, 1.5, 1.75, 2, 2.25; review and exemplar 1.5; controls 1, 1.5 \\
$\theta$ (logistic) & Elasticity of safety with respect to capability & 1.5 \\
$\psi$ (SC-A1) & Exposure coupling & 0, 0.7; controls 0 \\
$\psi$ (SC-A2) & Exposure coupling & 0, 0.35, 0.7; review and exemplar 0.7; controls 0 \\
$\psi$ (logistic) & Logistic intrinsic-rate coefficient & 0.7 \\
$u_t$ & Dependence laws & 1, 1/2, 0, $\tfrac12e^{-0.01t}$; controls and exemplar use 1 and 0 only \\
$\xi$ & Smooth declining-share rate & 0.01 \\
$K$ & Logistic capacity & 100, 1,000, 10,000 \\
$T$ & Fixed checkpoints & 400, 1,000 \\
$\log(C^*/C_0)$ & Capability destination & 6; first completed crossing, tolerance $10^{-12}$ \\
First step & Indexing & $t=1$; no encounter at $t=0$ \\
Count precision & Ceiling arithmetic & SC-A1 binary64; SC-A2 and logistic 80-digit decimal \\
Saved prefix & Evaluated finite path & 1,000 steps \\
$\epsilon$ & Bound padding & $10^{-12}$ \\
Pair tolerances & Numerical-zero labels & Absolute $10^{-12}$, relative $10^{-10}$ \\
\end{longtable}
}

{\footnotesize
\renewcommand{\arraystretch}{1.15}
\begin{longtable}{@{}>{\raggedright\arraybackslash}p{3.0cm}>{\raggedright\arraybackslash}p{5.6cm}>{\raggedright\arraybackslash}p{6.4cm}@{}}
\caption{Capability-stock, profile and reach families.}\label{tab:supp-retained-design}\\
\toprule
\textbf{Symbol} & \textbf{Meaning} & \textbf{Value(s)} \\
\midrule
\endfirsthead
\bottomrule
\endfoot
$\alpha$, $S^*$ & Tail index and threshold & 0.7; 517,947.4679232027 \\
$C_0$, $Q_0$ & Reference values & 1, 1; no encounter at $t=0$ \\
$M_0$, $\kappa$ & Creation scale and exponent & 20, 0.8 \\
$M_{\mathrm{cap}}$ & Numerical guard on created stock & $2^{60}=1{,}152{,}921{,}504{,}606{,}846{,}976$ \\
$a_t$ & Exogenous arrivals & None \\
$g_0$ & Baseline capability growth & 0.02 \\
$q_{\mathrm{aut}}$ & Autonomous safety rate & 0.01 \\
$\theta$ & Elasticity of safety with respect to capability & 0 (Figure~3); 0, 0.5, 1, 1.5, 2, 2.5 (Figure~S3 and reach) \\
$t_0$ & Intervention onset & 100, inclusive \\
$(s,D)$ & Growth multiplier and window length & $(0,20)$, $(0.5,40)$, $(0.75,80)$ \\
$D_{\mathrm{eq}}$ & Matched capability delay & 20 \\
$E_Q$ & Matched accumulated safety increment & 0.16 \\
$\Delta q$ & Window safety-rate increment & Combined 0.008, 0.004, 0.002; capability-only 0 \\
Architecture & Stock labels & All removable, or first unit persistent \\
$(M_b,R_b,P_b)$ & Stock at step 1 & $(21,21,0)$ removable; $(21,20,1)$ persistent \\
$r$, $L$, $u$ & Quota, load, idiosyncratic share & 1, 1, 1; reach replaces homogeneous danger by one selected encounter per open step \\
$T$ & Finite endpoint & 400 \\
$a_{\mathrm{tr}}$ & Persistent unit's uptake of later frontier safety & 0, 0.5, 1 \\
$C_{P,t}$ & Persistent unit's capability & Global ($C_t$) or fixed at creation ($C_1$) \\
$w_{P,t}$ & Selection rule & Maintained half or uniform over units \\
$F_b$ & Frontier log-safety at the persistent unit's creation & $0.01+0.02\theta$ \\
Terminal magnitude & Terminal evaluation & Phase only; no terminal magnitudes evaluated \\
Tolerances & Path recovery; numerical-zero labels & $10^{-12}$ absolute and relative; absolute $10^{-12}$, relative $10^{-10}$ \\
\end{longtable}
}

\subsection{Update order}
\label{supp:update-order}

Every family evaluates a step in the following order.
\begin{enumerate}
\item Current capability and safety are computed, with each schedule segment anchored at the preceding completed step. In stock families, current creation and exogenous arrivals are added, and created units receive immutable removable or persistent labels in creation order.
\item Removable and persistent stock available before remediation are computed, and exposure follows from the binary gate and the scheduled integer load. The normalised family prescribes positive exposure directly. In F2 and H2 the load onset, and in G2 the cut and safety-rate onset, are separate settings.
\item Encounter danger is evaluated. Under the H family the common and idiosyncratic accounts are computed. In the reach comparison the persistent unit's safety is updated, selection probabilities are formed from current stock, and component probabilities are mixed before the logarithmic transform; each open reach step has exactly one encounter.
\item The step's hazard is charged and survival updated. An exposed step with $h_t=1$ absorbs, and a closed step contributes zero hazard. Stored arrays describe the history conditional on continued survival.
\item On a survived eligible step, $\min(R_t,r_t)$ removable units are removed for the next step. Unused quota expires, persistent units remain, and in the reach comparison removal does not depend on which category supplied the encounter. The normalised family has no stock or remediation.
\item Completed-step outcomes are recorded. A destination endpoint includes its first completed crossing step, and terminal bounds are computed separately from the analytically specified continuation.
\end{enumerate}
Layering the H-family and reach evaluations over previously computed gate and stock arrays preserves this order.

\section{Exposure, dependence, regular tails, and surviving mass and timing}
\label{supp:tails}

\subsection{Regular tails under independence}
\label{supp:regular-tails}

On any tail on which $0\le h_t\le\rho<1$,
\begin{equation}
h\le\ell(h)\le\frac{h}{1-\rho},
\label{eq:supp-ell-bounds}
\end{equation}
so $\sum E_t\ell(h_t)$ and $\sum E_th_t$ converge or diverge together, provided no earlier exposed step has $h_t=1$. If $h_t\asymp e^{-\beta t}$ with $\beta>0$, $E_t\asymp e^{\eta t}$ and exposure is eventually positive, then $E_t\ell(h_t)\asymp e^{(\eta-\beta)t}$. Comparison with a geometric series gives convergence for $\beta>\eta$, divergence for $\beta<\eta$, and divergence at $\beta=\eta$ when the comparability is two-sided. When only the leading exponential rates are specified, the residual sequence decides the equality case. The F2 critical schedules have dyadic counts whose residual, after a finite initial block, is within bounded factors of a $p$-series, so residual power 1 diverges and residual power 2 converges; the floor of one in the load formula eventually leaves this comparison unchanged. These classifications follow from the specified infinite sequences, independently of the short plotted prefixes in Figure~2C.

\subsection{The H family}
\label{supp:h-law}

For $E_t>0$, the marginal-preserving H law, related to common-cause failure models in reliability analysis \citep{rausand2014ccf,wierman2007ccf}, sets $c_t=(1-u_t)h_t$ and $p_t=u_th_t/(1-c_t)$, so that $c_t+(1-c_t)p_t=h_t$ and step survival is $(1-c_t)(1-p_t)^{E_t}$. With $\lambda_t=0$ when $E_t=0$ and $h_t<1$,
\begin{equation}
\lambda_t=\mathbf{1}[E_t>0]\,\ell(c_t)+E_t\,\ell(p_t).
\end{equation}
On a small-hazard tail the common and idiosyncratic accounts are comparable to $(1-u_t)h_t$ and $E_tu_th_t$. Both are nonnegative, so convergence requires both to converge, and a convergent idiosyncratic account cannot offset a divergent common one. A fixed share $u>0$ keeps the independent boundary $\beta>\eta$. Perfect commonality, $u=0$, leaves $\sum\ell(h_t)$ over exposed steps. For $u_t\asymp e^{-\xi t}$ with $\xi>0$, the common account is comparable to $h_t$ and the idiosyncratic account to $E_tu_th_t$, so convergence requires both $\beta>0$ and $\beta+\xi>\eta$. At equality under the bounded-factor dyadic H2 schedule, the idiosyncratic account does not decay and diverges. All six H2 variants in Figure~4 share the F2 high-proliferation path; the seventh H2 cell, an independent convergent control built on a different F2 path, is reported in the repository and is not a matched member of the figure.

\subsection{Factorised encounter danger}
\label{supp:factorised}

If encounter danger factorises as $h_t=\pi_t\chi_t$, harmful-action probability $\pi_t$ and conditional consequence probability $\chi_t$ enter multiplicatively before the logarithmic transform. With $\pi_t\asymp e^{-\zeta t}$ and $\chi_t\asymp e^{-\beta t}$, the encounter attenuation rate $\beta$ is replaced by $\beta+\zeta$. Independence and fixed positive shares then require $\beta+\zeta>\eta$; a declining share requires $\beta+\zeta>0$ and $\beta+\zeta+\xi>\eta$; and perfect commonality requires $\beta+\zeta>0$ (main-text Table~3). Two-sided comparability gives divergence at equality, and sparse support or residual factors call for direct analysis. If either factor is zero, encounter danger is zero.

The factors describe separate targets of intervention. Controls that reduce whether a harmful action is attempted act on $\pi_t$, whereas containment, robustness and consequence mitigation act on $\chi_t$. An eventual positive floor, $0<\pi_{\min}\le\pi_t\le1$, leaves the summability class of a regular unsaturated tail governed by consequence and exposure up to bounded factors, although exposed certain-failure prefixes still need separate inspection. If $\pi_t$ is identically zero after some finite step, that encounter channel closes even while dangerous opportunity remains available. The factorisation enters only these analytic conditions; the factors are not separately identified by the evaluations, and no numerical propensity intervention was run.

\subsection{Surviving mass and timing}
\label{supp:mass-timing}

Convergence places no useful lower bound on terminal survival, because any finite $\Lambda_\infty$ can make $\exp(-\Lambda_\infty)$ arbitrarily small. The three G2 polynomial cells of Figure~3A are all convergent and have distinct bounded survival intervals (Section~\ref{supp:terminal-bounds}). The values 0.991, 0.589 and $8.74\times10^{-34}$ reported in the main text and plotted in Figure~3A are rounded midpoints of those intervals, used as display summaries; the reported results are the intervals.

The two G2 arm F cells have equal finite encounter totals and constant danger, and differ only in when their encounters occur. Their terminal survival is therefore equal while their RMST differs. More generally, shifting a fixed hazard mass later raises survival at earlier steps and can raise RMST without changing the terminal product.

\section{Matched profiles, persistence and accounting allocation}
\label{supp:profiles}

\subsection{Matched safety margins}

A window $[t_0,t_0+D)$ changes the current-step log increments of capability and autonomous safety. Under segment anchoring, the window leaves $\Delta\log C=-g_0(1-s)D=-g_0D_{\mathrm{eq}}$ and $\Delta A=\Delta q\,D=E_Q$ once it ends. Since $\log Q_t=A_t+\theta\log C_t$,
\begin{equation}
\Delta Z=\Delta(\log Q-\log C)=(1-\theta)g_0D_{\mathrm{eq}}+E_Q .
\end{equation}
With $g_0D_{\mathrm{eq}}=0.4$ and $E_Q=0.16$, the combined profiles share $\Delta Z=0.56-0.4\theta$, which equals 0.56 at $\theta=0$ (Figure~3B), and capability-only profiles share $\Delta Z=0.4(1-\theta)$. Profiles matched on final margin can still differ in their gate histories. Dividing the fixed post-window margin advantage by a later nonzero difference in rates gives a shift in when a threshold or hazard level is reached; the margin advantage itself stays constant, and no such quotient exists when the rate difference is zero. The capability and safety paths of the three profiles coincide from completed step 179 under anchoring, while the longest half-open window, $[100,180)$, ends at step 180.

\subsection{Accounting allocation}
\label{supp:profile-accounting}

Let $F_{jk}$ be the cumulative hazard obtained with the danger sequence of path $j$ and the exposure sequence of path $k$, on the same horizon and encounter law, with $B$ the baseline and $I$ the intervention, and assume all four totals are finite. Substituting danger first gives $D_{\mathrm{first}}=F_{IB}-F_{BB}$ and $X_{\mathrm{second}}=F_{II}-F_{IB}$; substituting exposure first gives $X_{\mathrm{first}}=F_{BI}-F_{BB}$ and $D_{\mathrm{second}}=F_{II}-F_{BI}$. The reported allocations are
\begin{equation}
D_{\mathrm{sym}}=\tfrac12(D_{\mathrm{first}}+D_{\mathrm{second}}),\qquad
X_{\mathrm{sym}}=\tfrac12(X_{\mathrm{first}}+X_{\mathrm{second}}).
\end{equation}
Each order and the symmetric pair sum to $\Delta\Lambda=F_{II}-F_{BB}$. The interaction $J=F_{II}-F_{IB}-F_{BI}+F_{BB}$ is shared equally by the averaging, and under independence its step contribution is $(E^{I}_t-E^{B}_t)[\ell(h^{I}_t)-\ell(h^{B}_t)]$. On steps with a closed gate, encounter danger is reconstructed from capability and safety, because the stored hazard there is zero to represent absent exposure. The substituted paths are accounting devices and need not be feasible stock histories. The reach comparison applies the same four substitutions to component danger sequences and selection weights, keeping one selected encounter per open step.

At $\theta=0$, the combined pause with removable stock has baseline $\Lambda_{400}=0.22038$, net $\Delta\Lambda=-0.068787$, danger allocation $-0.066261$ and exposure allocation $-0.002525$. Its additional closed steps are 107 to 119 inclusive, and the partial slowdowns close no additional steps. All profiles share early closures at steps 38, 40, 43, 46, 49, 52, 56 and 62, which cancel in matched contrasts. In the persistent architecture the persistent unit is one of the 21 units created at step 1, giving $(R,P)=(20,1)$; it keeps every one of these steps open while leaving total creation and encounter danger unchanged. The repository holds all 84 profile endpoints and 72 allocations, including partial-profile, null and contrary cases.

\subsection{Infinite-horizon phase of the profiles}

After the windows, capability grows at $g=0.02$ and frontier log-safety at $f=0.01+0.02\theta$, so encounter danger decays at $\beta=0.7(f-0.02)=0.014\theta-0.007$. Under uncapped growing stock, both architectures have eventually positive exposure, and the infinite-horizon phase follows from $\beta$. For $\theta>0.5$ danger is summable, at $\theta=0.5$ danger is constant, and for $\theta<0.5$ danger rises until it saturates. These are analytic classifications, and no terminal magnitude was estimated for any profile. The literal $2^{60}$ guard changes the classification of some cases (Section~\ref{supp:stock-guard}). With capped stock, removable stock eventually drains, but at $\theta=0$ exposed saturation occurs before that closure, and at $\theta=0.5$ the number of exposed unsaturated steps is finite. The repository keeps these capped classifications separately from the uncapped ones used in the main text.

\section{Normalised clocks, endpoints and terminal bounds}
\label{supp:clock-bounds}

\subsection{Margins and endpoints}

Under the safety clock, $\beta=\alpha[q_{\mathrm{aut}}+(\theta-1)g]$ and $\eta=\eta_{\mathrm{aut}}+\psi g$. Holding the modelled-time decline rate $\xi$ fixed, the independent, fixed-share and declining-share idiosyncratic margins have derivative $\alpha(\theta-1)-\psi$ with respect to $g$, and the common-only margin has derivative $\alpha(\theta-1)$. In a general differentiable family the comparison is between $\partial\beta/\partial g$ and $\partial\eta/\partial g$. These are derivatives of asymptotic margins and carry no information about $\partial\Lambda/\partial g$ or about where a phase crossing occurs. At a capability destination $x$, autonomous progress equals $q_{\mathrm{aut}}x/g$ and the smooth declining share equals $0.5\exp(-\xi x/g)$, so $\xi/g$ varies with $g$ when results are compared at a common destination.

In the simplest case of main-text Section 3.5, $q_{\mathrm{aut}}=0$, $\theta=1$ and $\psi=\eta_{\mathrm{aut}}=0$, so $h_t=h_0$ and $E_t=10$ at every step. Fixed-time hazard is then identical across growth rates. The destination is reached after 600, 300 and 200 completed steps for $g=0.01$, 0.02 and 0.03, giving survival to the destination of $\exp[-10n\,\ell(h_0)]$ under independence, while terminal survival is zero on permanent positive exposure. Across all 504 SC-A2 comparison records (adjacent growth-rate pairs at each endpoint), no comparison strictly reversed sign between endpoints; the 12 comparisons that were null at fixed time became destination benefits. The terminal bounds below cover the review, exemplar and logistic paths only, and support no statement about terminal outcomes across the full SC-A2 grid.

The review slice uses $\theta=1.5$ and $\psi=0.7$, so $\beta=0.021+0.35g$, $\eta=0.7g$ and the independent margin is $0.021-0.35g$. All 12 review paths converge. The phase exemplar at $g=0.04$ and 0.08 has independent margins of $+0.007$ and $-0.007$. At $g=0.08$, terminal survival is zero by analytic divergence, while the stored finite value $S_{1000}\approx6.11\times10^{-69}$ remains positive and representable.

\subsection{Terminal bounds}
\label{supp:terminal-bounds}

Two bounding procedures were used, and they differ in how numerical error is controlled.

\paragraph{Normalised-clock bounds.} Define, for a positive rate $r$,
\begin{equation}
G(r,T)=\frac{h_0e^{-r(T+1)}}{-\mathrm{expm1}(-r)},\qquad H=G(\beta,T),\qquad B=h_0e^{-\beta T}.
\end{equation}
Table~\ref{tab:supp-remainder} gives the unpadded lower and upper bounds on the hazard remaining after the saved prefix $T$. The extra allowances for $H$ and $U$ in the upper bounds absorb the ceiling residual, since $y\le\lceil y\rceil<y+1$, and the H-family inequalities follow from $\ell(c)\ge c$, $\ell(p)\ge uh$ and the upper bounds on $\ell$ with factor $1/(1-h)$.

\begin{table}[htbp]
\caption{Unpadded remainder bounds after the saved prefix for the normalised clock. Upper bounds are divided by $1-B$.}
\label{tab:supp-remainder}
\small
\renewcommand{\arraystretch}{1.3}
\begin{tabular}{@{}lll@{}}
\toprule
\textbf{Encounter law} & \textbf{Lower remainder} & \textbf{Upper remainder (numerator)} \\
\midrule
Perfect commonality & $H$ & $H$ \\
Independent or fixed $u>0$ & $(1-u)H+uE_0G(\beta-\eta,T)$ & $H+uE_0G(\beta-\eta,T)$ \\
Declining share & $H-U+V$ & $H+U+V$ \\
\bottomrule
\end{tabular}

\vspace{0.6ex}
\begin{minipage}{\textwidth}
\footnotesize
For the declining share, $U=0.5\,G(\beta+\xi,T)$ and $V=0.5\,E_0G(\beta+\xi-\eta,T)$. All rates in convergent accounts are positive.
\end{minipage}
\end{table}

With $\epsilon=10^{-12}$, lower remainders are multiplied by $1-\epsilon$, upper remainders by $1+\epsilon$, and a prefix allowance $e=\epsilon\max(1,\Lambda_T)$ is added, giving
\begin{equation}
\Lambda_{\mathrm{low}}=\max(\Lambda_T,\;\Lambda_T-e+R_{\mathrm{low}}),\qquad
\Lambda_{\mathrm{high}}=\Lambda_T+e+R_{\mathrm{high}}.
\end{equation}
Survival bounds are
\begin{equation}
S_{\mathrm{low}}=\exp(-\Lambda_{\mathrm{high}}),\qquad S_{\mathrm{high}}=\min\{\exp(-\Lambda_T),\exp(-\Lambda_{\mathrm{low}})\},
\end{equation}
and catastrophe-probability bounds are $[1-S_{\mathrm{high}},\,1-S_{\mathrm{low}}]$, evaluated with $\mathrm{expm1}$ where needed. Relative-risk bounds divide by the opposite positive bound of the baseline. Overlapping bounds leave the numerical order of two paths unresolved and do not establish equality. The SC-A1 runs used a slightly different upper numerator, $uE_0G+uH$, with a further $H$ when $u\neq1$, and multiplied survival endpoints by $1\mp\epsilon$; their bounds are reported under that convention.

\paragraph{Foundational bounds (G2).} The G2 procedure splits each path into the steps before the cut, the evaluated steps from the cut to the horizon, and an analytic remainder after the horizon. Constant-danger tails expand $\ell(a e^{-\beta n})$ as a logarithmic series, summing $\mathrm{load}\cdot a^m/[m(1-e^{-m\beta})]$ until the explicit bound on the omitted terms is at most $\epsilon_\Lambda=10^{-12}$. Staircase tails use bounded-factor exponential comparison. For the polynomial loads of Figure~3A, with $r=e^{-\beta}$, the canonical geometric sums are $1/(1-r)$, $1/(1-r)^2$ and $(1+r)/(1-r)^3$ for $p=0$, 1 and 2; the evaluated canonical prefix is subtracted, the result is floored at zero, and the remainder is multiplied by $a$ for the lower bound and by $a/(1-a)$ for the upper bound. Critical-residual tails with power above one use a certified block onset and integral bounds on the $p$-series, and finite-support cells use the exact integer encounter count multiplied by $\ell(a)$. Hazard endpoints are converted to survival with 24-digit decimal arithmetic. This procedure applies no multiplicative padding to survival; its tolerance $\epsilon_\Lambda$ controls only the omitted series mass. F2 and H2 report finite values and analytic phases, without terminal-magnitude intervals.

\subsection{Logistic exposure}
\label{supp:logistic-accounting}

\paragraph{Terminal envelope.} At the saved prefix $T$, bounded positive monotone exposure with $E_t\le K$ gives
\begin{equation}
H\le R\le\frac{H+(K-1)U_h}{1-B},
\end{equation}
where $U_h=H$, $H/2$, 0 or $0.5\,G(\beta+\xi,T)$ for the independent, fixed-half, common-only and declining-share laws. The padding and prefix allowance of the normalised bounds are applied unchanged. Positive $\beta$ and bounded exposure establish convergence for all 36 logistic paths. The initial real log slope of logistic exposure is $\psi g(1-10/K)$, below the exponential control's $\psi g$.

\paragraph{Accounting at 90\% of capacity.} The threshold uses real logistic exposure before rounding. With $t_{90}=\log[9(K/10-1)]/(0.7g)$ and $n=\lceil t_{90}\rceil$, step $n$ is counted in the pre-threshold account, with $e(n-1)<0.9K\le e(n)$. For the post-threshold account, let $H=G(\beta,n)$, $U=\sum_{t>n}u_th_t$ and $E_{\min}=\lceil e(n)\rceil$. Then
\begin{equation}
R_{\mathrm{low}}=\bigl[H+(E_{\min}-1)U\bigr](1-\epsilon),\qquad
R_{\mathrm{high}}=\frac{H+(K-1)U}{1-h_n}(1+\epsilon).
\end{equation}
The lower bound follows from $\lambda_t\ge(1-u_t)h_t+E_tu_th_t=h_t+(E_t-1)u_th_t$ and monotonicity, $E_t\ge E_{\min}$; the upper bound follows from $\lambda_t\le[h_t+(E_t-1)u_th_t]/(1-h_t)$. The pre-threshold account is bounded by $\max(0,\Lambda_{\infty,\mathrm{low}}-R_{\mathrm{high}})$ and $\Lambda_{\infty,\mathrm{high}}-R_{\mathrm{low}}$, intersected with the saved cumulative values before and after $n$, each widened by $\epsilon\max(1,\Lambda_{\infty,\mathrm{high}})$. Fraction bounds combine these quotients with conservative endpoints. Differences between paths use the high-case lower bound minus the low-case upper bound, and the reverse, so the pre- and post-threshold accounts of a pair are correlated bounds and not separately identified exact splits.

None of the 36 paths has a stored cumulative value exactly at its threshold step. For the four paths with $K=10{,}000$ and $g=0.01$, the threshold step is 1,301, beyond the saved prefix of 1,000, and their accounts rest on the analytic bounds alone. Across all 36 paths the lower bound on the pre-threshold share of total hazard is at least 0.99332618216, the basis for the main text's ``at least 99.33\%''. All 24 adjacent comparisons already have their terminal direction in the pre-threshold account. The post-threshold hazard reinforces the 18 increases under the partly idiosyncratic laws and offsets part of the 6 decreases under perfect commonality. The threshold steps fall at different elapsed times on different paths, so the split locates where hazard accrued along each path and carries no common-time causal interpretation. Intermediate logistic arrays were not stored, so these statements rest on endpoints, saved cumulative values and the analytic intervals. The 36 path intervals and 24 comparison intervals are in the repository.

\section{Ordinary remediation, graded exposure and floors}
\label{supp:remediation}

\subsection{Ordering of remediation schedules}

Consider matched surviving histories with the same initial removable stock, removable creation $b_t$, persistent path $P_t$, load $L_t$, encounter danger $h_t$, idiosyncratic share $u_t$ and exposure map $\Gamma$. If $r^{F}_t\ge r^{B}_t$ at every step, induction on
\begin{equation}
R^{F}_{t+1}=[R^{F}_t-r^{F}_t]_++b_{t+1}\le[R^{B}_t-r^{B}_t]_++b_{t+1}=R^{B}_{t+1}
\end{equation}
gives $R^{F}_t\le R^{B}_t$ throughout \citep{lindley1952queues}, although the realised removals $\min(R_t,r_t)$ need not stay ordered once the faster schedule has drained. Assume $\Gamma:\mathbb{N}_0^2\to\mathbb{N}_0$ with $\Gamma(0,0)=0$, nondecreasing in $R$ at fixed $P$, and a common nonnegative integer load. Then $E^{F}_t=L_t\Gamma(R^{F}_t,P_t)\le E^{B}_t$; monotonicity in $P$ is not needed because $P$ is matched. The independent and homogeneous H-family hazard operators are nondecreasing in $E_t$, so faster remediation weakly lowers hazard and weakly raises survival. A strict benefit requires a change in $\Gamma$ at positive load and a step on which hazard responds strictly to exposure; a plateau in $\Gamma$, zero danger, or perfect commonality with both counts positive gives a null.

This ordering holds for homogeneous danger. Under heterogeneous selection, as in the reach comparison, removing a safer unit can shift use towards a more dangerous persistent unit, so ordered exposure alone implies no ordering of hazard.

\subsection{Graded exposure and the persistent floor}
\label{supp:graded-exposure}

The exposure that ordinary remediation can remove is the removable excess above the persistent floor,
\begin{equation}
\Delta\Gamma_{\mathrm{rem}}(R,P)=\Gamma(R,P)-\Gamma(0,P),\qquad E^{\mathrm{floor}}_t=L_t\Gamma(0,P_t).
\end{equation}
For an ordered comparison, the actual reduction $\delta\Gamma_t=\Gamma(R^{B}_t,P_t)-\Gamma(R^{I}_t,P_t)$ satisfies $0\le\delta\Gamma_t\le\Delta\Gamma_{\mathrm{rem}}(R^{B}_t,P_t)$, and $\Delta E_t=E^{B}_t-E^{I}_t=L_t\,\delta\Gamma_t$. The maximum excess and the actual reduction are distinct quantities, and only the first is a property of the baseline state.

On a finite horizon with well-defined totals, the hazard avoided under independence is
\begin{equation}
A_T=\Lambda^{B}_T-\Lambda^{I}_T=\sum_{t\le T}\Delta E_t\,\ell(h_t),\qquad
0\le A_T\le\sum_{t\le T}L_t\,\Delta\Gamma_{\mathrm{rem}}(R^{B}_t,P_t)\,\ell(h_t),
\end{equation}
so $\Delta\Lambda_T=-A_T$ in the main-text sign convention. If the affected steps have $h_t\le\rho<1$, then $\sum\Delta E_th_t\le A_T\le\sum\Delta E_th_t/(1-\rho)$, and the pointwise bound $\sum\Delta E_th_t/(1-h_t)$ is sharper. Under the homogeneous H law with fixed $h$ and $u$, the avoided step hazard is
\begin{equation}
A_t=\bigl(\mathbf{1}[E^{B}_t>0]-\mathbf{1}[E^{I}_t>0]\bigr)\ell(c)+(E^{B}_t-E^{I}_t)\,\ell(p),
\end{equation}
so closing the last exposure also removes the common-event term, while reductions between two positive counts leave it unchanged and are hazard-null under perfect commonality. The maximum avoided hazard under H substitutes $E^{I}_t=E^{\mathrm{floor}}_t$ into this same expression, including the indicator; the independent bound does not carry over to the H family unchanged.

These differences are defined only where both totals are finite, or for explicit finite truncations, or as sums of defined nonnegative step terms. Infinite totals can produce the undefined difference $\infty-\infty$ even when every step is unsaturated, and at $h_t=1$ with both counts positive the step difference is itself undefined; survival and ordering are then compared directly.

Every schedule has $E_t\ge E^{\mathrm{floor}}_t$ and the same nondecreasing hazard operator, so if the hazard series supported by the floor diverges, $S_\infty=0$ under any ordinary remediation acting on $R$ alone. A summable floor is necessary but not sufficient, because the hazard above the floor must also be summable and no prefix may absorb. This impossibility result holds creation, $P$, $L$, $h$, $u$ and $\Gamma$ fixed independently of the quota. Under the binary gate with $P>0$, $\Delta\Gamma_{\mathrm{rem}}=0$, which is the exact persistent null of the main text; a graded $\Gamma$ can leave positive reducible exposure above the floor.

\subsection{Closure}

With no creation after a finite stock $K$ becomes eligible at step $\tau$, a constant quota $r>0$ and survival through the cleanup steps, the stock requires $\lceil K/r\rceil$ exposed cleanup steps, and the first closed step is $\tau+\lceil K/r\rceil$. For the finite-stock families, $\tau=1$ and $K=12$, giving step 13 at quota 1 and step 4 at quota 4. Persistent units never drain.

With finite arrivals, closure depends on when exposure actually occurs. If exposure occurs at steps $\tau_1<\dots<\tau_{N_E}$, permanent closure begins at $\tau_{N_E}+1$, the step after the last exposure; earlier closed steps can be temporary if a later arrival reopens the gate. If no encounter ever occurs, the channel is closed from its first eligible step. Total encounter count and the step of permanent closure are therefore distinct, and sparse finite arrivals can leave the count unchanged while delaying final closure. Infinite arrivals keep exposure available indefinitely but force zero survival only when the supported hazard series diverges.

\subsection{Faster remediation in finite-stock evaluations}

The finite-stock comparisons begin with twelve units at step 1, with no later creation, fixed capability, no safety growth ($q_{\mathrm{aut}}=0$), unit load, independent encounters, a binary exposure gate and a horizon of 80 steps (Table~\ref{tab:supp-remediation}). When all twelve units were removable, raising the remediation quota from one to four units per survived open step shortened cleanup from twelve steps to three. Exposure first closed at steps 13 and 4, because each step's hazard was incurred before cleanup, and cumulative hazard at step 80 fell from 0.0012 to 0.0003. Applying the same quota increase with one persistent unit exhausted the removable stock after step 3 rather than step 11, yet left exposure, hazard and survival unchanged, because under the binary gate any positive stock produces the same exposure. This null comes from saturation of the exposure map. Under monotone graded exposure, faster remediation weakly lowers hazard down to the persistent floor, and a divergent floor rules out positive survival under any schedule acting only on removable stock (Section~\ref{supp:graded-exposure}).

\begin{table}[htbp]
	\caption{Remediation quota, exposure closure and survival in finite-stock evaluations ($q_{\mathrm{aut}}=0$).}
	\label{tab:supp-remediation}
	\footnotesize
	\renewcommand{\arraystretch}{1.2}
	\setlength{\tabcolsep}{4pt}
	\begin{tabular}{@{}>{\raggedright\arraybackslash}p{1.6cm}c>{\raggedright\arraybackslash}p{2.0cm}>{\raggedright\arraybackslash}p{2.2cm}cc>{\raggedright\arraybackslash}p{1.6cm}@{}}
		\toprule
		\textbf{Initial $(R,P)$} & \textbf{Quota} & \textbf{$R$ exhausted after step} & \textbf{First permanently closed step} & $\Lambda_{80}$ & $S_{80}$ & \textbf{Terminal survival} \\
		\midrule
		$(12,0)$ & 1 & 12 & 13 & 0.00120006 & 0.99880066 & Positive \\
		$(12,0)$ & 4 & 3 & 4 & 0.00030002 & 0.99970003 & Positive \\
		$(11,1)$ & 1 & 11 & Never & 0.00800040 & 0.99203152 & Zero \\
		$(11,1)$ & 4$^{a}$ & 3 & Never & 0.00800040 & 0.99203152 & Zero \\
		\bottomrule
	\end{tabular}
	
	\vspace{0.6ex}
	\begin{minipage}{\textwidth}
		\footnotesize
		All evaluations begin with twelve units at step 1, with no later creation, $C=Q=1$, unit load, independent encounters and a binary exposure gate. Depletion and closure steps describe paths conditional on continued survival, and exposure is evaluated before remediation. ``Never'' denotes non-closure. The $(11,1)$ unit-quota row also appears in main-text Table~4 and equals the persistent I2 evaluation without safety growth. $^{a}$Evaluated as a check of the binary-gate null and not reported in the main text.
	\end{minipage}
\end{table}

\section{Safety reach and selection}
\label{supp:reach}

\subsection{Reach model}

The persistent unit is created at step $b=1$, when $\log C_b=0.02$ and frontier log-safety is $F_b=0.01+0.02\theta$. Its log-safety is $z_P(t)=F_b+a_{\mathrm{tr}}(F_t-F_b)$ with $a_{\mathrm{tr}}\in\{0,0.5,1\}$; the frontier path must be nondecreasing, and the evaluator rejects a decrease. Under global capability the persistent unit has capability $C_t$, and under capability fixed at creation it keeps $C_b$. Uniform selection sets $w_{P,t}=P_t/(R_t+P_t)$, and maintained selection sets $w_{P,t}=1/2$ while both categories exist, 1 when only persistent stock remains, and 0 without persistent stock. Component probabilities are mixed before the logarithmic transform, $h_t=(1-w_{P,t})h_{R,t}+w_{P,t}h_{P,t}$. With global capability and $a_{\mathrm{tr}}=1$ the reach model reduces algebraically to the homogeneous capability-stock family, which was verified numerically at all 84 endpoints and 1,512 stored intermediate values. With capability fixed at creation and $a_{\mathrm{tr}}=1$ it does not. Full intermediate reach arrays were not stored.

\subsection{Conditions for positive terminal survival}
\label{supp:reach-binding}

If the mixed hazard is eventually bounded by $\rho<1$, inequality~\eqref{eq:supp-ell-bounds} applies to $h_t$, so summability is decided by the nonnegative weighted sums of component probabilities. After the finite windows, let $f=0.01+0.02\theta$. The removable component decays at $\beta_R=0.7(f-0.02)$, and the persistent component at $\beta_P=0.7(a_{\mathrm{tr}}f-0.02)$ under global capability or $\beta_P=0.7\,a_{\mathrm{tr}}f$ under capability fixed at creation. A negative candidate exponent means the component probability eventually saturates at one, and is not extended as an unbounded exponential hazard. Table~\ref{tab:supp-reach-binding} gives the resulting conditions.

\begin{table}[htbp]
\caption{Conditions for positive terminal survival in the reach comparison, excluding an absorbing prefix.}
\label{tab:supp-reach-binding}
\footnotesize
\renewcommand{\arraystretch}{1.25}
\begin{tabularx}{\textwidth}{@{}>{\raggedright\arraybackslash}p{6.2cm}>{\raggedright\arraybackslash}X@{}}
\toprule
\textbf{Continuation and selection rule} & \textbf{Binding requirement} \\
\midrule
Uncapped growing removable stock; maintained positive persistent share & $\beta_R>0$ and $\beta_P>0$ \\
Uncapped growing removable stock; uniform selection & $\beta_R>0$. Since $R_t\asymp e^{0.016t}$, $w_{P,t}\asymp e^{-0.016t}$, which makes even constant or saturated persistent danger summable once weighted \\
Literal $2^{60}$ cap, no arrivals & Removable stock eventually drains and $w_{P,t}=1$ under either rule, so the persistent suffix binds: $\beta_P>0$ under global capability; $a_{\mathrm{tr}}>0$ under capability fixed at creation \\
\bottomrule
\end{tabularx}
\end{table}

\noindent The lower comparison also shows divergence when either weighted account diverges, and convergent weighted accounts imply an eventually small mixed hazard, which supplies the premise of the upper comparison. A finite exposed step with $h_t=1$ overrides convergence of the suffix. A persistent component with $h_{P,t}=1$ does not by itself make the mixture equal one while a safer removable unit is selected with positive probability. These are analytic classifications, and no terminal magnitudes were evaluated.

\subsection{Stock guard}
\label{supp:stock-guard}

Capability-created stock is $\lceil\min(M_0C_t^{\kappa},2^{60})\rceil$, applied before the removable and persistent partition and before exogenous arrivals are added. The guard is unrelated to the logistic capacity $K$ and does not limit the F2 loads. Finite results at $T=400$ use this capped generator, which is inactive at the reported horizons, whereas the main text's infinite-horizon statements use the uncapped continuation with growing stock. The repository keeps the literal capped classifications separately; under the cap, some cases retain a very small but positive survival after a finite unsaturated prefix.

\subsection{Scenario values}

At $\theta=1$ with global capability, the baseline profile and $T=400$, the reach scenarios of main-text Table~5 give the values below. The hazard ratio of maintained-half selection to full uptake is 71.75, while the corresponding ratio of catastrophe probabilities is 46.44; uniform selection gives ratios of 1.558 and 1.552. Uniform and maintained-half selection are separate scenarios and do not bound the possible patterns of use.

\begin{center}
\footnotesize
\renewcommand{\arraystretch}{1.2}
\begin{tabular}{@{}lcc@{}}
\toprule
\textbf{Scenario} & $\Lambda_{400}$ & \textbf{Catastrophe probability} \\
\midrule
Full uptake, either rule & 0.0133704 & 0.0132815 \\
Zero uptake, uniform selection & 0.0208322 & 0.0206167 \\
Zero uptake, maintained-half selection & 0.959267 & 0.616826 \\
\bottomrule
\end{tabular}
\end{center}

With capability fixed at creation and no uptake, the capability-only pause changes cumulative hazard by $+0.000351$ under maintained selection and $+0.000899$ under uniform selection, purely through selection. With global capability and half uptake, the same pause gives $-0.004229$ and $+0.001438$. Each comparison uses its own matched baseline. The complete set of reach effects, with their signs, and the 72 tail classifications are in the repository.

\section{Fractional exercise of exposure}
\label{supp:fractional-exercise}

This section is an analytic extension, unused in every reported numerical evaluation, and distinct from the integer graded exposure of Section~\ref{supp:graded-exposure}. Suppose each of $L\in\mathbb{N}_0$ candidate encounter slots is exercised independently with probability $e\in[0,1]$ and, if exercised, fails with probability $h\in[0,1]$, with slot outcomes independent under this law and $L$ fixed and matched. Each slot then fails with probability $eh$, step survival is $(1-eh)^{L}$, and
\begin{equation}
\lambda=L\,\ell(eh),
\end{equation}
which differs from the expected-count substitution $Le\,\ell(h)$. For $0\le e_I\le e_B\le1$ with $e_Bh<1$, the avoided hazard is
\begin{equation}
A=L\int_{e_I}^{e_B}\frac{h}{1-xh}\,dx,\qquad
\frac{L(e_B-e_I)h}{1-e_Ih}\le A\le\frac{L(e_B-e_I)h}{1-e_Bh},
\end{equation}
by monotonicity of the integrand. If $\Gamma$ takes values in $[0,1]$ and the comparison satisfies the matched-law premises, the floor exercise probability $e_{\mathrm{floor}}=\Gamma(0,P)$ bounds the maximum benefit when substituted for $e_I$. These bounds may be summed over finite truncations; infinite cumulative differences require finite totals or an explicitly defined sum of step terms. At $e_Bh=1$ no finite bound on avoided hazard applies, and $h=0$ or $L=0$ gives zero. This law describes probabilistic exercise of integer slots, and is distinct both from a fractional deterministic encounter count and from the reach comparison's choice among sources of a single encounter.

\section{Prespecified comparisons (SC-A6)}
\label{supp:sca6}

\subsection{Specification, conventions and predictions}
\label{supp:sca6-spec}

The comparisons in this section followed a dated specification committed before any computation (code repository, commit 4636080, dated 16 November 2026). It fixed the grids, endpoints and twelve predictions (P1 to P12) and required reproduction checks against previously reported values before any new result was reported. All reproduction checks passed. No parameter was tuned after results were seen, and no exploratory run was added. Conventions follow Sections~\ref{supp:numerics} and~\ref{supp:terminal-bounds}: binary64 evaluation, 80-digit decimal enclosures for exponential ceilings, terminal-bound padding $\epsilon=10^{-12}$, numerical-zero labels at absolute $10^{-12}$ and relative $10^{-10}$, and $\Delta\Lambda=\Lambda^{I}-\Lambda^{B}$. Comparisons whose bounds overlap are labelled unresolved and are not assigned a sign. Changes in catastrophe probability are reported in percentage points throughout.

For the split and time-only exposure variants (V1 and V2, Section~\ref{supp:sca6-c1}), the specified decimal rates were converted exactly before binary64 evaluation, because rounding them separately left a discrepancy below one unit in the last place at exact equality cases. All restraint cells on the normalised clock reported here use the exact conversion, and the earlier evaluation is preserved in the repository. Table~\ref{tab:supp-predictions} gives the verdict on each prediction.

{\footnotesize
	\renewcommand{\arraystretch}{1.2}
	\begin{longtable}{@{}>{\raggedright\arraybackslash}p{0.6cm}>{\raggedright\arraybackslash}p{6.2cm}>{\raggedright\arraybackslash}p{1.9cm}>{\raggedright\arraybackslash}p{5.8cm}@{}}
		\caption{Prespecified predictions and verdicts.}\label{tab:supp-predictions}\\
		\toprule
		& \textbf{Prediction} & \textbf{Verdict} & \textbf{Evidence} \\
		\midrule
		\endfirsthead
		\multicolumn{4}{@{}l}{\textit{Table \thetable{} continued}}\\
		\toprule
		& \textbf{Prediction} & \textbf{Verdict} & \textbf{Evidence} \\
		\midrule
		\endhead
		\bottomrule
		\endfoot
		P1 & Faster growth raises terminal risk where the margin derivative is negative and lowers it where the derivative is positive, with $\theta^*=1+\psi/\alpha$ for the independent and fixed-half laws and $\theta^*=1$ under perfect commonality & Supported & 492 resolved terminal comparisons with a nonzero derivative, excluding pairs in which both paths diverge; no contrary sign \\
		P2 & Near $\theta^*$, finite endpoints may depart in sign from the asymptotic prediction & Partly supported & No strict reversal between finite and terminal endpoints; 52 label changes, all to or from a null label (Section~\ref{supp:sca6-b1}) \\
		P3 & At $\alpha=0.7$, $\psi=0.35$, $\theta=1.5$ the derivative is zero and no sign is predicted & Supported (reported as found) & Faster growth lowered terminal risk under all four laws and for all three growth-rate pairs, by 0.06 to 0.09 points for $g$ from 0.01 to 0.03 \\
		P4 & After the window under V0, the pause lowers step hazard under the independent and fixed-half laws if and only if $\psi>\alpha(\theta-1)$ (capability-only) or $\psi+\alpha E_Q/(g_0D_{\mathrm{eq}})>\alpha(\theta-1)$ (combined) & Partly supported & 960 post-window hazard ratios; 12 exceptions, all at exact equality, where integer ceilings and the nonlinear common account decide the sign \\
		P5 & Under perfect commonality a capability-only pause raises post-window step hazard when $\theta>1$ and lowers it when $\theta<1$ & Supported & 1,080 ratios; no contrary sign. At $\theta=1$ the capability-only pause leaves hazard identical \\
		P6 & V2 reproduces the earlier capability-stock pattern at $\theta>1$; V0 at $\psi=0.7$ reverses it below $\theta\approx2$; V1 lies between, with threshold $1+0.5\psi_{\mathrm{tot}}/\alpha$ & Supported & At $\theta=1.5$, $\psi_{\mathrm{tot}}=0.7$, independent law, post-window hazard ratios at step 1,000 of 0.869 (V0), 1.000 (V1) and 1.150 (V2) \\
		P7 & Temporary windows never change phase; where both arms diverge only the timing of catastrophe differs & Supported & All matched arms share their phase. All 360 observed delays are positive, and the 72 censored delays exceed 406 steps (Section~\ref{supp:sca6-delay}) \\
		P8 & Total effects include the window, so the terminal sign may depart from the post-window prediction near the thresholds & Supported & 441 cells in which the terminal label differs from the post-window prediction, all listed in the repository \\
		P9 & Under the binary gate, the exposure allocation is nonzero only when the backlog at onset drains within the window; at $\theta\ge1$ the net sign follows the exposure allocation & Partly supported & No nonzero exposure allocation without an additional closed step. The second part fails: 252 arms at $\theta\ge1$ raise risk with a zero exposure allocation \\
		P10 & Under the graded gate, the capability-only pause lowers $\Lambda_{400}$ for $\theta$ below about $1+\kappa/\alpha\approx2.14$ at every onset & Supported & 20 of 20 such arms lower cumulative hazard \\
		P11 & Under the graded gate, a persistent unit reduces but does not eliminate the exposure allocation & Partly supported & The allocation remains nonzero in all 72 persistent arms, but it equals the removable value in every one (largest difference $2.8\times10^{-14}$). The predicted reduction did not occur \\
		P12 & The binary-gate sign results at $\theta=1.5$ (harmful partial slowdowns; persistence reversing the pause) hold only at low backlog and change under the graded gate & Supported & Graded combined pause at $\theta=1.5$: $\Delta\Lambda_{400}=-0.2375$ (removable) and $-0.2375$ (persistent) at onset 100; $-0.1825$ and $-0.1825$ at onset 200 \\
	\end{longtable}
}

\subsection{Regime map of the growth effect}
\label{supp:sca6-b1}

The normalised clock of main-text Section 2.3 was evaluated over ten values of $\theta$ from 0 to 2.5 (0, 0.5, 0.75, 1, 1.25, 1.5, 1.75, 2, 2.25 and 2.5), $\psi\in\{0,0.35,0.7\}$, $g\in\{0.01,0.02,0.03\}$, $\alpha\in\{0.7,1.5\}$ and the four encounter laws, with $h_0=10^{-4}$, $E_0=10$, $q_{\mathrm{aut}}=0.03$ and $\eta_{\mathrm{aut}}=0$, giving 720 trajectories. The $\alpha=0.7$ cells reproduced the SC-A1 and SC-A2 values of Section~\ref{supp:clock-bounds}. Each trajectory was evaluated at $T=400$, $T=1{,}000$, the destination $\log(C_t/C_0)\ge6$ and the terminal endpoint (Section~\ref{supp:terminal-bounds}).

\begin{figure}[htbp]
	\centering
	\includegraphics[width=\textwidth,height=0.9\textheight,keepaspectratio]{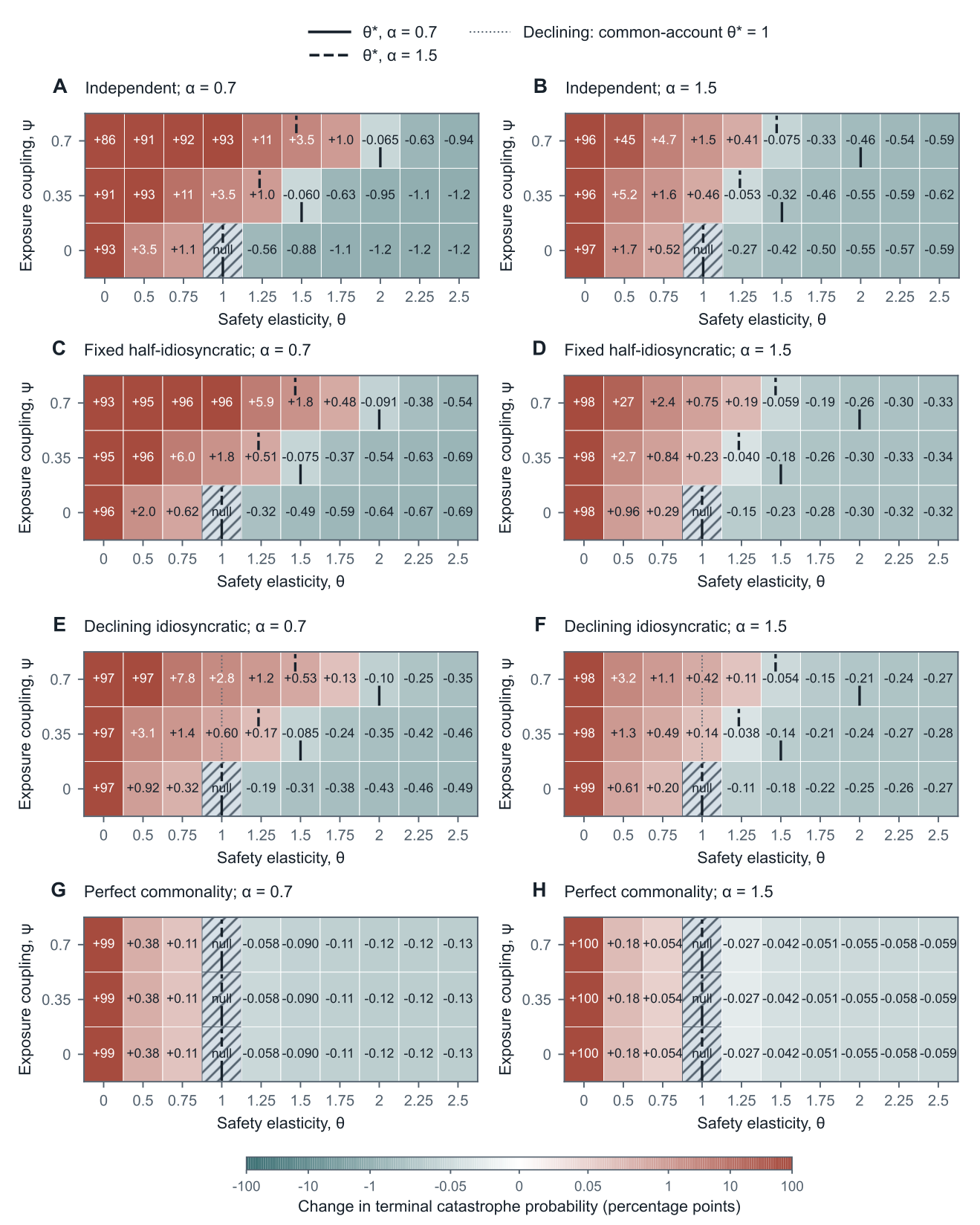}
	\caption{\textbf{Regime map of the growth effect for all four encounter laws.} Each cell shows the change in terminal catastrophe probability, in percentage points, when capability growth rises from $g=0.01$ to 0.03, over the elasticity of safety $\theta$ (columns) and the exposure coupling $\psi$ (rows). Rows of panels are the independent, fixed half-idiosyncratic, declining-share and perfect-commonality laws; columns of panels are $\alpha=0.7$ and $\alpha=1.5$. Fill uses a diverging symmetric-log scale centred at zero, with linear threshold 0.05 points and limits of $\pm100$ points; decreases are teal and increases red. Hatched cells are pairs in which both paths diverge, or comparisons that are null or unresolved. Ticks mark $\theta^*=1+\psi/\alpha$ (solid, $\alpha=0.7$; dashed, $\alpha=1.5$), or $\theta^*=1$ under perfect commonality. Under the declining share they mark the idiosyncratic-account threshold, and a dotted tick marks the common-account threshold at $\theta=1$. Normalised clock with $h_0=10^{-4}$, $E_0=10$, $q_{\mathrm{aut}}=0.03$ and $\eta_{\mathrm{aut}}=0$. Main-text Figure 5A and B show the independent and perfect-commonality panels at $\alpha=0.7$.}
	\label{fig:supp-regime}
\end{figure}

For the independent and fixed-half laws, the derivative of the independent margin with respect to $g$ is $\alpha(\theta-1)-\psi$, giving thresholds $\theta^*=1$, 1.5 and 2.0 for $\psi=0$, 0.35 and 0.7 at $\alpha=0.7$, and $\theta^*=1$, 1.233 and 1.467 at $\alpha=1.5$. Under perfect commonality the threshold is $\theta^*=1$ at every $\psi$. Excluding pairs in which both paths diverge, 492 terminal comparisons had a nonzero derivative and a resolved sign, and every one followed the threshold (Figure~\ref{fig:supp-regime}). Under the declining share, the common account has derivative $\alpha(\theta-1)$ and the idiosyncratic account $\alpha(\theta-1)-\psi$, so its sign could have switched anywhere between $\theta=1$ and the independent threshold. In every combination of $\psi$ and $\alpha$ it switched at the same grid interval as the independent law, so the idiosyncratic account decided the sign of the growth effect throughout the tested grid.

At $\alpha=0.7$, $\psi=0.35$ and $\theta=1.5$, the margin derivative is exactly zero. Faster growth there lowered terminal catastrophe probability under all four laws and for each growth-rate pair, by 0.06 percentage points under independence, 0.07 under the fixed half-idiosyncratic share and 0.09 under the declining share, for $g$ from 0.01 to 0.03. Under perfect commonality this point lies above that law's threshold of $\theta^*=1$, so its decrease (0.09 points) was predicted. The asymptotic margin does not change with $g$ at this point, so the residual reflects the finite prefix, and it is not interpreted in the main text.

No growth-rate comparison strictly reversed sign between endpoints. The 52 label changes all involve a null label. At $\theta=1$ with $\psi=0$, and under perfect commonality at $\theta=1$ for every $\psi$, fixed-step and terminal effects were null while faster growth reached the destination in fewer steps and so lowered risk to it. At $\theta\le0.5$, some finite-endpoint increases became terminal nulls because both paths diverged. The same holds for the 504 SC-A2 comparison records (Section~\ref{supp:clock-bounds}): none strictly reversed sign, and the 12 comparisons that were null at fixed time became destination benefits.

\FloatBarrier

\subsection{Phase example}
\label{supp:sca6-phase}

\begin{figure}[htbp]
	\centering
	\includegraphics[width=\textwidth]{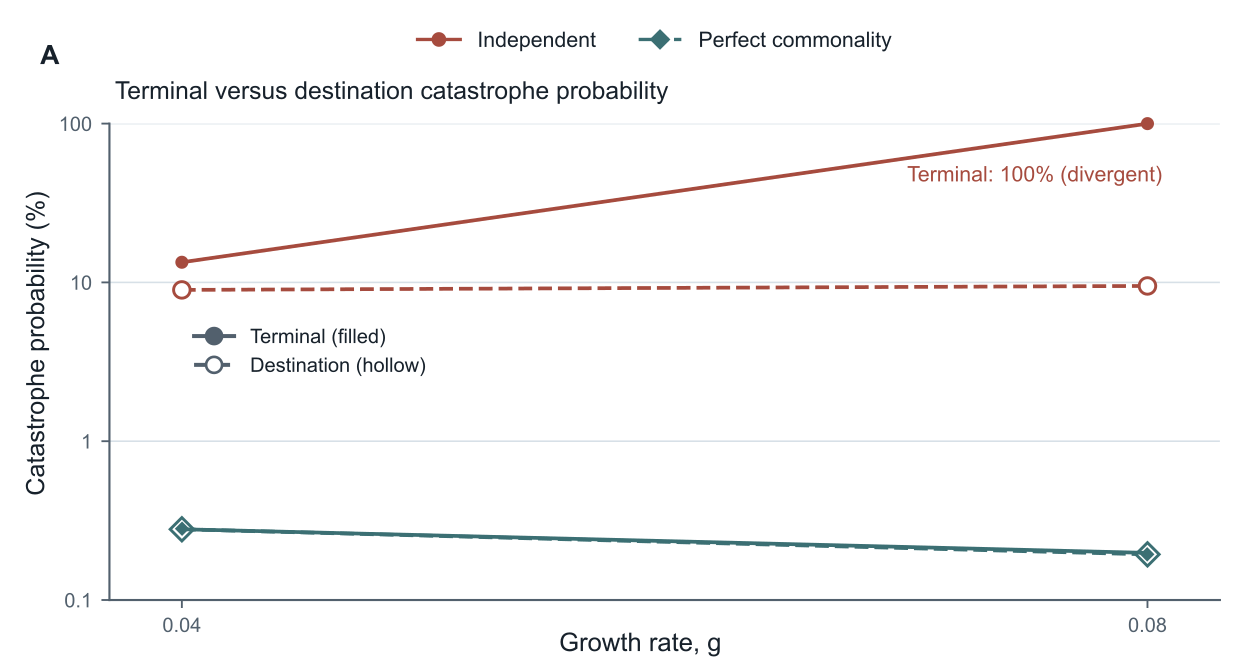}
	\caption{\textbf{A change of phase concealed at the destination.} Catastrophe probability at the destination (hollow markers) and terminal catastrophe probability (filled markers), on a logarithmic axis, for $g=0.04$ and 0.08 at $\theta=1.5$ and $\psi=0.7$. Under independence, destination probabilities remain near 9\% while terminal probability rises from 13.40\% to 100\%. Perfect commonality remains convergent, and its terminal and destination markers nearly coincide. Lines connect evaluated cases without estimating intermediate values. Terminal bounds are narrower than the markers. Parameters: $\alpha=0.7$, $q_{\mathrm{aut}}=0.03$, $\eta_{\mathrm{aut}}=0$, $E_0=10$, $h_0=10^{-4}$.}
	\label{fig:supp-phase}
\end{figure}

At $\theta=1.5$ and $\psi=0.7$, the independent margin is $0.021-0.35g$, which is positive at $g=0.04$ ($+0.007$) and negative at $g=0.08$ ($-0.007$). Raising $g$ from 0.04 to 0.08 raised terminal catastrophe probability under independence from 13.40\% to 100\%, while risk to the destination, reached after 150 and 75 steps, was 8.97\% and 9.50\%. Under perfect commonality both paths converged, with terminal probabilities of 0.280\% and 0.199\%. At $g=0.08$ the stored finite survival $S_{1000}\approx6.11\times10^{-69}$ remains positive, and terminal zero follows from analytic divergence (Section~\ref{supp:clock-bounds}). Figure~\ref{fig:supp-phase} shows the example.

\FloatBarrier

\subsection{Bounded exposure in absolute terms}
\label{supp:sca6-b2}

Table~\ref{tab:supp-logistic} gives terminal catastrophe probability for the 36 logistic paths of Section~\ref{supp:logistic-accounting} and for the exponential review slice, at $\theta=1.5$ and $\psi=0.7$. All bound widths are below $10^{-8}$ percentage points and are not shown.

\begin{table}[htbp]
	\caption{Terminal catastrophe probability (\%) under logistic and exponential exposure ($\theta=1.5$, $\psi=0.7$). The final column is the change from $g=0.01$ to 0.03 in percentage points.}
	\label{tab:supp-logistic}
	\footnotesize
	\renewcommand{\arraystretch}{1.15}
	\begin{tabular}{@{}llrrrr@{}}
		\toprule
		\textbf{Exposure} & \textbf{Encounter law} & $g=0.01$ & $g=0.02$ & $g=0.03$ & \textbf{Change} \\
		\midrule
		$K=100$ & Independent & 5.41 & 5.86 & 6.08 & $+0.67$ \\
		& Fixed half-idiosyncratic & 2.94 & 3.14 & 3.24 & $+0.30$ \\
		& Declining share & 2.05 & 2.14 & 2.21 & $+0.15$ \\
		& Perfect commonality & 0.40 & 0.35 & 0.31 & $-0.09$ \\
		\midrule
		$K=1{,}000$ & Independent & 5.67 & 6.77 & 7.97 & $+2.30$ \\
		& Fixed half-idiosyncratic & 3.07 & 3.61 & 4.22 & $+1.15$ \\
		& Declining share & 2.10 & 2.30 & 2.54 & $+0.44$ \\
		& Perfect commonality & 0.40 & 0.35 & 0.31 & $-0.09$ \\
		\midrule
		$K=10{,}000$ & Independent & 5.70 & 6.98 & 8.77 & $+3.07$ \\
		& Fixed half-idiosyncratic & 3.09 & 3.72 & 4.63 & $+1.55$ \\
		& Declining share & 2.11 & 2.32 & 2.62 & $+0.51$ \\
		& Perfect commonality & 0.40 & 0.35 & 0.31 & $-0.09$ \\
		\midrule
		Exponential & Independent & 5.71 & 7.02 & 9.18 & $+3.47$ \\
		& Fixed half-idiosyncratic & 3.09 & 3.74 & 4.85 & $+1.76$ \\
		& Declining share & 2.11 & 2.32 & 2.63 & $+0.53$ \\
		& Perfect commonality & 0.40 & 0.35 & 0.31 & $-0.09$ \\
		\bottomrule
	\end{tabular}
	
	\vspace{0.6ex}
	\begin{minipage}{\textwidth}
		\footnotesize
		Perfect-commonality values are identical across capacities because hazard under that law does not depend on encounter count. Changes are computed from unrounded values. Normalised clock with $\alpha=0.7$, $q_{\mathrm{aut}}=0.03$, $\eta_{\mathrm{aut}}=0$, $E_0=10$ and $h_0=10^{-4}$.
	\end{minipage}
\end{table}

\subsection{Restraint on the normalised clock}
\label{supp:sca6-c1}

\paragraph{Design.} The capability profiles of main-text Section 2.4 were applied to the normalised clock, which has no stock, gate or remediation. With baseline growth $g_0=0.02$, safety follows $\log Q_t=A_t+\theta\log C_t$ with $q_{\mathrm{aut}}=0.03$, combined versions add $\Delta q=0.008$, 0.004 and 0.002 over the three windows so that $E_Q=0.16$, and capability-only versions add none. Encounter danger is $h_t=\min\{1,h_0\exp(-\alpha[A_t+(\theta-1)\log C_t])\}$. Exposure is $E_t=\lceil E_0C_t^{\psi}e^{\eta_{\mathrm{aut}}t}\rceil$ in three variants with the same baseline path. In V0 all exposure growth is linked to capability ($\psi\in\{0,0.35,0.7\}$, $\eta_{\mathrm{aut}}=0$). In V1 half is linked to capability and half to time ($\psi=0.5\psi_{\mathrm{tot}}$, $\eta_{\mathrm{aut}}=0.5\psi_{\mathrm{tot}}g_0$). In V2 all is linked to time ($\psi=0$, $\eta_{\mathrm{aut}}=\psi_{\mathrm{tot}}g_0$), with $\psi_{\mathrm{tot}}\in\{0.35,0.7\}$ for V1 and V2. A bounded version of V0 used logistic exposure with $K=1{,}000$ at $\psi=0.7$. Each combination was run at all ten values of $\theta$, under all four laws, with onsets $t_0=100$ (primary) and 200, and for V0 at $\psi=0.7$ also at $\alpha=1.5$. The comparisons comprise 20,160 endpoint records.

\paragraph{Thresholds.} After the window, a profile leaves capability $g_0D_{\mathrm{eq}}$ below baseline, which changes log encounter danger by $\alpha[(\theta-1)g_0D_{\mathrm{eq}}-E_Q]$ and log exposure by $-\psi g_0D_{\mathrm{eq}}$, where $\psi$ is the capability-linked coupling only. Under the independent and fixed-half laws, later step hazard is therefore lower than baseline when $\theta<1+\psi/\alpha+E_Q/(g_0D_{\mathrm{eq}})$, which at $\alpha=0.7$ and $\psi_{\mathrm{tot}}=0.7$ gives $\theta=2.0$, 1.5 and 1.0 for capability-only pauses under V0, V1 and V2, and $\theta=2.4$, 1.9 and 1.4 for combined pauses. At $\theta=1.5$ and the independent law, the post-window hazard ratio at step 1,000 was 0.869 under V0, 1.000 under V1 and 1.150 under V2. The post-window threshold assumes exponential exposure. Under bounded V0 (\(K=1{,}000\)), both paths yield 1,000 encounters after rounding at step 1,000. At \(\theta=1.5\), the capability-only pause therefore gives a step hazard 15.0\% higher than baseline at that point, yet lowers terminal catastrophe probability by 0.134 percentage points because it avoided hazard earlier. The terminal sign of the pause, which also includes hazard incurred during the window, changed between $\theta=2.0$ and 2.25, between 1.25 and 1.5, and at 1.0 for capability-only pauses under V0, V1 and V2, and between 2.25 and 2.5, 1.75 and 2.0, and 1.25 and 1.5 for combined pauses. Main-text Figure 6 shows these cells.

\paragraph{Headline values.} Table~\ref{tab:supp-c1} gives the terminal effect of the full pause at $\theta=1.5$ for both onsets and for the bounded variant. The later onset shrank every effect without changing its sign.

\begin{table}[htbp]
	\caption{Change in terminal catastrophe probability (percentage points) from a full pause on the normalised clock ($\theta=1.5$, $\psi_{\mathrm{tot}}=0.7$, independent law).}
	\label{tab:supp-c1}
	\footnotesize
	\renewcommand{\arraystretch}{1.15}
	\begin{tabular}{@{}lrrrrr@{}}
		\toprule
		& & \multicolumn{2}{c}{\textbf{Onset 100}} & \multicolumn{2}{c}{\textbf{Onset 200}} \\
		\cmidrule(lr){3-4}\cmidrule(l){5-6}
		\textbf{Exposure} & \textbf{Baseline (\%)} & \textbf{Combined} & \textbf{Capability-only} & \textbf{Combined} & \textbf{Capability-only} \\
		\midrule
		V0, linked to capability & 7.02 & $-0.329$ & $-0.194$ & $-0.080$ & $-0.047$ \\
		V1, half linked & 7.02 & $-0.154$ & $+0.001$ & $-0.038$ & $+0.0001$ \\
		V2, linked to time & 7.02 & $+0.041$ & $+0.218$ & $+0.010$ & $+0.054$ \\
		V0, logistic ($K=1{,}000$) & 6.77 & $-0.255$ & $-0.134$ & $-0.039$ & $-0.015$ \\
		\bottomrule
	\end{tabular}
	
	\vspace{0.6ex}
	\begin{minipage}{\textwidth}
		\footnotesize
		Pause profile $(s,D)=(0,20)$ with $D_{\mathrm{eq}}=20$; combined versions add $E_Q=0.16$. $\alpha=0.7$, $g_0=0.02$, $q_{\mathrm{aut}}=0.03$, $E_0=10$, $h_0=10^{-4}$. All bounds are narrower than the reported precision. Values at $T=400$ and $T=1{,}000$ differ from the terminal values by less than 0.01 points.
	\end{minipage}
\end{table}

\paragraph{Endpoint dependence.} Of 1,021 endpoint-label changes among the restraint comparisons, 229 were strict reversals, and every one raised catastrophe probability at the destination while lowering terminal probability (Table~\ref{tab:supp-reversals}). A paused path reaches the destination later, and so meets more encounters before it, even when its later hazard is lower. Of the 229, 222 occurred at onset 200, where the window lies closer to the step at which baseline reaches the destination (step 300), and 7 at onset 100. By encounter law they comprised 69 independent, 68 fixed-half, 56 perfect-commonality and 36 declining-share comparisons. The remaining label changes involve a null or unresolved label. The 54 unresolved comparisons are all capability-only arms at $\theta=1$ with no capability-linked exposure (V0 at $\psi=0$, and V2), under the three partly idiosyncratic laws and at both onsets. There, the pause leaves encounter danger and exposure unchanged, so the terminal bounds of the two arms overlap and only the destination, reached later, registers a change.

\begin{table}[htbp]
	\caption{Strict reversals between the destination and terminal endpoints in restraint comparisons on the normalised clock. Every reversal is an increase in risk to the destination with a decrease in terminal risk.}
	\label{tab:supp-reversals}
	\footnotesize
	\renewcommand{\arraystretch}{1.15}
	\begin{tabular}{@{}lrrrr@{}}
		\toprule
		& \textbf{Onset 100} & \multicolumn{2}{c}{\textbf{Onset 200}} & \\
		\cmidrule(lr){2-2}\cmidrule(lr){3-4}
		\textbf{Exposure} & \textbf{Capability-only} & \textbf{Capability-only} & \textbf{Combined} & \textbf{Total} \\
		\midrule
		V0, exponential & 3 & 42 & 33 & 78 \\
		V0, logistic ($K=1{,}000$) & 0 & 13 & 8 & 21 \\
		V1 & 0 & 32 & 28 & 60 \\
		V2 & 4 & 30 & 36 & 70 \\
		\midrule
		Total & 7 & 117 & 105 & 229 \\
		\bottomrule
	\end{tabular}
	
	\vspace{0.6ex}
	\begin{minipage}{\textwidth}
		\footnotesize
		No combined profile reversed at onset 100. Counts pool the three profiles, all values of $\theta$ and $\psi_{\mathrm{tot}}$, and the four encounter laws; all reversals occurred at $\alpha=0.7$. The full list is in the repository.
	\end{minipage}
\end{table}

\paragraph{Delay where catastrophe is certain.}
\label{supp:sca6-delay}
Where both arms diverge, terminal catastrophe probability is one in both, and a pause can change only when catastrophe occurs. Divergent pairs arose at $\theta=0$ for $\psi_{\mathrm{tot}}=0.35$, and at $\theta=0$ and 0.5 for $\psi_{\mathrm{tot}}=0.7$, under the independent and fixed-half laws; the cases at the margin equality ($\psi_{\mathrm{tot}}=0.35$, $\theta=0$ and $\psi_{\mathrm{tot}}=0.7$, $\theta=0.5$) are divergent by the two-sided comparability of Section~\ref{supp:regular-tails}. For each pair, the first step at which survival fell below 0.5 and below 0.1 was recorded for both arms, with horizons extended to 5,000 steps. Of 432 threshold records, 360 were observed and every observed delay was positive. The 72 censored records are all fixed-half paths at the 0.1 threshold, on which the baseline crossed between steps 4,584 and 4,595 but the paused arm had not crossed by step 5,000, so each of these delays is at least 406 steps. Table~\ref{tab:supp-delay} summarises the delays.

\begin{table}[htbp]
	\caption{Delay to catastrophe thresholds (modelled steps) in divergent restraint pairs on the normalised clock. Entries are median [range] over observed records.}
	\label{tab:supp-delay}
	\footnotesize
	\renewcommand{\arraystretch}{1.15}
	\begin{tabular}{@{}lllcc@{}}
		\toprule
		\textbf{Exposure} & \textbf{Version} & \textbf{Profile} & \textbf{Survival below 0.5} & \textbf{Survival below 0.1} \\
		\midrule
		V0 & Combined & Pause & 374 [32, 892] & 779 [78, 1{,}540] \\
		& & Half speed & 367 [27, 885] & 776 [76, 1{,}533] \\
		& & Three-quarter speed & 354 [14, 872] & 769 [73, 1{,}521] \\
		& Capability-only & Pause & 278 [26, 663] & 583 [64, 1{,}145] \\
		& & Half speed & 273 [21, 657] & 581 [63, 1{,}139] \\
		& & Three-quarter speed & 263 [11, 648] & 575 [60, 1{,}130] \\
		\midrule
		V1 & Combined & Pause & 281 [24, 744] & 538 [61, 1{,}286] \\
		& & Half speed & 276 [20, 738] & 536 [60, 1{,}281] \\
		& & Three-quarter speed & 266 [11, 726] & 531 [57, 1{,}270] \\
		& Capability-only & Pause & 195 [19, 530] & 367 [47, 918] \\
		& & Half speed & 191 [15, 526] & 365 [47, 914] \\
		& & Three-quarter speed & 184 [8, 518] & 362 [44, 906] \\
		\midrule
		V2 & Combined & Pause & 199 [17, 608] & 327 [44, 1{,}051] \\
		& & Half speed & 195 [14, 604] & 325 [43, 1{,}047] \\
		& & Three-quarter speed & 188 [7, 594] & 322 [41, 1{,}038] \\
		& Capability-only & Pause & 121 [12, 410] & 177 [31, 708] \\
		& & Half speed & 119 [10, 406] & 176 [31, 705] \\
		& & Three-quarter speed & 115 [5, 400] & 174 [29, 698] \\
		\bottomrule
	\end{tabular}
	
	\vspace{0.6ex}
	\begin{minipage}{\textwidth}
		\footnotesize
		Each row pools 12 pairs over $\theta$, $\psi_{\mathrm{tot}}$, encounter law and onset. At the 0.5 threshold all 12 were observed; at the 0.1 threshold 8 were observed and 4 fixed-half pairs were censored at step 5,000 in every row. Medians of an even number of records are rounded to the nearest step.
	\end{minipage}
\end{table}

\subsection{Restraint in the capability-stock family}
\label{supp:sca6-c2}

\begin{figure}[htbp]
	\centering
	\includegraphics[width=\textwidth]{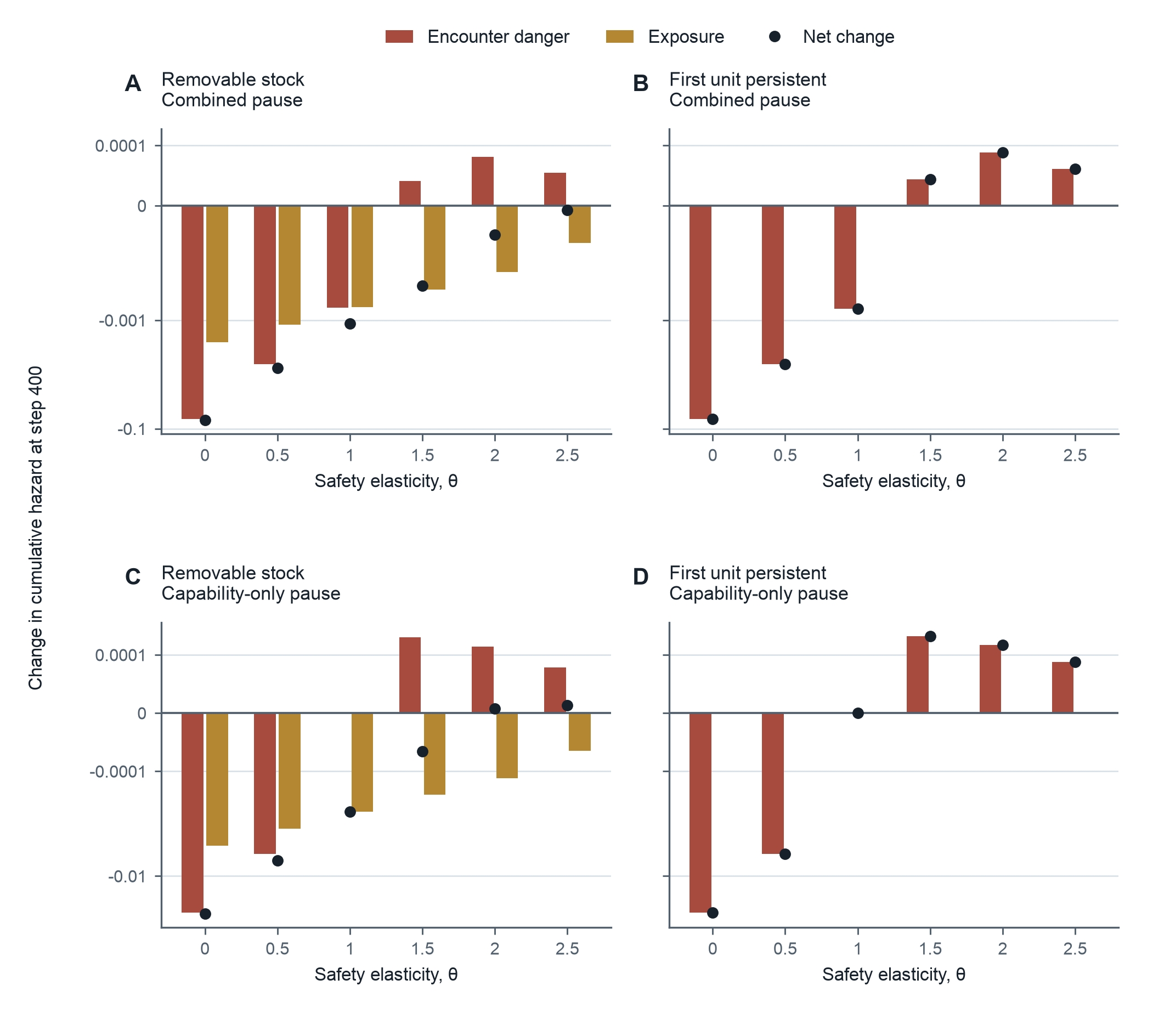}
	\caption{\textbf{Danger and exposure allocations of a full pause in the capability-stock family under the binary gate.} Bars show the danger allocation $D_{\mathrm{sym}}$ and the exposure allocation $X_{\mathrm{sym}}$ of the change in cumulative hazard at step 400, averaged over both substitution orders; markers show the net change $\Delta\Lambda_{400}$, which equals their sum. Negative values are reductions. (A, B) Combined pause, with $D_{\mathrm{eq}}=20$ and $E_Q=0.16$. (C, D) Capability-only pause. (A, C) All opportunity removable. (B, D) The first of the 21 units created at step 1 is persistent, so the exposure allocation is exactly zero. The vertical axis uses a symmetric-log scale with linear threshold $10^{-4}$. Capability-stock family with $g_0=0.02$, $q_{\mathrm{aut}}=0.01$, onset at step 100 and independent encounters.}
	\label{fig:supp-binary}
\end{figure}

\paragraph{Binary gate.} Figure~\ref{fig:supp-binary} shows the danger and exposure allocations of the full pause under the binary gate. Under the binary gate the exposure allocation comes only from steps on which the pause closes the gate, which requires the removable backlog at onset to drain within the window. Across all one-at-a-time sensitivity cells, no exposure allocation was nonzero without at least one additional closed step. Table~\ref{tab:supp-binary} shows the consequence at $\theta=1.5$. Where the backlog at onset was small (one to nine units), the full pause closed 13 to 20 additional steps and lowered cumulative hazard with all opportunity removable, while one persistent unit removed the exposure allocation and reversed the sign. Where the backlog was large (48 to 300 units, at later onset, larger stock scale or faster creation), the pause closed no steps, and the removable architecture behaved exactly like the persistent one, with the pause raising risk. A single persistent unit and a large backlog therefore act through the same route under this gate. The full grid over $\theta$, arms and architectures is in the repository.

\begin{table}[htbp]
	\caption{One-at-a-time sensitivity of the full pause under the binary gate ($\theta=1.5$, $T=400$).}
	\label{tab:supp-binary}
	\footnotesize
	\renewcommand{\arraystretch}{1.15}
	\begin{tabular}{@{}lrrrrrr@{}}
		\toprule
		& & & \multicolumn{2}{c}{\textbf{Removable, combined}} & \textbf{Removable,} & \textbf{Persistent,} \\
		\cmidrule(lr){4-5}
		\textbf{Setting} & \textbf{Backlog} & \textbf{Closed} & $\Delta\Lambda_{400}$ & $X_{\mathrm{sym}}$ & \textbf{cap.-only} $\Delta\Lambda_{400}$ & \textbf{combined} $\Delta\Lambda_{400}$ \\
		\midrule
		Base$^{a}$ & 9 & 13 & $-2.29$ & $-2.70$ & $-0.65$ & $+0.43$ \\
		$t_0=50$ & 1 & 20 & $-7.66$ & $-8.46$ & $-4.53$ & $+0.88$ \\
		$t_0=150$ & 80 & 0 & $+0.21$ & 0 & $+1.12$ & $+0.21$ \\
		$t_0=200$ & 300 & 0 & $+0.10$ & 0 & $+0.54$ & $+0.10$ \\
		Quota $r=2$ & 2 & 20 & $-3.96$ & $-4.36$ & $-2.36$ & $+0.43$ \\
		$M_0=10$ & 1 & 20 & $-3.86$ & $-4.26$ & $-2.30$ & $+0.43$ \\
		$M_0=40$ & 100 & 0 & $+0.43$ & 0 & $+2.29$ & $+0.43$ \\
		$\kappa=0.6$ & 1 & 20 & $-3.86$ & $-4.25$ & $-2.30$ & $+0.43$ \\
		$\kappa=1.0$ & 49 & 0 & $+0.43$ & 0 & $+2.29$ & $+0.43$ \\
		\bottomrule
	\end{tabular}
	
	\vspace{0.6ex}
	\begin{minipage}{\textwidth}
		\footnotesize
		Hazard values are $\times10^{-4}$. Backlog is the removable stock at onset on the baseline path; closed is the number of steps the full pause closes beyond those closed at baseline. $^{a}$Onset $t_0=100$, quota $r=1$, $M_0=20$ and $\kappa=0.8$; each other setting changes one factor from the base. Changes in catastrophe probability are below 0.08 percentage points in every cell.
	\end{minipage}
\end{table}

\FloatBarrier

\begin{figure}[htbp]
	\centering
	\includegraphics[width=\textwidth]{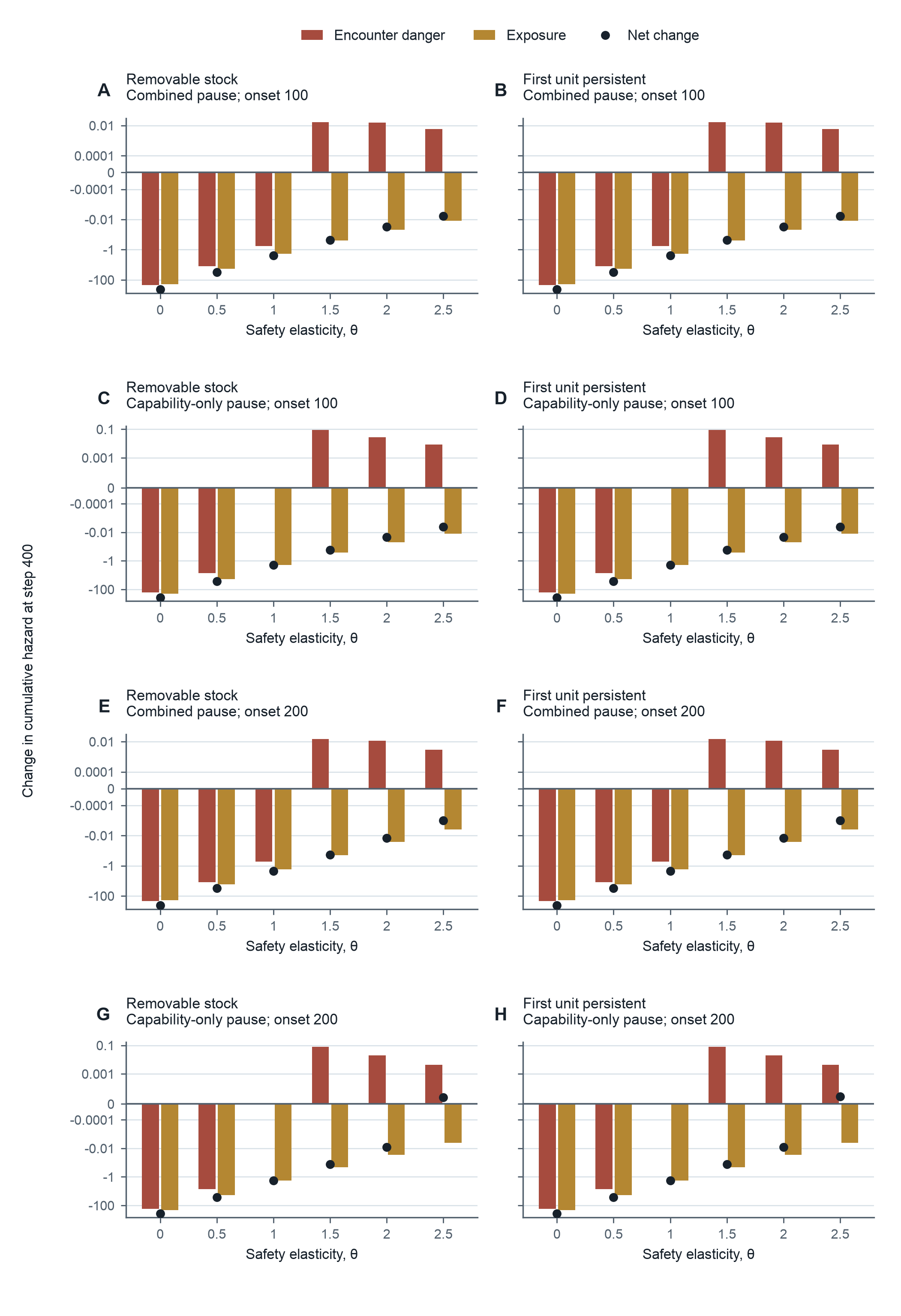}
	\caption{\textbf{Danger and exposure allocations of a full pause in the capability-stock family under the graded gate.} As Figure~\ref{fig:supp-binary}, with $\Gamma(R,P)=R+P$ in place of the binary gate, for onsets at step 100 and step 200. The exposure allocation is the same in the removable and persistent architectures. The vertical axis uses a symmetric-log scale with linear threshold $10^{-4}$.}
	\label{fig:supp-graded}
\end{figure}

\paragraph{Graded gate.} With $\Gamma(R,P)=R+P$, each surviving unit supplies one encounter per step, so exposure scales with the stock remaining and a pause lowers exposure on every step of its window and after it. Table~\ref{tab:supp-graded} and Figure~\ref{fig:supp-graded} give the full pause. At $\theta=0$ and 0.5, baseline catastrophe probability rounds to 100\% by step 400 and the pause lowers cumulative hazard by 26 to 422 without a resolvable change in probability. From $\theta=1$ to 2, both versions lowered catastrophe probability at both onsets, by up to 12.4 percentage points at $\theta=1.5$, and at $\theta=2.5$ only the capability-only pause at onset 200 raised it, by 0.004 points. Of the 144 graded intervention arms, 138 lowered cumulative hazard; the six exceptions were capability-only arms at $\theta=2.5$ and onset 200, above the threshold of about $1+\kappa/\alpha\approx2.14$, with $\Delta\Lambda_{400}$ between $+4\times10^{-5}$ and $+2.3\times10^{-4}$. A persistent unit left the exposure allocation unchanged in every arm and changed each probability effect by at most 0.06 points, because the pause never brought exposure close to the floor of one encounter that the unit maintains. The largest stock evaluated was 12,037 units, and the $2^{60}$ guard was inactive.

\begin{table}[htbp]
	\caption{Change in catastrophe probability at step 400 (percentage points) from a full pause under the graded gate, all opportunity removable.}
	\label{tab:supp-graded}
	\footnotesize
	\renewcommand{\arraystretch}{1.15}
	\begin{tabular}{@{}lrrrrr@{}}
		\toprule
		& & \multicolumn{2}{c}{\textbf{Onset 100}} & \multicolumn{2}{c}{\textbf{Onset 200}} \\
		\cmidrule(lr){3-4}\cmidrule(l){5-6}
		$\theta$ & \textbf{Baseline (\%)} & \textbf{Combined} & \textbf{Capability-only} & \textbf{Combined} & \textbf{Capability-only} \\
		\midrule
		1 & 99.85 & $-1.68$ & $-0.99$ & $-1.37$ & $-0.82$ \\
		1.5 & 53.62 & $-12.44$ & $-9.08$ & $-9.29$ & $-6.48$ \\
		2 & 13.03 & $-2.77$ & $-1.95$ & $-1.30$ & $-0.70$ \\
		2.5 & 4.83 & $-0.58$ & $-0.41$ & $-0.10$ & $+0.004$ \\
		\bottomrule
	\end{tabular}
	
	\vspace{0.6ex}
	\begin{minipage}{\textwidth}
		\footnotesize
		Capability-stock family with $g_0=0.02$, $q_{\mathrm{aut}}=0.01$, $M_0=20$, $\kappa=0.8$, quota 1, independent encounters and $\Gamma(R,P)=R+P$. At $\theta=0$ and 0.5 baseline probability rounds to 100\% and $\Delta\Lambda_{400}$ lies between $-26$ and $-422$. With one persistent unit, baselines are 99.85\%, 53.82\%, 13.22\% and 4.95\%, and every effect is within 0.06 points of the value shown.
	\end{minipage}
\end{table}

\FloatBarrier

\paragraph{Delay.} Delay metrics were computed for $\theta\in\{0,0.5\}$, where both arms diverge under uncapped stock, with horizons to 2,000 steps. Of 528 threshold records, 312 were observed: 276 delays were positive, 36 were zero and none was negative (Table~\ref{tab:supp-delay-c2}). All 216 censored records are binary-gate paths at $\theta=0.5$, on which neither arm crossed the threshold within the horizon, so they carry no delay estimate; 192 reached the specified horizon and 24 stopped at step 1,929, the last at which the $2^{60}$ guard remained inactive. Under the binary gate at $\theta=0$, every one-at-a-time setting gave delays of 36 to 56 steps. The 36 zero delays are all graded-gate paths with onset at step 200, on which baseline survival had already fallen below the threshold, at steps 156 to 187, before the window began.

\begin{table}[htbp]
	\caption{Delay to catastrophe thresholds (modelled steps) in divergent restraint pairs in the capability-stock family. Entries are median [range] over observed records.}
	\label{tab:supp-delay-c2}
	\footnotesize
	\renewcommand{\arraystretch}{1.15}
	\begin{tabular}{@{}lllcc@{}}
		\toprule
		\textbf{Gate} & \textbf{Version} & \textbf{Profile} & \textbf{Survival below 0.5} & \textbf{Survival below 0.1} \\
		\midrule
		Binary & Combined & Pause & 54 [51, 55] & 56 [55, 56] \\
		& & Half speed & 54 [51, 55] & 56 [55, 56] \\
		& & Three-quarter speed & 54 [51, 55] & 56 [55, 56] \\
		& Capability-only & Pause & 39 [36, 40] & 40 [39, 40] \\
		& & Half speed & 39 [36, 40] & 40 [39, 40] \\
		& & Three-quarter speed & 38 [36, 39] & 40 [39, 40] \\
		\midrule
		Graded & Combined & Pause & 30 [28, 31] & 30 [29, 32] \\
		& & Half speed & 33 [32, 35] & 32 [32, 34] \\
		& & Three-quarter speed & 26 [23, 30] & 30 [29, 32] \\
		& Capability-only & Pause & 26 [26, 27] & 26 [26, 27] \\
		& & Half speed & 30 [30, 31] & 29 [29, 29] \\
		& & Three-quarter speed & 24 [20, 26] & 26 [26, 28] \\
		\bottomrule
	\end{tabular}
	
	\vspace{0.6ex}
	\begin{minipage}{\textwidth}
		\footnotesize
		Binary-gate rows pool the nine one-at-a-time settings and both architectures at $\theta=0$ (18 pairs); at $\theta=0.5$ no binary-gate path crossed either threshold within the horizon. Graded-gate rows pool $\theta=0$ and 0.5 and both architectures at onset 100 (4 pairs); at onset 200, baseline crossed most thresholds before the window began. Medians of an even number of records are rounded to the nearest step.
	\end{minipage}
\end{table}

\subsection{Safety reach by capability law}
\label{supp:sca6-b3}

Table~\ref{tab:supp-reach-law} extends main-text Table 5 to capability fixed at creation. Under maintained selection without uptake, capability fixed at creation gave 2.63\% at step 400, against 61.68\% under global capability, but the persistent unit's encounter danger stays constant and its share of use does not shrink, so terminal survival is zero under both laws (Table~\ref{tab:supp-reach-binding}). With full uptake, the two selection rules differ under capability fixed at creation, because the persistent unit then remains safer than the frontier units and the rules give it different shares of use.

\begin{table}[htbp]
	\caption{Cumulative hazard and catastrophe probability at step 400 by capability law, uptake and selection rule ($\theta=1$, baseline profile).}
	\label{tab:supp-reach-law}
	\footnotesize
	\renewcommand{\arraystretch}{1.15}
	\begin{tabular}{@{}lllrr@{}}
		\toprule
		\textbf{Capability} & \textbf{Uptake} & \textbf{Selection} & $\Lambda_{400}$ & \textbf{Catastrophe probability (\%)} \\
		\midrule
		Global & None ($a_{\mathrm{tr}}=0$) & Maintained & 0.9593 & 61.68 \\
		& & Uniform & 0.0208 & 2.06 \\
		& Full ($a_{\mathrm{tr}}=1$) & Either & 0.0134 & 1.33 \\
		\midrule
		Fixed at creation & None ($a_{\mathrm{tr}}=0$) & Maintained & 0.0267 & 2.63 \\
		& & Uniform & 0.0146 & 1.45 \\
		& Full ($a_{\mathrm{tr}}=1$) & Maintained & 0.0089 & 0.89 \\
		& & Uniform & 0.0120 & 1.20 \\
		\bottomrule
	\end{tabular}
	
	\vspace{0.6ex}
	\begin{minipage}{\textwidth}
		\footnotesize
		Model quantities under illustrative parameters; not estimates of real-world probability. Selection rules are specified scenarios, not bounds on possible patterns of use.
	\end{minipage}
\end{table}

\bibliographystyle{apalike}
\bibliography{references}